\pdfoutput=1

\documentclass[10pt,letterpaper]{article}
\usepackage[textwidth=510pt,textheight=694pt,centering]{geometry}
\usepackage[T1]{fontenc}
\usepackage{lmodern}
\usepackage{amsmath,amssymb,amsthm,mathtools,bm}
\usepackage{graphicx,booktabs,array,enumitem,needspace,etoolbox}
\usepackage[font=small,labelsep=period]{caption}
\usepackage[numbers,sort&compress]{natbib}
\usepackage{microtype,xcolor,titlesec}
\usepackage{pgfplots}
\pgfplotsset{compat=1.18}
\usepackage[colorlinks=true,linkcolor=red,citecolor=blue,urlcolor=blue]{hyperref}
\pdfmapfile{}
\pdfmapfile{+cm.map}
\pdfmapfile{+cmextra.map}
\pdfmapfile{+symbols.map}
\pdfmapfile{+latxfont.map}
\pdfmapfile{+euler.map}
\pdfmapfile{+lm.map}
\pdfmapfile{+pazo.map}
\DeclareFontFamily{U}{pazoidentity}{}
\DeclareFontShape{U}{pazoidentity}{m}{n}{<-> fplmbb}{}
\DeclareSymbolFont{pazoidentity}{U}{pazoidentity}{m}{n}
\DeclareMathSymbol{\one}{\mathord}{pazoidentity}{49}
\newcommand{\N}{\mathcal N}
\newcommand{\E}{\mathcal E}
\newcommand{\R}{\mathcal R}
\newcommand{\Ic}{I_{\mathrm c}}
\newcommand{\Qone}{Q^{(1)}}
\newcommand{\namedref}[2]{\hyperref[#2]{#1~\ref*{#2}}}
\DeclareMathOperator{\tr}{tr}
\DeclareMathOperator{\id}{id}
\DeclareMathOperator{\Lin}{L}

\DeclareMathOperator{\supp}{supp}

\newtheoremstyle{researchplain}{6pt plus 2pt minus 1pt}{6pt plus 2pt minus 1pt}
  {\itshape\color{black}}{}{\bfseries}{.}{.6em}
  {\textcolor{red}{\thmname{#1}\thmnumber{ #2}}%
   \thmnote{\normalfont\ \textcolor{black}{(#3)}}}
\newtheoremstyle{researchdefinition}{6pt plus 2pt minus 1pt}{6pt plus 2pt minus 1pt}
  {\normalfont\color{black}}{}{\bfseries}{.}{.6em}
  {\textcolor{red}{\thmname{#1}\thmnumber{ #2}}%
   \thmnote{\normalfont\ \textcolor{black}{(#3)}}}
\theoremstyle{researchplain}
\newtheorem{theorem}{Theorem}
\newtheorem{proposition}{Proposition}
\newtheorem{lemma}{Lemma}
\newtheorem{corollary}{Corollary}
\theoremstyle{researchdefinition}
\newtheorem{definition}{Definition}
\newtheorem{remark}{Remark}

\forcsvlist{\listadd\statementenvironments}{theorem,proposition,lemma,corollary,definition,remark,example}
\newcommand{\keepstatementhead}[1]{\BeforeBeginEnvironment{#1}{\Needspace{4\baselineskip}}}
\forlistloop{\keepstatementhead}{\statementenvironments}
\setlist[enumerate]{topsep=4pt,itemsep=2pt,parsep=0pt,leftmargin=2.2em}
\renewcommand{\thesection}{\Roman{section}}
\renewcommand{\thesubsection}{\Alph{subsection}}
\titleformat{\section}{\normalfont\normalsize\bfseries\centering}{\thesection.}{.6em}{}
\titleformat{\subsection}{\normalfont\small\bfseries}{\thesubsection.}{.6em}{}
\titleformat{\paragraph}[runin]{\normalfont\itshape}{}{0pt}{}
\titlespacing*{\section}{0pt}{2.4ex plus .6ex minus .3ex}{1.1ex plus .2ex}
\titlespacing*{\subsection}{0pt}{1.9ex plus .4ex minus .2ex}{.8ex plus .2ex}
\titlespacing*{\paragraph}{1em}{.7ex plus .2ex}{.5em}
\providecommand{\doi}[1]{doi:\ \begingroup\urlstyle{rm}%
  \href{https://doi.org/#1}{\nolinkurl{#1}}\endgroup}

\AtBeginEnvironment{thebibliography}{\interlinepenalty=10000\clubpenalty=10000\widowpenalty=10000}
\allowdisplaybreaks[2]
\hypersetup{pdftitle={Single-letter quantum capacity and the limits of local analysis},pdfauthor={Siddhartha Das}}

\makeatletter
\let\papertagform@\tagform@
\renewcommand{\tagform@}[1]{\textcolor{red}{\papertagform@{#1}}}
\let\papereqref\eqref
\renewrobustcmd{\eqref}[1]{\begingroup\hypersetup{linkcolor=red}\papereqref{#1}\endgroup}
\renewcommand{\@maketitle}{%
  \begin{center}
    {\large\bfseries\@title\par}
    \vskip 10pt
    {\normalsize\@author\par}
  \end{center}\vskip 4pt}
\renewenvironment{abstract}{%
  \small\begin{list}{}{\setlength{\leftmargin}{55pt}\setlength{\rightmargin}{55pt}}\item\relax
}{\end{list}\vspace{7pt}}
\makeatother
\begin{document}
\title{Single-letter quantum capacity and the limits of local analysis}
\author{Siddhartha Das\thanks{\href{mailto:das.seed@iiit.ac.in}{das.seed@iiit.ac.in}}\\[3pt]
{\small\itshape q4i, Centre for Quantum Science and Technology (CQST),}\\
{\small\itshape Center for Security, Theory and Algorithmic Research (CSTAR),}\\
{\small\itshape International Institute of Information Technology Hyderabad,}\\
{\small\itshape Gachibowli 500032, Telangana, India}}
\date{}
\maketitle
\begin{abstract}
Correlations between channel inputs can increase the rate of quantum communication, but local optimization need not detect their advantage. We identify an operator comparison between receiver and environment responses that, under rank and commutation assumptions, characterizes local optimality at every blocklength. In explicit regimes of Pauli noise, violations produce codes that beat hashing. Depolarizing noise exhibits a sharper separation: a code improves the optimized one-use rate while the product input remains a strict local maximum at that blocklength, with a diverging gap between coding and local detection lengths. We also construct an unrestricted open family of full-Choi-rank channels for which the product of the unique faithful one-use optimizer remains a strict local maximum at every blocklength, although one fixed separable two-use input improves each optimized rate. A stronger comparison, formulated through measurements and recovery, controls arbitrary correlated inputs and proves exact single-letter capacity. It yields capacity formulas for noise-and-erasure channels and flagged mixtures with arbitrary branch noise in every input dimension, together with open nondegradable families beyond previously stated sufficient low-noise regions.
\end{abstract}

\paragraph*{Motivation and background.---}\label{sec:introduction}
An input that maximizes coherent information for one use of a quantum channel provides a natural candidate for many uses: the corresponding product state. Whether that candidate remains optimal is a central difficulty in computing quantum capacity. Correlated inputs supplied by degenerate quantum codes can achieve higher rates \cite{BDSW1996,DSS1998,SS2007}, and the advantage may require arbitrarily long blocks to detect \cite{CEMOPS2015}. Perturbing the product input offers a way to search for such an advantage. The usefulness of this approach depends on understanding both what local stability establishes and what it can leave undetected.

Degradability settles the global optimization by allowing the environment's output to be simulated from the receiver's \cite{DS2005,CRS2008}. When exact simulation is unavailable, approximate degradability and low-noise expansions bound how much regularization can change the one-use answer \cite{SSWR2017,LLS2018LowNoise}. Information orders and special nondegradable constructions give further exact cases \cite{Watanabe2012,HRF2022,SW2025}, and recent work establishes single-letter capacity in general near-maximal-entropy and near-reversible regimes \cite{BL2026,MF2026}. For Pauli noise, exact hashing formulas within CSS and stabilizer code classes provide control under a restriction on the allowed codes \cite{LH2026}. Structural restrictions also govern other communication tasks: the composition of two positive-partial-transpose channels is key breaking \cite{DBH2026}.

These global results leave room for a more direct account of the geometry around a candidate input. Coherent-information gradients and Hessians \cite{TP2021,WMF2026} describe its response to small perturbations, while monotone quantum Fisher metrics \cite{Petz1996,HKPR2013,CL2019} express that response in terms of distinguishability at the receiver and environment. Comparing the two responses suggests a way to study product inputs across blocklengths. The remaining challenge is to distinguish a local obstruction to coding from a condition strong enough to exclude every correlated improvement.

Here we develop this comparison at both levels. Under explicit rank and commutation assumptions, a geometric operator order is equivalent to strict local optimality at every blocklength. Its violation gives finite coding witnesses in specified Pauli regimes. Depolarizing noise exposes the limitation of the local picture: an explicit code improves the optimized one-use rate before the product input becomes locally unstable, with a diverging gap between the two detection lengths. A separate full-Choi-rank construction shows that geometric dominance at a unique faithful global one-use optimizer does not force single-letter capacity, even with receiver commutation. A factorized lower bound for entropy curvature extends this separation to an unrestricted open neighborhood, including perturbations that break commutation. To establish global optimality, we introduce a stronger comparison through measurements and recovery. It yields an all-block relative-entropy deficit and analytic capacity regions for nondegradable mixed-noise channels in every input dimension, with strict certificates that persist under general channel perturbations. The Supplemental Material (SM), included below, contains the proofs and further examples.

\paragraph*{Preliminaries.---}\label{sec:anchors}
Let $\N_{A\to B}$ be a quantum channel and $\E_{A\to E}$ its complement, defined by a common Stinespring isometry. All systems are finite dimensional. Entropies are in bits: $S$ denotes von Neumann entropy, $H(P)=-\sum_xp_x\log_2p_x$ is the Shannon entropy of a probability vector $P=(p_x)$, and $h_2(t)=H((t,1-t))$ is binary Shannon entropy, with $0\log_2 0=0$. The capacity theorem \cite{Lloyd1997,Shor2002,Devetak2005} reads
\begin{equation}
 \begin{aligned}
 Q(\N)&=\sup_{n\ge1}\frac{Q^{(1)}(\N^{\otimes n})}{n},
 &Q^{(1)}(\N)&=\max_{\rho_A}I_{\mathrm c}(\rho_A,\N),\\
 I_{\mathrm c}(\rho_A,\N)&=S(\N(\rho_A))-S(\E(\rho_A)).
 \end{aligned}
 \label{eq:capacity}
\end{equation}

\begin{definition}[Stationary input and anchor]\label{def:anchor}
We call a chosen input state $\tau_A>0$ the \emph{anchor} of the comparison.
It is stationary for coherent information in the usual variational sense
\cite{TP2021,WMF2026} when
\begin{equation}
 \left.\frac{d}{dt}I_{\mathrm c}(\tau_A+tX_A,\N)\right|_{t=0}=0
 \quad\text{for every }X_A=X_A^\dag\text{ with }\tr(X_A)=0.
 \label{eq:stationarity-derivative}
\end{equation}
\end{definition}
Stationarity concerns this optimization problem; it does not require $\N(\tau_A)=\tau_A$. The recovery condition $\R(\N(\tau_A))=\tau_A$, used below, is a separate fixed-point condition on $\R\circ\N$. A stationary anchor also makes every $\tau_A^{\otimes n}$ stationary. All inverses and logarithms act on the fixed supports of the output anchor states.

\begin{definition}[Response maps]\label{def:responses}
We call the geometric-metric pullbacks \cite{Petz1996,HKPR2013,CL2019}
the receiver and environment \emph{response maps},
$G_B,G_E:\Lin(A)\to\Lin(A)$, with actions
\begin{align}
 G_B(X_A)&=\N^\dag\!\left(
 [\N(\tau_A)]^{-1/2}\N(X_A)[\N(\tau_A)]^{-1/2}\right),
 \label{eq:response-action-b}\\
 G_E(X_A)&=\E^\dag\!\left(
 [\E(\tau_A)]^{-1/2}\E(X_A)[\E(\tau_A)]^{-1/2}\right).
 \label{eq:response-action-e}
\end{align}
Here $\dag$ denotes the Hilbert--Schmidt adjoint.
\end{definition}
Each map applies the channel, weights its output by the anchor, and pulls back by the adjoint. Their quadratic forms measure sensitivity in the geometric quantum Fisher metric. The order $G_B\succeq G_E$ means $\tr[X^\dag(G_B-G_E)(X)]\ge0$ for every $X$; it is an order on operator Hilbert space, not a claim that $G_B-G_E$ is completely positive.

\paragraph*{Local stability at every blocklength.---}
Under receiver commutation, the geometric response comparison gives an exact local criterion.
\begin{theorem}[Local criterion]\label{thm:local}
Let $\Gamma^{\N}>0$ be the Choi operator, let $\tau_A>0$ be stationary, and suppose
\begin{equation}
 [\N(\tau_A),\N(X)]=0\qquad\text{for every input operator }X.
 \label{eq:central}
\end{equation}
The following are equivalent:
\begin{enumerate}[label=(\roman*)]
 \item $G_B\succeq G_E$;
 \item the coherent-information Hessian at $\tau_A^{\otimes n}$ is negative definite on traceless Hermitian perturbations for every $n\ge1$;
 \item $\tau_A^{\otimes n}$ is a strict local maximizer for every $n\ge1$.
\end{enumerate}
For an arbitrary channel, single-letter capacity at a full-rank global one-use optimizer still requires $G_B\succeq G_E$. A violation gives a finite-block improvement with a fully separable input whose every proper marginal equals the corresponding product marginal of $\tau_A$.
\end{theorem}

The entropy Hessian does not, in general, tensorize, but its exponential growth along repeated directions has a simpler form. Let $\mathfrak B_\omega$ be the Bogoliubov--Kubo--Mori form \cite{Petz1996,HKPR2013}, so that the Hessian of $-S$ in bits is $\mathfrak B_\omega/\ln(2)$, and let $\mathfrak G_\omega(X)=\tr[X\omega^{-1/2}X\omega^{-1/2}]$. For every state $\omega>0$ and nonzero Hermitian $X$, a constant $c_{\omega,X}>0$ satisfies
\begin{equation}
 \frac{c_{\omega,X}}{\sqrt n}\mathfrak G_\omega(X)^n
 \le\mathfrak B_{\omega^{\otimes n}}(X^{\otimes n})
 \le\mathfrak G_\omega(X)^n.
 \label{eq:exponent}
\end{equation}
Taking $n$th roots gives necessity. Conversely, geometric order tensorizes, and the commutation condition identifies the receiver geometric form with its entropy curvature. Complementary right-logarithmic-derivative identities \cite[Lemmas 5.7 and 5.8]{IGAMS2026} exclude flat Hessian directions, including at equality in the geometric order. The violating perturbation $\tau_A^{\otimes n}+\varepsilon X^{\otimes n}$ can be written as a mixture of product states.

\paragraph*{From local obstruction to coding gain.---}\label{sec:pauli}
For a qubit Pauli channel with strictly positive error probabilities $P=(p_0,p_1,p_2,p_3)$, take $\pi_A=\one_A/2$.
We use $\sigma_0=\one_2$ and $(\sigma_1,\sigma_2,\sigma_3)=(\sigma_x,\sigma_y,\sigma_z)$, and define
\begin{equation}
 \lambda_j=p_0+p_j-p_k-p_l,\qquad
 g_j=2\bigl(\sqrt{p_0p_j}+\sqrt{p_kp_l}\bigr),
 \quad\{j,k,l\}=\{1,2,3\}.
 \label{eq:pauli-parameters}
\end{equation}
The transmitted Pauli bias $\lambda_j$ and the affinity $g_j$ between the error law and its Pauli translate determine the local criterion: $g_j\le\lambda_j^2$ for every axis. If $g_j>\lambda_j^2$, the single-check code state obeys
\begin{equation}
 I_{\mathrm c}\!\left(\frac{\one_{A^n}+\sigma_j^{\otimes n}}{2^n},\N^{\otimes n}\right)
 -n[1-H(P)]
 \ge\frac{c_jg_j^n}{\sqrt n}-\lambda_j^{2n},\qquad c_j>0.
 \label{eq:codegain}
\end{equation}
It therefore improves on $n[1-H(P)]$ for all sufficiently large $n$. When $H(P)\le1$, this beats the operational hashing rate $\max\{0,1-H(P)\}$ \cite{BDSW1996,Hamada2005}; the code is CSS for $j=1$ or $3$. Such code families were studied numerically in Ref.~\cite{KBKU2026}. Equation~\eqref{eq:codegain} supplies an analytic criterion and explicit finite-block witnesses.

The affinity also connects this local criterion to the restricted-code result of Lyu and He. Their certificate \cite{LH2026} implies
\begin{equation}
 g_j\le1-h_2\!\left(\frac{1-\lambda_j}{2}\right)\le\lambda_j^2.
 \label{eq:LHbridge}
\end{equation}
Thus their certified channels are locally stable even against unrestricted input variations. Conversely, a geometric violation with $H(P)\le1$ rules out stabilizer hashing optimality. The SM gives the derivation and the exact local region for independent bit and phase errors.

\label{sec:separation}
A finite code gain can nevertheless precede local instability. For the depolarizing channel
$\mathcal D_p(\rho)=(1-p)\rho+(p/3)\sum_{j=1}^3\sigma_j\rho\sigma_j$,
set $\lambda=1-4p/3$, $g=2\sqrt{(1-p)p/3}+2p/3$, and $\delta(p)=\ln(g/\lambda^2)$. The local boundary is $p_{\mathrm g}=3(1-\lambda_0)/4$, where $\lambda_0^3+\lambda_0^2=1$. If $p_{\mathrm h}$ is the zero of $1-h_2(p)-p\log_2(3)$, then
\begin{equation}
 \begin{gathered}
 Q(\mathcal D_p)>Q^{(1)}(\mathcal D_p)
 =I_{\mathrm c}(\pi_A,\mathcal D_p)\qquad(p_{\mathrm g}<p\le p_{\mathrm h}),\\
 p_{\mathrm g}=0.1838417503\ldots,\qquad
 p_{\mathrm h}=0.1892896249\ldots .
 \end{gathered}
 \label{eq:depolinterval}
\end{equation}
The numerical value of $p_{\mathrm g}$ appears in Ref.~\cite[v1, Table 6]{MF2026}, and the one-use formula is standard \cite{BauschLeditzky2020}. The SM supplies the analytic one-use optimization on this interval and proves the stronger separation below.

\begin{theorem}[A code gain before local instability]\label{thm:separation}
For $0\le p<3/4$, no one-check CSS state $(\one_{A^n}+\sigma_z^{\otimes n})/2^n$ beats $nI_{\mathrm c}(\pi_A,\mathcal D_p)$ at any blocklength if and only if $p\le p_{\mathrm g}$.

For $p_{\mathrm g}<p<3/4$, let $n_{\mathrm{code}}(p)$ be the first blocklength at which this code improves that value, and $n_{\mathrm{loc}}(p)$ the first with a positive coherent-information Hessian direction at $\pi_A^{\otimes n}$. As $p\downarrow p_{\mathrm g}$ from above,
\begin{equation}
 n_{\mathrm{code}}(p)\sim n_{\mathrm{loc}}(p)
 \sim\frac{\ln(1/\delta(p))}{2\delta(p)},\qquad
 n_{\mathrm{loc}}(p)-n_{\mathrm{code}}(p)
 =\frac{\kappa+o(1)}{\delta(p)},\quad\kappa>0.
 \label{eq:separation-scale}
\end{equation}
For all sufficiently small positive $p-p_{\mathrm g}$, the code beats the optimized one-use rate while the product input remains a strict local maximum at that blocklength and every smaller one.
\end{theorem}

The proof compares the full Hessian, diagonal in Pauli strings, with the different scalar kernel governing the finite code gain. Both have inverse-square-root tensor asymptotics, but their constants are strictly ordered. The logarithm of their ratio gives $\kappa$ (SM Sec.~\ref{sm:local:section}.\ref{sm:analytic:csslength}). A positive Fourier representation and convolution monotonicity \cite[Proposition IV.3]{LH2026} establish the exact boundary. The depolarizing all-block local boundary, strict hashing improvements for $p_{\mathrm g}<p<p_{\mathrm h}$, and exclusion of single-stabilizer improvements at or below $p_{\mathrm g}$ are also obtained in Ref.~\cite[Theorems III.2, III.4, and IV.6]{KF2026}. Here $n_{\mathrm{code}}$ optimizes over the specified one-check family; the successful state is at trace distance $1/2$ from the product input.

\paragraph*{Global control through recovery.---}\label{sec:global}
To control arbitrary inputs, we replace local curvature by positive tests that survive tensor powers.
\begin{definition}[Measurement Fisher matrix]\label{def:measurement}
At $\tau_A>0$, a measurement with nonzero effects $E_x\ge0$, $\sum_xE_x=\one_A$, has the classical Fisher matrix \cite{BC1994,GM2000} on traceless Hermitian perturbations defined by
\begin{equation}
 \langle X,FX\rangle=\sum_x\frac{[\tr(E_xX)]^2}{\tr(E_x\tau_A)}.
 \label{eq:measurement}
\end{equation}
This is the Fisher information at $t=0$ of the outcome probabilities
$p_x(t)=\tr[E_x(\tau_A+tX)]$.
\end{definition}
The real tangent space of full-rank states \cite[Sec.~2.4]{HKPR2013} is
$\mathsf H_0(A)=\{X=X^\dag:\tr X=0\}$, with inner product
$\langle X,Y\rangle=\tr(XY)$. For $d=|A|$, the Hilbert--Schmidt
orthogonal projection onto this space is
\begin{equation}
 P_0(Y)=Y-\frac{\tr Y}{d}\one_A\qquad(Y=Y^\dag).
 \label{eq:compression-projection}
\end{equation}
\begin{definition}[Traceless compression]\label{def:compression}
We define the orthogonal compression of the environment response as
the operator
$C_E:\mathsf H_0(A)\to\mathsf H_0(A)$ given by
\begin{equation}
 C_E=\left.P_0\circ G_E\circ P_0\right|_{\mathsf H_0(A)},
 \qquad
 C_E(X)=G_E(X)-\frac{\tr[G_E(X)]}{d}\one_A
 \quad(X\in\mathsf H_0(A)).
 \label{eq:compression-action}
\end{equation}
Equivalently, in an orthonormal traceless Hermitian basis
$\{F_a\}_{a=1}^{d^2-1}$, its matrix entries are
\begin{equation}
 (C_E)_{ab}=\tr[F_aG_E(F_b)].
 \label{eq:compression-entries}
\end{equation}
In the full basis $\{\one_A/\sqrt d,F_1,\ldots,F_{d^2-1}\}$,
this is the block obtained by deleting the identity row and column.
\end{definition}
The projection is needed because $G_E(X)$ need not be traceless.
It removes only the identity component of the output, leaving
$\langle X,C_E(X)\rangle=\langle X,G_E(X)\rangle$ for every
$X\in\mathsf H_0(A)$. Thus $C_E$ retains exactly the environment's
quadratic response along admissible state variations. It is a positive semidefinite
self-adjoint operator on $\mathsf H_0(A)$; the compression itself is
not a quantum channel. For a qubit, choosing $F_a=\sigma_a/\sqrt2$
gives a real symmetric $3\times3$ matrix.

Choose a recovery channel $\R_{B\to A}$ with
$\R(\N(\tau_A))=\tau_A$, and define
$T_{ab}=\tr[F_a\R(\N(F_b))]$ in the same basis.
The matrices $T,C_E,C,D$ act on $\mathsf H_0(A)$.
Its identity $\one_0(X)=X$ is represented by the $(d^2-1)\times(d^2-1)$
identity matrix; $\one_A$ acts on the physical input space.
We write $D(\rho\|\sigma)$ for quantum relative entropy.

\begin{theorem}[Global capacity criterion]\label{thm:global}
Let $\tau_A>0$ be stationary and $T$ invertible. If two measurements at $\tau_A$ have Fisher matrices $C,D$ satisfying
\begin{equation}
 C_E\preceq C\preceq\eta^2T^\dag D(\one_0+D)^{-1}T,
 \qquad0<\eta\le1,
 \label{eq:matrixcriterion}
\end{equation}
then, for every blocklength and every input state $\rho_{A^n}$,
\begin{align}
 D\!\left(\E^{\otimes n}(\rho_{A^n})\middle\|\E(\tau_A)^{\otimes n}\right)
 &\le\eta D\!\left(\N^{\otimes n}(\rho_{A^n})\middle\|\N(\tau_A)^{\otimes n}\right),\label{eq:relativegap}\\
 nI_{\mathrm c}(\tau_A,\N)-I_{\mathrm c}(\rho_{A^n},\N^{\otimes n})
 &\ge(1-\eta)D\!\left(\N^{\otimes n}(\rho_{A^n})\middle\|\N(\tau_A)^{\otimes n}\right).\label{eq:capacitygap}
\end{align}
Consequently $Q(\N)=Q^{(1)}(\N)=I_{\mathrm c}(\tau_A,\N)$. For $\eta<1$, the product anchor is the unique optimizer at every blocklength.
\end{theorem}

Recovery pulls measurement Fisher forms back to the receiver response, and a quadratic completion produces $D(\one_0+D)^{-1}$. Positive-test tensorization and smoothing \cite[Lemmas 6 and 7]{BL2026}, followed by replacement-channel contraction \cite[v1, Proposition 2.1]{MF2026}, give the relative-entropy comparison. Stationarity then identifies the coherent-information deficit with the difference of receiver and environment relative entropies. Receiver commutation is unnecessary. For qubits, the Gill--Massar measurement region \cite{BC1994,GM2000} reduces feasibility of this sufficient certificate, at fixed anchor and recovery, to an exact matrix test (SM \namedref{Proposition}{prop:sm:qubit-feasibility}).

\paragraph*{Capacity with a flagged noisy branch.---}\label{sec:families}
Consider a receiver that learns which random noise branch occurred. In input dimension $d\ge2$, let $\mathcal D_p$ assign probability $1-p$ to the identity Weyl error and $p/(d^2-1)$ to each nonidentity error, with $0\le p\le1$. For any channel $\Lambda_{A\to C}$ whose coherent information is stationary at $\pi_A=\one_A/d$ and $0\le w<1$, define
\begin{equation}
 \N_{p,w,\Lambda}(X)=(1-w)\mathcal D_p(X)\oplus w\Lambda(X).
 \label{eq:broadmain:channel}
\end{equation}
The sender cannot choose the branch. Flagged mixtures and noise-and-erasure constructions are established \cite{SG2021,LLS2018Dephrasure,SW2025}; the global criterion now determines their capacity in the following region. Write $a=1-p$, $b=p/(d^2-1)$, $\lambda=a-b$, and $\gamma=2\sqrt{ab}+(d^2-2)b$.

\begin{theorem}[Analytic capacity regions]\label{thm:family}
For every channel in Eq.~\eqref{eq:broadmain:channel}, the condition
\begin{equation}
 (2d+1)[(1-w)\gamma+w]\le\eta^2(1-w)^2\lambda^2,
 \qquad0<\eta\le1,
 \label{eq:broadmain:sharpregion}
\end{equation}
implies
\begin{equation}
 Q(\N_{p,w,\Lambda})=Q^{(1)}(\N_{p,w,\Lambda})
 =(1-w)\bigl[\log_2(d)-h_2(p)-p\log_2(d^2-1)\bigr]
 +wI_{\mathrm c}(\pi_A,\Lambda).
 \label{eq:broadmain:capacity}
\end{equation}
The deficit bound \eqref{eq:capacitygap} holds with $1-\eta$; for $\eta<1$, the unique optimizer is $\pi_A^{\otimes n}$. In particular,
\begin{equation}
 0\le w\le\frac1{4d+6},\qquad0\le p\le\frac1{400d}
 \label{eq:broadmain:box}
\end{equation}
gives deficit $1/20$. For parameters in this box, if $p,w>0$ and $\Gamma^\Lambda>0$, the channel is nondegradable and belongs to an unrestricted open class with the same deficit, whose capacity and full-rank optimizer depend analytically on the channel.

For the erasure branch $\Lambda(X)=\tr(X)$, Eq.~\eqref{eq:broadmain:sharpregion} is also necessary for feasibility of Eq.~\eqref{eq:matrixcriterion}, optimized over all anchor-preserving recoveries and measurements at $\pi_A$.
\end{theorem}

\begin{figure}[t]
 \centering
 % The plot is drawn directly from Eq.~\eqref{eq:broadmain:sharpregion}.
 % The smaller quadratic root gives the boundary at eta=19/20.
 \begin{tikzpicture}
  \definecolor{regionblue}{HTML}{174D6A}
  \definecolor{regionorange}{HTML}{B4522F}
  \definecolor{regiongreen}{HTML}{536F43}
  \begin{axis}[
   width=0.73\linewidth,height=0.35\linewidth,
   xmin=0,xmax=0.04,ymin=0,ymax=0.14,
   xlabel={Weyl-error probability $p$ in the first branch},
   ylabel={Probability $w$ of the noisy branch},
   label style={font=\small},tick label style={font=\footnotesize},
   xtick={0,0.01,0.02,0.03,0.04},ytick={0,0.02,...,0.14},
   scaled ticks=false,
   tick label style={/pgf/number format/fixed,
     /pgf/number format/precision=2,/pgf/number format/fixed zerofill},
   tick align=outside,grid=major,grid style={black!7},
   axis line style={black!65},
   legend style={at={(0.98,0.86)},anchor=north east,
     draw=none,fill=none,font=\small,row sep=-2pt},
   legend cell align=left,
   samples=161,variable=\x,
   declare function={
    capg(\p,\d)=2*sqrt((1-\p)*\p/(\d*\d-1))
                  +(\d*\d-2)*\p/(\d*\d-1);
    capl(\p,\d)=(19/20)^2*(1-\p-\p/(\d*\d-1))^2;
    capw(\p,\d)=2*(capl(\p,\d)-(2*\d+1)*capg(\p,\d))
      /(2*capl(\p,\d)+(2*\d+1)*(1-capg(\p,\d))
        +sqrt((2*\d+1)^2*(1-capg(\p,\d))^2
                 +4*(2*\d+1)*capl(\p,\d)));
   }]
   % Parameterizing by sqrt(p) resolves the endpoint at p=0.
   \addplot[regionblue,line width=0.9pt,fill=regionblue,fill opacity=0.04,
     domain=0:0.1386477267933721]
     ({\x^2},{capw(\x^2,2)}) \closedcycle;
   \addlegendentry{$d=2$}
   \addplot[regionorange,line width=0.9pt,fill=regionorange,fill opacity=0.04,
     domain=0:0.1479877568876931]
     ({\x^2},{capw(\x^2,3)}) \closedcycle;
   \addlegendentry{$d=3$}
   \addplot[regiongreen,line width=0.9pt,fill=regiongreen,fill opacity=0.04,
     domain=0:0.1475432553687295]
     ({\x^2},{capw(\x^2,4)}) \closedcycle;
   \addlegendentry{$d=4$}
   \draw[regionblue,dashed,line width=0.7pt]
     (axis cs:0,0) rectangle (axis cs:0.00125,0.0714285714285714);
   \draw[regionorange,dashed,line width=0.7pt]
     (axis cs:0,0) rectangle (axis cs:0.0008333333333333,0.0555555555555556);
   \draw[regiongreen,dashed,line width=0.7pt]
     (axis cs:0,0) rectangle (axis cs:0.000625,0.0454545454545455);
   \node[anchor=north east,font=\small] at (rel axis cs:0.98,0.98)
     {Deficit $1/20$};
   \node[font=\footnotesize,text=black!70] at (axis cs:0.0165,0.115)
     {Guaranteed rectangles};
   \draw[->,>=stealth,black!65,line width=0.5pt]
     (axis cs:0.0155,0.108) -- (axis cs:0.0015,0.072);
  \end{axis}
 \end{tikzpicture}
 \caption{Single-letter capacity regions for arbitrary branch noise. Below each curve, Eq.~\eqref{eq:broadmain:sharpregion} holds with $\eta=19/20$, giving the capacity in Eq.~\eqref{eq:broadmain:capacity} and deficit at least $1/20$. Rectangles show the uniform guarantee in Eq.~\eqref{eq:broadmain:box}.}
 \label{fig:analytic-region}
\end{figure}
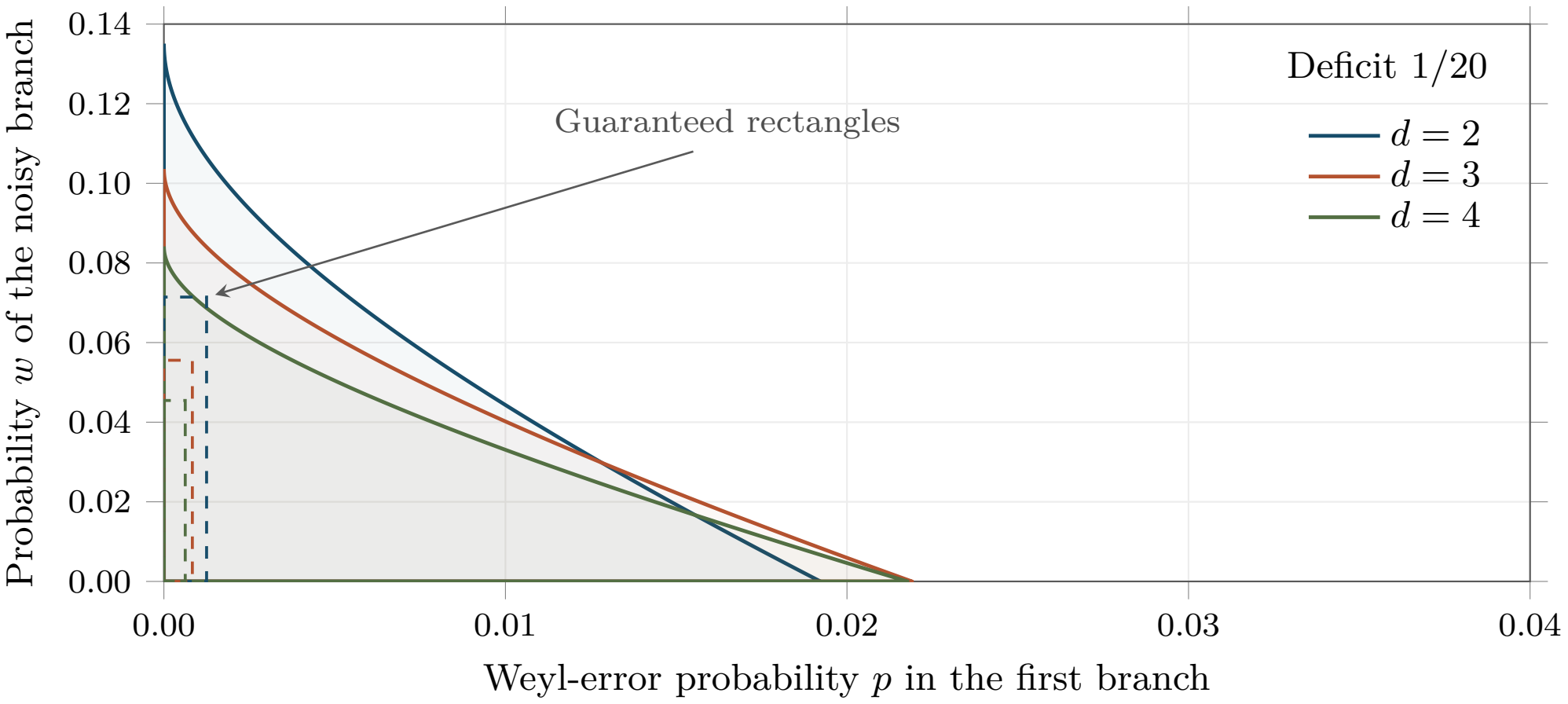

The recovery keeps the first branch and replaces the second by $\pi_A$. Geometric data processing bounds the environmental response of $\Lambda$, and a finite weighted projective two-design supplies the measurement \cite{Scott2006}. For erasure, recovery-purity bounds \cite{WGHF2015} and the measurement trace budget \cite{GM2000} prove optimality of this certificate at $\pi_A$. Figure~\ref{fig:analytic-region} shows the certified regions; their boundaries need not be capacity boundaries.

There is no restriction on the strength of the branch noise. If $\pi_A$ is not stationary for $I_{\mathrm c}(\cdot,\Lambda)$, replace the branch by the flagged Weyl average
$\widehat\Lambda(X)=d^{-2}\bigoplus_u\Lambda(W_uXW_u^\dag)$.
Weyl conjugation permutes its flags, making $\pi_A$ stationary while preserving $I_{\mathrm c}(\pi_A,\Lambda)$.

For noise and loss, $\Lambda(X)=\tr(X)$ gives the concrete formula
\begin{equation}
 Q(\N_{p,w,\operatorname{tr}})
 =(1-2w)\log_2(d)-(1-w)[h_2(p)+p\log_2(d^2-1)].
 \label{eq:broadmain:losscapacity}
\end{equation}
At $w=1/(4d+6)$ and $0<p\le1/(400d)$, this family lies outside the sufficient regions of Refs.~\cite{BL2026,MF2026} in every dimension (SM Sec.~\ref{sm:general-family}). Strict certificates persist under arbitrary channel perturbations, so the open nondegradable families need neither output flags nor a maximally mixed optimizer. The SM develops a coherent qubit example.

\paragraph*{Discussion and outlook.---}\label{sec:discussion}
The depolarizing example explains why a stable product input can give an incomplete picture of coding performance. Sufficiently close to $p_{\mathrm g}$ from above, the first successful one-check code already beats the optimized one-use rate while every sufficiently small nonzero perturbation of the product input lowers coherent information. The two detection lengths have the same leading growth, but their difference diverges. The limitation therefore remains even when the full Hessian is known, complementing the need for arbitrarily long blocks in general capacity questions \cite{CEMOPS2015}. Local analysis can identify a coding advantage once instability appears; the finite-distance code shows how an advantage can arise earlier.

The improving inputs also reveal which correlations matter. A violation of geometric dominance produces fully separable perturbations whose every proper marginal agrees with the product anchor [SM Eq.~\eqref{eq:sm:separable-witness}]. When the anchor is a global one-use optimizer, these perturbations witness strict regularization. The gain is carried by a joint correlation invisible to every proper subset of channel uses, without requiring entanglement among the inputs. The depolarizing one-check states realize the same marginal property at finite distance from the product state. This connects the response criterion to an explicit feature of the useful codes, beyond the sign of an entropy derivative.

That connection extends to biased noise. For independent bit and phase errors with $0<b\le a<1/2$, local optimality at every blocklength holds exactly when $(1-2a)^4+(1-2b)^2\ge1$; the opposite ordering exchanges $a$ and $b$ [SM Eq.~\eqref{sm:lh:orderedregion}]. If the inequality fails and $h_2(a)+h_2(b)\le1$, a single $X$ or $Z$ check followed by outer CSS coding achieves a rate above $1-h_2(a)-h_2(b)$ [SM Eq.~\eqref{sm:lh:independenthashgain}]. This supplies an analytic criterion for code families studied numerically in Ref.~\cite{KBKU2026}. It also identifies the scope of the connection with Ref.~\cite{LH2026}: the resulting witnesses concern CSS and stabilizer hashing optimality, whereas the local boundary alone gives no converse for unrestricted capacity.

The global certificate addresses the inputs that local analysis leaves unresolved. Its relative-entropy comparison applies to arbitrary correlated states and has a direct meaning for classical information. For an ensemble $\{p_x,\rho_x\}$ with average $\sum_xp_x\rho_x=\tau_A^{\otimes n}$, Donald's identity \cite{Donald1987} gives
\begin{equation}
 I(X:E^n)\le\eta I(X:B^n).
 \label{eq:outlook:classical-order}
\end{equation}
Here $X$ is the classical register with realizations $x$, and each $\rho_x$ may correlate all channel uses. The environment receives at most a fraction $\eta$ of the receiver's Holevo information for every encoding with this prescribed average. The average-state constraint is essential: for $|A|\ge2$, full-Choi certified channels fail the unrestricted less-noisy receiver order (SM \namedref{Proposition}{prop:sm:full-choi-separation}). Thus the certificate gives global control of the capacity optimization without imposing that stronger information order \cite{Watanabe2012,HRF2022,SW2025}. Equation~\eqref{eq:outlook:classical-order} concerns a classical label, with no quantum reference extension asserted.

This distinction also appears in private communication. At a full-rank global one-use optimizer, a full-Choi channel with $|A|\ge2$ has $P^{(1)}(\N)>Q^{(1)}(\N)$ (SM \namedref{Corollary}{cor:sm:private-separation}). Watanabe's ensemble argument \cite{Watanabe2012} then rules out pre- and post-processing a degradable channel with the same one-use coherent information to obtain the certified channel. Since $Q^{(1)}=Q$ here, this excludes capacity-matched degradable simulation \cite{SW2025}, while leaving general additive nondegradable simulations possible.

\Needspace{7\baselineskip}
To use the certificate as a tool, one must decide which measurements and recoveries can satisfy it. For qubits, the Gill--Massar region \cite{GM2000} removes the measurement variables completely at a fixed anchor and recovery. Write $\tau_A=(\one_A+r\cdot\sigma)/2$ and $M=(T^{-1})^\dag C_ET^{-1}$. For invertible $T$ and $0<\eta\le1$, feasibility is equivalent to
\begin{equation}
 M\prec\eta^2\one_3,\qquad
 \operatorname{tr}\!\left[(\one_3-rr^\dag)M
                 (\eta^2\one_3-M)^{-1}\right]\le2.
 \label{eq:outlook:qubit-test}
\end{equation}
Each feasible Fisher matrix has a realization using randomized projective measurements and an optional uninformative outcome, with at most seven outcomes in total (SM \namedref{Propositions}{prop:sm:qubit-measurements} and \ref{prop:sm:qubit-feasibility}). This makes the measurement step explicit. Optimization over the anchor and recovery remains, and failure of this sufficient test leaves the channel's capacity undecided.

The channel families show what this approach gains over a scalar low-noise guarantee. Earlier approximate and perturbative bounds control the regularization gap \cite{SSWR2017,LLS2018LowNoise}, and recent exact results establish single-letter capacity in specified low-noise regions \cite{BL2026,MF2026}. At $w=1/(4d+6)$ and $0<p\le1/(400d)$, the noise-and-erasure examples exceed both the sufficient entropy-deficit allowance of Ref.~\cite[Theorem 2]{BL2026} and the recovery-error allowance of Ref.~\cite[v1, Theorem A.1]{MF2026} [SM Eqs.~\eqref{eq:general:entropyseparation} and \eqref{eq:general:recoveryseparation}]. The certificate therefore reaches a different range of mixed noise while retaining a quantitative deficit and stability under unrestricted channel perturbations.

For the depolarizing--erasure family, its boundary has a precise interpretation. At the maximally mixed anchor, the isotropic construction is optimal over all anchor-preserving recoveries and measurements (SM \namedref{Proposition}{prop:general:allrecovery}); improving the certificate there requires changing the comparison itself. This is distinct from finding the full capacity boundary. The noiseless erasure channel already has single-letter capacity through erasure probability $1/2$ by degradability \cite{BDS1997}, beyond the certificate's region. More flexible positive tests may therefore be useful even when optimizing the existing measurement and recovery choices is no longer enough.

The flag in the explicit construction is also dispensable. In the coherent qubit family of SM Sec.~\ref{sm:family:section}.\ref{sm:full-coherent-domain}, let $J_c$ and $J_0$ be the normalized Choi states before and after flag dephasing. The capacity gain is exactly
\begin{equation}
 Q(\mathcal M_c)-Q(\N_0)=D(J_c\|J_0).
 \label{eq:outlook:coherence-gain}
\end{equation}
Data processing transfers the seed's deficit throughout the specified coherence domain. For the explicit seed, every nonzero interior coherence removes the orthogonal output flag while preserving full Choi rank, nondegradability, and an unrestricted open single-letter neighborhood. The relative entropy in Eq.~\eqref{eq:outlook:coherence-gain} quantifies the benefit of retaining receiver coherence, connecting these capacity formulas with nonorthogonal flag constructions \cite{KFG2022}.

The separation in \namedref{Theorem}{thm:separation} occurs where $G_B\nsucceq G_E$.
Geometric dominance itself, even at a unique faithful global one-use optimizer
and under all hypotheses of \namedref{Theorem}{thm:local}, is also insufficient.

\begin{theorem}[Strict local optimality at every blocklength without single-letter capacity]
\label{thm:allblock-separation}
There are a nonempty unrestricted open set $\mathcal U$ of channels
$\N_{A\to B}$ with $|A|=8$, $|B|=16$, and one state
$\Omega_{A_1A_2}$ separable across the two uses such that the following
holds for every $\N\in\mathcal U$. The Choi operator satisfies
$\Gamma^\N>0$, and there is a unique faithful global one-use optimizer
$\tau_A$. At this anchor,
$\langle X,(G_B-G_E)X\rangle>0$ for every nonzero traceless Hermitian $X$.
For every $n\ge1$, $\tau_A^{\otimes n}$ is a strict local maximizer with
negative-definite coherent-information Hessian. Nevertheless,
\begin{equation}
 \Ic(\Omega,\N^{\otimes2})>
 2\Qone(\N)+\frac1{200},
 \qquad
 Q(\N)>\Qone(\N)+\frac1{400}.
 \label{eq:allblock-gain}
\end{equation}
The set $\mathcal U$ contains a channel with $\tau_A=\pi_A=\one_A/8$
satisfying Eq.~\eqref{eq:central}. Openness allows arbitrary channel
perturbations in the fixed dimensions, including changes of the optimizer
and violations of that commutation condition.
\end{theorem}

The construction combines the separable amplitude-damping activation input
of Ref.~\cite[Sec.~VIII]{BL2026} with a direct sum of channels
\cite{FW2007}, an identity branch, and a full-rank perturbation that preserves
stationarity (SM Sec.~\ref{sm:allblock:section}). A sharp factorized spectral
bound then gives a sufficient local criterion without receiver commutation
and proves unrestricted openness
(SM Sec.~\ref{sm:allblock:section}.\ref{sm:allblock:openness}).
Throughout a sufficiently small neighborhood, a strict one-use
relative-entropy comparison at the optimizing anchor and a geometric
chi-square comparison at every blocklength hold with uniform contraction
factors; the relative-entropy order is reversed by the fixed $\Omega$ at two
uses [SM Eqs.~\eqref{eq:allblock:entropy-one}--\eqref{eq:allblock:entropy-two}].
Geometric chi-square tensorization and failures of tensorization for other
quantum information orders have antecedents \cite{CL2019,HRF2022,Cao2026}.
Here the simultaneous complementary-channel and optimizer properties persist
throughout an unrestricted open family. An infinitesimal search at the optimal
product input therefore encounters negative curvature at every blocklength,
despite the fixed two-use gain. Separability concerns the mixed input across
channel uses and does not remove its entanglement with a purifying reference.

\namedref{Theorem}{thm:allblock-separation} rules out closing the gap by geometric
dominance alone. Higher-dimensional measurement regions and optimization
over recoveries remain routes for strengthening the global test. Determining
the earliest improvement among unrestricted code families also remains open
beyond the examples analyzed here. The construction does not determine
depolarizing capacity below $p_{\mathrm g}$ or the exact capacity of its
eight-dimensional input channel. Finally, single-letter capacity for repeated
uses of one channel need not imply additivity with arbitrary partners
\cite{BL2026}.

\paragraph*{Note added.---}
The related paper \cite{Das2026Observables} extends the global measurement-comparison
framework underlying \namedref{Theorem}{thm:global} by bounding the Stinespring
variance of receiver measurements that resolve the observables determining
the complementary output. Its localized criterion uses positive-test
tensorization and anchored relative-entropy transfer to obtain exact
capacities for specified nondegradable Landau--Streater, Weyl, and symmetric
Lie-generator channels, including regimes with large optimal recovery error
on the full input space. It also applies the moving-optimizer argument to
open full-Choi-rank families. Its balanced spin and Weyl examples lie beyond
the particular reduced recovery inequality used here, while their capacity
proofs build on the same global framework.

\paragraph*{Acknowledgments.---}
SD acknowledges funding from the National Quantum Mission, an initiative of the Department of Science and Technology, Govt of India. SD acknowledges support provided by the Foundation for QC Innovation (FQCI), DST-NQM T-Hub at IISc Bengaluru, in facilitating this project. SD also acknowledges support from the Ministry of Electronics and Information Technology (MeitY), Government of India, under Grant No. 4(3)/2024-ITEA.

\noindent
The author acknowledges the use of large language models for mathematical derivations, figure preparation, and manuscript drafting. The author takes full responsibility for the correctness of the results and the integrity of this work.

\label{maintext:end}

% Bibliographic records are stored in operator_capacity_letter.bib.
% Build with pdfLaTeX, BibTeX, then pdfLaTeX twice.
\bibliographystyle{unsrtnat}
\bibliography{operator_capacity_letter}

\par\addvspace{1.5\baselineskip}
\setcounter{section}{0}
\setcounter{equation}{0}
\setcounter{theorem}{0}
\setcounter{definition}{0}
\setcounter{remark}{0}
\setcounter{example}{0}
\setcounter{lemma}{0}
\setcounter{proposition}{0}
\setcounter{corollary}{0}
\renewcommand{\theequation}{S\arabic{equation}}
\renewcommand{\thetheorem}{S\arabic{theorem}}
\renewcommand{\thedefinition}{S\arabic{definition}}
\renewcommand{\theremark}{S\arabic{remark}}
\renewcommand{\theexample}{S\arabic{example}}
\renewcommand{\thelemma}{S\arabic{lemma}}
\renewcommand{\theproposition}{S\arabic{proposition}}
\renewcommand{\thecorollary}{S\arabic{corollary}}
\renewcommand{\thesection}{S\Roman{section}}
\renewcommand{\theHsection}{supp.\arabic{section}}
\renewcommand{\theHequation}{supp.\arabic{equation}}
\renewcommand{\theHtheorem}{supp.theorem.\arabic{theorem}}
\renewcommand{\theHproposition}{supp.proposition.\arabic{proposition}}
\renewcommand{\theHlemma}{supp.lemma.\arabic{lemma}}
\renewcommand{\theHcorollary}{supp.corollary.\arabic{corollary}}
\renewcommand{\theHdefinition}{supp.definition.\arabic{definition}}
\renewcommand{\theHremark}{supp.remark.\arabic{remark}}
\renewcommand{\theHexample}{supp.example.\arabic{example}}
\pdfbookmark[0]{Supplemental Material}{supplement}
\begin{center}
 {\large\bfseries Supplemental Material}\\[4pt]
 {\normalsize Single-letter quantum capacity and the limits of local analysis}\\[3pt]
 Siddhartha Das
\end{center}
\noindent
The proofs are organized around the five main theorems. Section~\ref{sm:conventions} fixes conventions. Section~\ref{sm:local:section} proves the local criterion, its stronger tensor estimates, the analytic coding boundary and blocklength separation, and the comparison with Lyu--He. Section~\ref{sm:matrix:section} proves the global measurement-and-recovery criterion and its exact qubit reduction. Section~\ref{sm:general-family} proves the channel families in arbitrary dimension. Section~\ref{sm:family:section} gives structural class comparisons and the broader coherent qubit domain, with the latter in Sec.~\ref{sm:family:section}.\ref{sm:full-coherent-domain}. Section~\ref{sm:allblock:section} proves the counterexample separating local optimality at every blocklength from single-letter capacity. All references are in the shared bibliography preceding this supplement.

\section{Conventions and standard facts}\label{sm:conventions}

All systems are finite dimensional. Their dimensions are written $|A|,|B|,\ldots$. A quantum channel $\N_{A\to B}$ is a completely positive trace-preserving linear map from operators on $A$ to operators on $B$. We use the system labels to specify its domain and output, without introducing a set symbol for channels. We write $\Lin(A)$ for the space of linear operators on $A$; our channel conventions follow Ref.~\cite{Watrous2018}. We write $\rho>0$ for a full-rank state on its specified space. Channel output spaces can always be restricted to the support of the image of a full-rank input state. This support is independent of the choice of full-rank input state and contains the image of every positive input: $\rho\le c\tau$ implies $\N(\rho)\le c\N(\tau)$.

We use \emph{anchor state} as a name for the chosen input state $\tau_A>0$ at which an operator or entropy comparison is centered. The name adds no stationarity or optimality assumption. A reference system $R$ is an ancillary quantum system: on a joint state $\rho_{RA}$, the channel acts as $\id_R\otimes\N_{A\to B}$. The system $R$ need not purify $\rho_A$. If a purification is required, a purifying system $P$ may be introduced separately. Thus an anchor state, a reference system, and a purifying system have distinct roles.

The physical identity operator on $A$ is $\one_A$.
We reserve $\id_A$ for the identity channel on $\Lin(A)$, defined by
$\id_A(X)=X$.
The symbol $\one_0$ denotes the identity on the real space
$\mathsf H_0(A)$ of traceless Hermitian operators: $\one_0(X)=X$ for
$X\in\mathsf H_0(A)$. Here $d=|A|$, so this tangent space has dimension
$d^2-1$; the subscript $0$ denotes tracelessness.
We use the same symbol for a tangent-space operator and its matrix in a
fixed Hilbert--Schmidt orthonormal basis. In these coordinates,
$\one_0$ is the matrix $\one_{d^2-1}$, and for a qubit it is $\one_3$.
Traces of tangent matrices are over this coordinate space.
The matrices are real, so their adjoint $\dag$ is their transpose.
For channel maps, $\dag$ denotes the Hilbert--Schmidt adjoint:
$\tr[Y_B^\dag\N(X_A)]=\tr[(\N^\dag(Y_B))^\dag X_A]$.
Orthogonal projections use $\langle X,Y\rangle=\tr(XY)$ on Hermitian
operators, with complex-linear extensions stated when used.
Zero POVM effects are omitted throughout, so all measurement denominators
at a full-rank anchor are positive.

\begin{remark}[Stationarity is distinct from a channel fixed point]
\label{rem:stationarity}
Stationarity means that the first derivative of
$I_{\mathrm c}(\cdot,\N)$ vanishes in every traceless Hermitian input
direction, as in the variational analysis of
Refs.~\cite{TP2021,WMF2026}; the equivalent gradient condition is
Eq.~\eqref{eq:sm:stationarity}.
It does not require $\N(\tau_A)=\tau_A$; that equation is meaningful only
after identifying the input and output spaces. For example, the replacer
$\N_{A\to A}(X)=\tr(X)\omega_A$ has $I_{\mathrm c}(\rho,\N)=-S(\rho)$.
Its maximally mixed input has full rank and is stationary, even when
$\omega_A\ne\one_A/|A|$. A stationary anchor need not be a local or global
maximum. The recovery condition $\R(\N(\tau_A))=\tau_A$ instead imposes
a fixed-point condition on the recovered channel $\R\circ\N$.
\end{remark}

\begin{remark}[Response compositions and quadratic-form order]
\label{rem:response-order}
For a state $\omega$, define
$\mathcal S_\omega(Y)=\omega^{-1/2}Y\omega^{-1/2}$,
the geometric-metric kernel \cite{Petz1996,HKPR2013,CL2019},
with the inverse taken on $\supp\omega$. The receiver and environment
response maps $G_B,G_E:\Lin(A)\to\Lin(A)$ are the compositions
\begin{equation}
 \begin{aligned}
 G_B&=\N^\dag\circ\mathcal S_{\N(\tau_A)}\circ\N,\\
 G_E&=\E^\dag\circ\mathcal S_{\E(\tau_A)}\circ\E.
 \end{aligned}
 \label{eq:response}
\end{equation}
Composition acts from right to left: the channel acts on $X_A$, the
output is weighted by its anchor state, and the adjoint returns the
result to $\Lin(A)$. The input $X_A$ may be any operator; local
variations use traceless Hermitian $X_A$.
Both response maps are completely positive and self-adjoint as
Hilbert--Schmidt superoperators, but are generally not trace preserving.
Their quadratic forms are positive:
$\langle X,G_B(X)\rangle=
\|[\N(\tau_A)]^{-1/4}\N(X)[\N(\tau_A)]^{-1/4}\|_2^2$,
and similarly for $G_E$, where $\langle X,Y\rangle=\tr(X^\dag Y)$.
Throughout this article,
\begin{equation}
 \begin{aligned}
 G_B\succeq G_E\quad\Longleftrightarrow\quad
 &\tr\!\left[X_A^\dag(G_B-G_E)(X_A)\right]\ge0\\
 &\text{for every }X_A\in\Lin(A).
 \end{aligned}
 \label{eq:response-order}
\end{equation}
This is positive-semidefinite order on operator Hilbert space; it does
not assert that $G_B-G_E$ is a positive or completely positive map.
The quadratic forms measure receiver and environment sensitivity in the
geometric quantum Fisher metric \cite{Petz1996,HKPR2013,CL2019}.
\end{remark}

For a basis $\{|i\rangle\}$ of $A$, our unnormalized and normalized Choi operators are
\begin{equation}
 \Gamma^{\N}_{A'B}=\sum_{i,j}|i\rangle\langle j|_{A'}\otimes\N(|i\rangle\langle j|),
 \qquad \Phi^{\N}=\Gamma^{\N}/|A|.
\end{equation}
Thus $\tr_B(\Gamma^{\N})=\one_{A'}$. Choi positivity is equivalent to complete positivity \cite{Watrous2018}. A replacer channel is $\R^\omega(X)=\tr(X)\omega$. For $\R^\omega_{A\to B}$, its Choi operator is $\Gamma^{\R^\omega}_{A' B}=\one_{A'}\otimes\omega_B$. If $\Gamma^{\N}>0$ and $c=|B|\lambda_{\min}(\Gamma^{\N})$, then $0<c\le1$ and
\begin{equation}
 \N=c\R^{\pi_B}+(1-c)\mathcal M,
 \qquad \pi_B=\one_B/|B|,
\end{equation}
for a channel $\mathcal M$ when $c<1$; when $c=1$, $\N=\R^{\pi_B}$.

All entropies and relative entropies use base-two logarithms:
\begin{equation}
 S(\rho)=-\tr[\rho\log_2(\rho)],\qquad
 D(\rho\Vert\sigma)=\tr[\rho(\log_2(\rho)-\log_2(\sigma))].
\end{equation}
Relative entropy is infinite unless $\supp\rho\subseteq\supp\sigma$. For a probability vector $P=(p_x)$, its Shannon entropy is $H(P)=-\sum_xp_x\log_2p_x$, with $0\log_2 0=0$. Binary Shannon entropy is $h_2(t)=H((t,1-t))=-t\log_2t-(1-t)\log_2(1-t)$. For classical random variables we also write $H(X)$ for the Shannon entropy of the law of $X$ and $H(X|Y)$ for conditional Shannon entropy; $S(\rho)$ denotes von Neumann entropy. Fisher forms use the derivative of the natural logarithm; entropy Hessians therefore include $1/\ln(2)$. The Schatten norms are $\|X\|_p=(\tr[|X|^p])^{1/p}$ and $\|X\|_\infty$ is the operator norm. The diamond norm is the stabilized induced trace norm,
$\|\Lambda\|_\diamond=\sup_{X\ne0}\| (\id_{A'}\otimes\Lambda)(X)\|_1/\|X\|_1$,
with $|A'|=|A|$ sufficient \cite{Watrous2018}.

We use standard data processing of relative entropy and monotone Fisher metrics \cite{Lindblad1975,Petz1996,HKPR2013}. For the smoothing proof, the purified distance of normalized states is
$P(\rho,\omega)=\sqrt{1-\|\sqrt\rho\sqrt\omega\|_1^2}$.
The max-relative entropy \cite{Datta2009} is
$D_{\max}(\rho\Vert\sigma)=\inf\{a:\rho\le2^a\sigma\}$.
The sandwiched R\'enyi relative entropy of order two
\cite{MLDSFT2013,WWY2014} is
$\widetilde D_2(\rho\Vert\sigma)=\log_2\!\left(\tr[(\sigma^{-1/4}\rho\sigma^{-1/4})^2]\right)$.
The inequalities $D\le\widetilde D_2\le D_{\max}$, smooth asymptotic equipartition, and Uhlmann's extension theorem are used with their standard support conventions \cite{TCR2009,Uhlmann1976,Watrous2018}.

The channel is less noisy than its environment when every input ensemble
$\{p_x,\rho_A^x\}$, with classical label $X$, satisfies
$I(X:B)\ge I(X:E)$ \cite{Watanabe2012,HRF2022}.
Writing $\rho_B^x=\N(\rho_A^x)$ and $\rho_E^x=\E(\rho_A^x)$,
the receiver Holevo information is
$I(X:B)=S(\sum_xp_x\rho_B^x)-\sum_xp_xS(\rho_B^x)$,
and the environment expression uses $\rho_E^x$.
This fixes the information order used in the class separation below;
a single comparison at one anchor state is a weaker statement.

\section{Exact local stability and the geometric operator order}
\label{sm:local:section}

This section proves \namedref{Theorem}{thm:local}. All Fisher forms use
natural logarithms; coherent information is in bits. Inverses are restricted
to the output supports. The outputs of a full-rank input state are full rank on these fixed supports.

\subsection{The entropy Hessian and its tensor growth}

For a state \(\omega>0\) on \(\mathcal H\) and \(Z=Z^{\dag}\) on that space, define
\begin{align}
 \mathcal K_\omega(Z)&=\int_0^\infty
 (\omega+s\one_{\mathcal H})^{-1}Z(\omega+s\one_{\mathcal H})^{-1}\,ds,\qquad
 \mathfrak B_\omega(Z)=\tr\!\left(Z\mathcal K_\omega(Z)\right),\\
 \mathfrak G_\omega(Z)&=\tr\!\left(Z\omega^{-1/2}Z\omega^{-1/2}\right),
 \qquad
 \mathfrak R_\omega(Z)=\tr\!\left(Z\omega^{-1}Z\right).
\end{align}
Here \(\mathfrak B\) and \(\mathfrak R\) are the Bogoliubov--Kubo--Mori
(BKM) and right-logarithmic-derivative (RLD) forms, respectively. These
metrics and their data-processing properties are standard
\cite{Petz1996,HKPR2013,CL2019}. In an eigenbasis
\(\omega=\sum_i\lambda_i|i\rangle\langle i|\),
\begin{align}
 \mathfrak B_\omega(Z)
 &=\sum_{i,j}|Z_{ij}|^2
   \frac{\ln(\lambda_i)-\ln(\lambda_j)}{\lambda_i-\lambda_j},\label{eq:sm:bkm-spectral}\\
 \mathfrak G_\omega(Z)
 &=\sum_{i,j}\frac{|Z_{ij}|^2}{\sqrt{\lambda_i\lambda_j}},\qquad
 \mathfrak R_\omega(Z)
 =\frac12\sum_{i,j}|Z_{ij}|^2(\lambda_i^{-1}+\lambda_j^{-1}).
\end{align}
The continuous value of the divided difference at equality is
\(1/\lambda_i\). Comparison of the logarithmic, geometric, and harmonic
means gives
\begin{equation}\label{eq:sm:metric-order}
 \mathfrak B_\omega(Z)\le\mathfrak G_\omega(Z)\le\mathfrak R_\omega(Z),
 \qquad
 \mathfrak B_\omega(Z)=\mathfrak G_\omega(Z)
 \ \Longleftrightarrow\ [\omega,Z]=0.
\end{equation}
The equality statement follows because the logarithmic mean strictly exceeds
the geometric mean for distinct positive arguments.

\begin{lemma}[Tensor growth of the BKM form]\label{lem:sm:tensor-growth}
For \(\omega>0\), nonzero Hermitian \(Z\), and
\(W=\mathfrak G_\omega(Z)\), define
\begin{equation}\label{eq:sm:log-variance}
 v=\frac1W\sum_{i,j}\frac{|Z_{ij}|^2}{\sqrt{\lambda_i\lambda_j}}
       \left[\ln\!\left(\frac{\lambda_i}{\lambda_j}\right)\right]^2.
\end{equation}
For every integer \(n\ge1\),
\begin{equation}\label{eq:sm:tensor-growth-bound}
 e^{-\sqrt{nv}/2}W^n
 \le\mathfrak B_{\omega^{\otimes n}}(Z^{\otimes n})\le W^n.
\end{equation}
In particular its \(n\)-th root converges to \(W\).
\end{lemma}
\begin{proof}
Introduce a classical random variable with probabilities
\begin{equation}
 \Pr\!\left(L=\ln\!\left(\frac{\lambda_i}{\lambda_j}\right)\right)
 =\frac{|Z_{ij}|^2}{W\sqrt{\lambda_i\lambda_j}},
\end{equation}
combining repeated values. Hermiticity makes this distribution symmetric,
so \(\mathbb E L=0\) and \(\mathbb E L^2=v\). For independent copies
\(L_1,\ldots,L_n\), let \(S_n=\sum_jL_j\). Expanding
Eq.~\eqref{eq:sm:bkm-spectral} in the product eigenbasis gives the exact identity
\begin{equation}
 \mathfrak B_{\omega^{\otimes n}}(Z^{\otimes n})
 =W^n\mathbb E k(S_n),\qquad
 k(s)=\frac{s}{2\sinh(s/2)},\quad k(0)=1.
\end{equation}
Since \(e^{-|s|/2}\le k(s)\le1\), Jensen's inequality and
Cauchy--Schwarz imply
\begin{equation}
 1\ge\mathbb E k(S_n)
 \ge e^{-\mathbb E|S_n|/2}
 \ge e^{-\sqrt{nv}/2}.
\end{equation}
Taking \(n\)-th roots proves the limit.
\end{proof}

The lower comparison is on repeated Hermitian tensor directions. It is not
a Loewner lower bound on the full joint operator space. This distinction
avoids an incorrect tensorization of the BKM kernel.

\subsection{Necessity and separable witnesses}

\begin{proof}[Proof of \namedref{Theorem}{thm:local}: necessity and witnesses]
For a full-rank input state stationary for coherent information, differentiating the entropy gives
\begin{equation}\label{eq:sm:stationarity}
 \E^{\dag}\!\left(\log_2\!\left(\E(\tau_A)\right)\right)
 -\N^{\dag}\!\left(\log_2\!\left(\N(\tau_A)\right)\right)
 =I_{\mathrm c}(\tau_A,\N)\one_A.
\end{equation}
The identity coefficient is fixed by taking the expectation in \(\tau_A\).
Because logarithms of product states add, every \(\tau_A^{\otimes n}\) is
stationary as well. This product-stationarity fact and the entropy-Hessian
method are established tools~\cite{TP2021,WMF2026}. Explicitly, for
traceless Hermitian \(Y\),
\begin{align}
 \left.\frac{d^2}{dt^2}I_{\mathrm c}(\tau_A^{\otimes n}+tY,\N^{\otimes n})\right|_{t=0}
 &=\frac1{\ln(2)}
 \Bigl[\mathfrak B_{[\E(\tau_A)]^{\otimes n}}
       \!\left(\E^{\otimes n}(Y)\right)\nonumber\\
 &\hspace{13mm}
       -\mathfrak B_{[\N(\tau_A)]^{\otimes n}}
       \!\left(\N^{\otimes n}(Y)\right)\Bigr].
 \label{eq:sm:ci-hessian}
\end{align}
If \(\tau_A^{\otimes n}\) is a local maximum at every \(n\), substitute
\(Y=X^{\otimes n}\), where \(\tr(X)=0\), and take \(n\)-th roots.
\namedref{Lemma}{lem:sm:tensor-growth} gives
\begin{equation}
 \langle X,G_E X\rangle\le\langle X,G_B X\rangle.
\end{equation}
Since \(G_B(\tau_A)=G_E(\tau_A)=\one_A\), the quadratic-form difference is
unchanged on replacing a Hermitian \(X\) by
\(X-\tr(X)\tau_A\). Positivity on the traceless subspace therefore extends
to the full Hermitian space. Both superoperators preserve Hermiticity and
are self-adjoint, so it extends to the complex Hilbert--Schmidt space too.
This proves \(G_B\succeq G_E\). Neither full Choi rank nor
Eq.~\eqref{eq:central} was needed for this direction.

Suppose instead that a traceless Hermitian \(X\) has
\begin{equation}
 W_E=\mathfrak G_{\E(\tau_A)}(\E(X))>W_B=\mathfrak G_{\N(\tau_A)}(\N(X))>0.
\end{equation}
Let \(v_E\) be Eq.~\eqref{eq:sm:log-variance} for
\((\omega,Z)=(\E(\tau_A),\E(X))\). The Hessian in
Eq.~\eqref{eq:sm:ci-hessian} is strictly positive for \(Y=X^{\otimes n}\)
whenever
\begin{equation}\label{eq:sm:witness-length}
 n>\frac{v_E}{4\ln^2(W_E/W_B)}.
\end{equation}
Indeed, Eq.~\eqref{eq:sm:tensor-growth-bound} then gives
\(e^{-\sqrt{nv_E}/2}W_E^n>W_B^n\). Stationarity and Taylor expansion
imply a strict coherent-information gain for all sufficiently small
nonzero perturbations \(\varepsilon X^{\otimes n}\). If \(W_B=0<W_E\),
the one-use Hessian is already positive.

Choose \(a>0\) such that \(\tau_A\pm aX\ge0\). The witnesses are fully
separable, as the following exact expansion shows:
\begin{equation}\label{eq:sm:separable-witness}
 \tau_A^{\otimes n}+\varepsilon X^{\otimes n}
 =2^{-n}\sum_{\boldsymbol s\in\{\pm1\}^n}
 \left(1+\frac{\varepsilon}{a^n}\prod_{j=1}^n s_j\right)
 \bigotimes_{j=1}^n(\tau_A+a s_jX),\qquad |\varepsilon|\le a^n.
\end{equation}
All coefficients are nonnegative and sum to one; expansion of the product
and summation of signs proves the equality. Tracing out any site removes
the perturbation because \(\tr(X)=0\).
If \(\tau_A\) is a global one-use optimizer, a positive Hessian proves
\(Q^{(1)}(\N^{\otimes n})>nQ^{(1)}(\N)\), and hence
\(Q(\N)>Q^{(1)}(\N)\). Conversely, equality of capacity and one-use
coherent information makes every product optimizer global, so the geometric
order is necessary.

\end{proof}

\subsection{Sufficiency for strict local maxima}

\begin{proof}[Proof of \namedref{Theorem}{thm:local}: sufficiency]

Under Eq.~\eqref{eq:central}, every
\(\N^{\otimes n}(Y)\) commutes with \([\N(\tau_A)]^{\otimes n}\): expand
\(Y\) as a sum of product operators and apply the one-use commutation
relation term by term. Consequently \(\mathcal K_{[\N(\tau_A)]^{\otimes n}}\)
and \(\mathcal S_{[\N(\tau_A)]^{\otimes n}}\) agree on this range.
Using the tensorization of positive-semidefinite order, which is valid for
the positive Hilbert--Schmidt operators \(G_B,G_E\), gives
\begin{align}
 (\E^{\otimes n})^{\dag}
 \mathcal K_{[\E(\tau_A)]^{\otimes n}}\E^{\otimes n}
 &\preceq G_E^{\otimes n}\preceq G_B^{\otimes n}\nonumber\\
 &= (\N^{\otimes n})^{\dag}
 \mathcal K_{[\N(\tau_A)]^{\otimes n}}\N^{\otimes n}.
 \label{eq:sm:tensor-hessian-order}
\end{align}
This proves a nonpositive Hessian. We next prove that it is negative
definite even if the middle comparison has a kernel.

Two RLD facts supply this step; both are established in
Ref.~\cite[Lemmas 5.7 and 5.8]{IGAMS2026}. We include their short proofs
to make the strictness argument explicit. For a full-Choi channel, a
minimal complementary channel has a representation
\begin{equation}\label{eq:sm:complement-congruence}
 \E(X)=M(X\otimes\one_B)M^{\dag},
 \qquad M^{\dag}M=(\Gamma^{\N})^{\mathsf T},
\end{equation}
with \(M\) invertible. Here \(\mathsf T\) is the full matrix transpose
in the product basis defining the Choi matrix; this basis identifies the
input copy $A'$ with $A$ in Eq.~\eqref{eq:sm:complement-congruence}.
To verify the representation,
choose minimal Kraus operators \(A_i\) and set
\(M_{i,(a,b)}=(A_i)_{b,a}\). Then its \((i,j)\) entry is
\(\tr(A_iXA_j^{\dag})\), and full Choi rank makes the square matrix \(M\)
invertible. Thus, for \(\rho>0\),
\begin{equation}
 \E(Z)^{\dag}\E(\rho)^{-1}\E(Z)
 =\E\!\left(Z^{\dag}\rho^{-1}Z\right).
\end{equation}
Trace preservation proves
\begin{equation}\label{eq:sm:rld-isometry}
 \mathfrak R_{\E(\rho)}(\E(Z))=\mathfrak R_\rho(Z)
 \qquad (Z=Z^{\dag}).
\end{equation}

Next set \(c=|B|\lambda_{\min}(\Gamma^{\N})>0\). Since
\(\tr_B(\Gamma^{\N})=\one_{A'}\), one has \(c\le1\), and for \(c<1\),
\begin{equation}
 \N=c\R_{\pi_B}+(1-c)\mathcal M,
 \qquad \R_{\pi_B}(X)=\tr(X)\pi_B,
 \quad \pi_B=\one_B/|B|,
\end{equation}
for a channel \(\mathcal M\). Hence \(\N^{\otimes n}\) has a replacer
component of weight \(c^n\). Joint convexity and data processing of the
RLD form imply, for \(\tr(Y)=0\),
\begin{equation}\label{eq:sm:rld-contraction}
 \mathfrak R_{[\N(\tau_A)]^{\otimes n}}(\N^{\otimes n}(Y))
 \le(1-c^n)\mathfrak R_{\tau_A^{\otimes n}}(Y).
\end{equation}
These standard metric properties can also be read from the variational
identity
\[
 \tr\!\left(Z^{\dag}\omega^{-1}Z\right)
 =
 \sup_H\left\{
 2\operatorname{Re}\tr\!\left(Z^{\dag}H\right)
 -\tr\!\left(H^{\dag}\omega H\right)\right\}.
\]
Joint convexity follows by taking a supremum of affine functions, and data
processing follows from Schwarz's inequality for the unital adjoint of a
channel. If \(c=1\), the receiver is itself a replacer and
Eq.~\eqref{eq:sm:rld-contraction} holds directly.

If a nonzero traceless \(Y\) had zero coherent-information Hessian,
both comparisons in Eq.~\eqref{eq:sm:tensor-hessian-order} would be equalities
on \(Y\). The first and Eq.~\eqref{eq:sm:metric-order} force
\(\bigl[[\E(\tau_A)]^{\otimes n},\E^{\otimes n}(Y)\bigr]=0\). Applying
Eqs.~\eqref{eq:sm:metric-order}, \eqref{eq:sm:rld-isometry}, and
\eqref{eq:sm:rld-contraction} then yields
\begin{align}
 \langle Y,G_E^{\otimes n}Y\rangle
 &=\mathfrak R_{[\E(\tau_A)]^{\otimes n}}(\E^{\otimes n}(Y))
 =\mathfrak R_{\tau_A^{\otimes n}}(Y)\\
 &>\mathfrak R_{[\N(\tau_A)]^{\otimes n}}(\N^{\otimes n}(Y))
 \ge\langle Y,G_B^{\otimes n}Y\rangle,
\end{align}
contradicting \(G_B^{\otimes n}\succeq G_E^{\otimes n}\).
Every Hessian is therefore negative definite. At each fixed blocklength,
the full rank of \(\tau_A^{\otimes n}\) and finite-dimensional Taylor expansion
make it a strict local maximizer. This proves (i)$\Rightarrow$(ii)
$\Rightarrow$(iii); the necessity argument proves (iii)$\Rightarrow$(i).
No uniform lower bound on the sizes of these local neighborhoods is claimed.

\end{proof}

\subsection{Depolarizing illustration and an unbounded local detection length}
\label{sm:depol-local}

Consider \(\mathcal D_p(\rho)=(1-p)\rho+
(p/3)\sum_{j=1}^3\sigma_j\rho\sigma_j\), with total Pauli error probability
\(p\in(0,1)\). Its Choi matrix is positive definite. At the anchor
\(\pi_A=\one_A/2\), covariance gives stationarity and
\(\mathcal D_p(\pi_A)=\pi_B=\one_B/2\). Put
\begin{equation}
 a=1-p,\qquad b=p/3,\qquad
 \lambda=1-4p/3,\qquad g=2\sqrt{ab}+2b.
\end{equation}
In the Pauli Kraus basis,
\(\mathcal D_p^c(\pi_A)=\operatorname{diag}(a,b,b,b)\).
For each tangent \(X_j=\sigma_j/2\), the complementary output has
off-diagonal pairs of magnitudes \(\sqrt{ab}\) and \(b\). Consequently
\begin{align*}
 \mathfrak G_{\mathcal D_p(\pi_A)}
 \!\left(\mathcal D_p(X_j)\right)&=\lambda^2,\\
 \mathfrak G_{\mathcal D_p^c(\pi_A)}
 \!\left(\mathcal D_p^c(X_j)\right)&=g.
\end{align*}
Pauli covariance makes both quadratic forms diagonal and identical along
the three axes. Thus the exact local criterion is \(g\le\lambda^2\).
Its nonzero crossing in \(0<p<3/4\) satisfies
\begin{equation}\label{eq:sm:depol-local-threshold}
 \lambda_0^3+\lambda_0^2=1,
 \qquad p_{\mathrm g}=\tfrac34(1-\lambda_0)
 =0.18384175031498043\ldots.
\end{equation}
For verification, write
\(g=\tfrac12[1-\lambda+\sqrt{(1+3\lambda)(1-\lambda)}]\).
On the relevant branch \(\lambda\ge1/2\), squaring the equality gives
\(4\lambda(\lambda^3+\lambda^2-1)=0\); the cubic is strictly increasing for
\(\lambda>0\). For \(\lambda<1/2\), the unsquared inequality fails, so
there are no additional crossings in the physical interval. At \(p_{\mathrm g}\),
\(G_B=G_E\), but every finite-block Hessian is nevertheless negative
definite by \namedref{Theorem}{thm:local}.

This gives a simple failure of finite truncations of the local problem.
For each fixed \(m\), continuity of the finitely many Hessians at
\(p=p_{\mathrm g}\) gives \(\delta_m>0\) such that \(\pi_A^{\otimes k}\) is a
strict local maximizer for every \(k\le m\) and
\(p\in[p_{\mathrm g},p_{\mathrm g}+\delta_m)\). Yet every \(p>p_{\mathrm g}\) violates the geometric
order and is unstable at some larger blocklength. Hence the smallest
blocklength with a positive Hessian diverges as \(p\downarrow p_{\mathrm g}\).
This is a statement about local stability, not a proof that hashing is
globally optimal below \(p_{\mathrm g}\). The decimal value already appears in
Ref.~\cite[v1, Table 6]{MF2026}; the all-block local characterization and its
strict endpoint property are the consequences established here.

\subsection{A global one-use bound and a full interval of strict regularization}
\label{sm:depol-global}

To turn the preceding local instability into a capacity statement, one must
check that \(\pi_A\) is a global one-use optimizer. We give an elementary
proof on the interval needed here.

\begin{proposition}[One-use depolarizing optimum]\label{prop:sm:depol-one-use}
The depolarizing channel satisfies the standard formula \cite[Sec.~5]{BauschLeditzky2020}
\begin{align}
 Q^{(1)}(\mathcal D_p)
 &=\max\!\left\{0,I_{\mathrm c}(\pi_A,\mathcal D_p)\right\},
 \qquad \frac9{50}\le p\le\frac{19}{100},\nonumber\\
 I_{\mathrm c}(\pi_A,\mathcal D_p)
 &=1-h_2(p)-p\log_2(3).
 \label{eq:sm:depol-one-use}
\end{align}
\end{proposition}
The formula itself is not claimed as new. The proof is included to avoid
replacing a global optimization by a local or numerical check.

\begin{proof}
Unitary covariance reduces all inputs to \(\rho_r=(\one_A+r\sigma_3)/2\),
\(0\le r\le1\). In addition to \(a=1-p\), \(b=p/3\), and \(\lambda=a-b\),
set \(s=a+b\), \(c=\lambda/s\), \(u=c^2\), and \(\vartheta=1-u\).
The receiver eigenvalues are \((1\pm\lambda r)/2\), while the environment
has eigenvalues
\begin{equation}
 \frac{s}{2}\left(1\pm\sqrt{u+\vartheta r^2}\right),
 \qquad b(1+r),\quad b(1-r).
\end{equation}
This follows by diagonalizing the two \(2\times2\) blocks in the Pauli
Kraus representation. Hence
\begin{align}
 f(r):=I_{\mathrm c}(\rho_r,\mathcal D_p)
 &=h_2\!\left(\frac{1+\lambda r}{2}\right)-h_2(s)
 -s\,h_2\!\left(\frac{1+\sqrt{u+\vartheta r^2}}2\right)
 -2b\,h_2\!\left(\frac{1+r}2\right),\label{eq:sm:depol-radial}\\
 f(0)&=I_{\mathrm c}(\pi_A,\mathcal D_p),\qquad f(1)=0.
\end{align}
Introduce
\begin{equation}
 A(v)=\frac{\operatorname{artanh}(\sqrt v)}{\sqrt v}
 =\int_0^1\frac{dt}{1-vt^2}
 =\sum_{k=0}^\infty\frac{v^k}{2k+1},\qquad A(0)=1.
\end{equation}
Differentiation of Eq.~\eqref{eq:sm:depol-radial} gives, for \(0<r<1\),
\begin{equation}\label{eq:sm:depol-derivative}
 \frac{f'(r)\ln(2)}{r}
 =-\lambda^2A(\lambda^2r^2)
   +\frac{4ab}{s}A(u+\vartheta r^2)+2bA(r^2).
\end{equation}

We show that the right side divided by \(A(\lambda^2r^2)>0\) is increasing
in \(r^2\). We use the classical coefficient-ratio criterion
\cite[Lemma 1]{BK1955}: if positive-coefficient power series
\(B(v)=\sum b_kv^k\), \(C(v)=\sum c_kv^k\) have nondecreasing ratios
\(b_k/c_k\), then \(B/C\) is nondecreasing, because
\begin{equation}
 B'C-BC'=
 \sum_{j>k}(j-k)(b_jc_k-b_kc_j)v^{j+k-1}\ge0.
\end{equation}
The ratio \(A(v)/A(\lambda^2v)\) meets this criterion immediately.
For \(A(u+\vartheta v)=\sum b_kv^k\), its integral representation and the
substitution \(w=\vartheta t^2/(1-ut^2)\) give
\begin{equation}
 b_k=\int_0^1\frac{w^{k-1/2}}{2\sqrt{\vartheta+uw}}\,dw.
\end{equation}
Integration by parts yields
\begin{equation}
 m_k:=(2k+1)b_k
 =1+\int_0^1\frac{u\,w^{k+1/2}}{2(\vartheta+uw)^{3/2}}\,dw.
\end{equation}
Thus \(m_k\) is the \(k\)-th moment of a positive measure on \([0,1]\),
including an atom of weight one at \(w=1\). Cauchy--Schwarz makes
\(m_{k+1}/m_k\) nondecreasing. Therefore the coefficient ratios
\(m_k/\lambda^{2k}\) are nondecreasing provided that
\begin{equation}\label{eq:sm:depol-scalar-condition}
 \frac{m_1}{m_0}=\frac{3\vartheta A'(u)}{A(u)}\ge\lambda^2
 \quad\Longleftrightarrow\quad
 [3(1-u)+2u\lambda^2]A(u)\le3,
\end{equation}
where \(A'(u)=[(1-u)^{-1}-A(u)]/(2u)\).

The last inequality holds uniformly on the stated parameter interval.
Indeed,
\begin{equation}
 \frac{112}{131}\le c\le\frac{19}{22},\qquad
 0<\lambda\le\frac{19}{25},\qquad
 A(c^2)=\frac1{2c}
 \ln\!\left(\frac{1+c}{1-c}\right)<\frac{393}{224}.
\end{equation}
For the logarithmic bound, \((1+c)/(1-c)\le41/3<e^3\); the latter
strict inequality follows already from
\(e^3>1+3+3^2/2!+3^3/3!+3^4/4!=131/8\).
All remaining estimates are rational:
\begin{align}
 [3(1-u)+2u\lambda^2]A(u)
 &<\left[3\left(1-\left(\frac{112}{131}\right)^2\right)
 +2\left(\frac{19}{22}\right)^2\left(\frac{19}{25}\right)^2\right]
 \frac{393}{224}\\
 &=3-\frac{320632707}{4438280000}<3.
\end{align}
This proves Eq.~\eqref{eq:sm:depol-scalar-condition}. Both ratios
\(A(u+\vartheta v)/A(\lambda^2v)\) and \(A(v)/A(\lambda^2v)\) are consequently
increasing. Equation~\eqref{eq:sm:depol-derivative} shows that \(f'\)
can change sign only from negative to positive. The global maximum of
\(f\) is therefore at \(r=0\) or \(r=1\), proving
Eq.~\eqref{eq:sm:depol-one-use}.
\end{proof}

Let \(p_{\mathrm h}\) be the unique root of
\(I_{\mathrm c}(\pi_A,\mathcal D_p)=0\) in \((0,3/4)\).
It satisfies \(p_{\mathrm h}=0.18928962491523176\ldots\).
For completeness,
\[
 \frac{d}{dp}I_{\mathrm c}(\pi_A,\mathcal D_p)
 =\log_2\!\left(\frac{p}{3(1-p)}\right)<0
 \qquad (0<p<3/4).
\]
Moreover,
\(I_{\mathrm c}(\pi_A,\mathcal D_{9/50})>0>
I_{\mathrm c}(\pi_A,\mathcal D_{19/100})\).
The endpoint signs can be verified without floating-point assumptions by
\begin{equation}
 2\sum_{k=0}^{M-1}\frac{z^{2k+1}}{2k+1}
 \le\ln(x)\le
 2\sum_{k=0}^{M-1}\frac{z^{2k+1}}{2k+1}
 +\frac{2z^{2M+1}}{(2M+1)(1-z^2)},\quad
 z=\frac{x-1}{x+1},\quad x>1.
\end{equation}
For \(M=200\), these bounds give
\begin{align*}
 0.03462
 &<I_{\mathrm c}(\pi_A,\mathcal D_{9/50})<0.03464,\\
 -0.00262
 &<I_{\mathrm c}(\pi_A,\mathcal D_{19/100})<-0.00261,\\
 0.00475823
 &<I_{\mathrm c}(\pi_A,\mathcal D_{47/250})<0.00475824.
\end{align*}
The cubic in Eq.~\eqref{eq:sm:depol-local-threshold} is positive at
\(\lambda=189/250\) and negative at \(\lambda=283/375\), with respective
values \(56519/15625000\) and \(-35813/52734375\). Thus
\(0.183<p_{\mathrm g}<0.184<0.188<p_{\mathrm h}<0.19\).

Since \(p_{\mathrm g}>9/50\), \(p_{\mathrm h}<19/100\), and the geometric order fails
at every \(p>p_{\mathrm g}\), \namedref{Theorem}{thm:local} now gives the
capacity consequence.

\begin{corollary}[Strict regularization above the local boundary]\label{cor:sm:regularization}
\begin{equation}\label{eq:sm:depol-regularization-interval}
 Q(\mathcal D_p)>Q^{(1)}(\mathcal D_p)
 =I_{\mathrm c}(\pi_A,\mathcal D_p)
 \qquad\text{for every }p_{\mathrm g}<p\le p_{\mathrm h}.
\end{equation}
\end{corollary}
This proves strict regularization throughout an interval, rather than only
at a numerically chosen channel. At \(p=p_{\mathrm h}\), \(\pi_A\) remains
a global one-use optimizer with value zero, so the same argument proves
strictly positive quantum capacity there. Equation~\eqref{eq:sm:separable-witness}
supplies finite witnesses with every proper marginal maximally mixed.
These statements do not give the exact quantum capacity above \(p_{\mathrm g}\),
or prove that the required input correlations yield a practically large
rate improvement.

\subsection{A polynomial tensor bound and shorter finite witnesses}
\label{sm:analytic:polynomial}

The subexponential estimate in \namedref{Lemma}{lem:sm:tensor-growth} can
be strengthened to a polynomial estimate. This does not require a
lattice assumption or a central limit theorem.
Retain the symmetric random variable $L$ from that lemma, and write
\[
 v=\mathbb E L^2,\qquad
 A_L=\mathbb E e^{-|L|/2},\qquad
 k(s)=\frac{s}{2\sinh(s/2)},\quad k(0)=1.
\]
\begin{lemma}[Polynomial tensor-growth bound]\label{lem:sm:polynomial}
For every $a>0$ and every integer $n\ge1$,
\begin{equation}
 \mathbb E k(L_1+\cdots+L_n)
 \ge
 \frac{9A_Lk(a)}
 {16[1+(2\sqrt2/a)\sqrt{nv}]}.
 \label{sm:analytic:polynomialbound}
\end{equation}
In particular, the nonmultiplicative BKM factor loses at most an
inverse square root in the blocklength. When $v=0$ the factor equals
one exactly.
\end{lemma}

\begin{proof}
For $v>0$ and $n=2m$, symmetry permits
the representation $L_1+\cdots+L_{2m}=T_m-T'_m$, where $T_m,T'_m$
are independent sums of $m$ copies of $L$.
Chebyshev's inequality gives
$\Pr(|T_m|\le2\sqrt{mv})\ge3/4$.
Partition this interval into $J$ intervals of length at most $a$,
where $J\le1+4\sqrt{mv}/a$.
If their probabilities are $p_1,\ldots,p_J$, then
\[
 \Pr(T_m,T'_m\text{ lie in the same interval})
 =\sum_{j=1}^Jp_j^2
 \ge\frac{(\sum_jp_j)^2}{J}
 \ge\frac9{16J}.
 \]
On this event $|T_m-T'_m|\le a$. The function $k$ is even,
positive, and decreasing on the positive axis, proving the even-$n$
bound without the factor $A_L\le1$.
For odd $n\ge3$, use
\[
 \left|\frac{d}{ds}\ln(k(s))\right|\le\frac12,
 \qquad
 k(s+\ell)\ge e^{-|\ell|/2}k(s).
\]
The derivative bound follows, for $s>0$, from
$0\le\frac12\coth(s/2)-1/s\le1/2$; the upper inequality uses
$\coth x=1+2/(e^{2x}-1)\le1+1/x$.
Adding the last independent increment gives the factor $A_L$.
Finally $\mathbb E k(L)\ge A_L$ proves the claimed bound for $n=1$.
\end{proof}

For the geometric-order violation in
Eq.~\eqref{eq:sm:witness-length}, set
$\delta=\ln(W_E/W_B)>0$, and let $v_E,A_E$ describe the
environmental spectral variable. Taking $a=1$ in
Eq.~\eqref{sm:analytic:polynomialbound} gives
\begin{equation}
 \mathfrak B_{[\E(\tau_A)]^{\otimes n}}
 \!\left([\E(X)]^{\otimes n}\right)
 \ge \frac{c_X}{\sqrt n}\,W_E^n,\qquad
 c_X=\frac{9A_Ek(1)}{16(1+2\sqrt{2v_E})}>0.
 \label{sm:analytic:witnessprefactor}
\end{equation}
Thus a positive coherent-information Hessian is guaranteed by the
fully explicit inequality
\begin{equation}
 n\delta>\tfrac12\ln(n)+\ln(1/c_X).
 \label{sm:analytic:shortwitness}
\end{equation}
For $0<\delta\le1$, one sufficient integer is
\begin{equation}
 n=
 \left\lceil
 \frac{L+\frac12\ln(2L+2)+1}{\delta}
 \right\rceil,\qquad
 L=\ln\!\left(\frac1{c_X\sqrt\delta}\right).
 \label{sm:analytic:explicitwitness}
\end{equation}
Indeed $L\ge0$, and $t=L+\frac12\ln(2L+2)+1$ satisfies
$1\le t\le2L+2$ and
$t-\frac12\ln(t)\ge L+1$.
The function $u-\frac12\ln(u)$ is increasing for $u\ge1$,
so rounding up preserves the strict inequality.
For $\delta>1$, replace it by $1$ in this sufficient bound.
Along a family where $c_X$ stays bounded below, the witness length
is therefore
\[
 O\!\left(\delta^{-1}\ln(1/\delta)\right),
 \qquad\delta\downarrow0,
\]
improving the earlier $O(\delta^{-2})$ estimate. The same
fully separable witnesses and fixed proper marginals still apply.

\subsection{The complete finite-block Hessian for Pauli channels}
\label{sm:analytic:paulispectrum}

Let
$\mathcal P_{p,A\to B}(X)=
\sum_{\alpha=0}^3p_\alpha\sigma_\alpha X\sigma_\alpha$
with all $p_\alpha>0$, and use the Pauli labels as the group
$\mathbb Z_2^2$, with phases omitted from the label addition.
For $j\ne0$, define
\begin{equation}
 \lambda_j=p_0+p_j-p_k-p_l,\qquad
 g_j=\sum_{\alpha=0}^3\sqrt{p_\alpha p_{\alpha\oplus j}}
 =2(\sqrt{p_0p_j}+\sqrt{p_kp_l}),
 \quad \{j,k,l\}=\{1,2,3\}.
 \label{sm:analytic:pauliparameters}
\end{equation}
Let $L_j$ have the symmetric distribution
\begin{equation}
 \Pr\!\left(L_j=
 \ln\!\left(\frac{p_\alpha}{p_{\alpha\oplus j}}\right)\right)
 =\frac{\sqrt{p_\alpha p_{\alpha\oplus j}}}{g_j},
 \label{sm:analytic:pauliloglaw}
\end{equation}
combining equal values.
For a Pauli string $\boldsymbol s=(s_1,\ldots,s_n)$, let
$S(\boldsymbol s)=\{r:s_r\ne0\}$ and
$F_{\boldsymbol s}=2^{-n/2}\bigotimes_r\sigma_{s_r}$.
The nonidentity $F_{\boldsymbol s}$ form an orthonormal basis of
the traceless Hermitian inputs.

\begin{proposition}[The complete Pauli Hessian]\label{prop:sm:pauli-hessian}
At the maximally mixed input, the entire coherent-information
Hessian is diagonal in this basis:
\begin{align}
 &\left[D^2 I_{\mathrm c}(\pi_A^{\otimes n},\mathcal P_p^{\otimes n})\right]
 _{\boldsymbol s,\boldsymbol t}
 \nonumber\\
 &\quad=
 \frac{2^n}{\ln(2)}\,\delta_{\boldsymbol s,\boldsymbol t}
 \Biggl[
 \left(\prod_{r\in S(\boldsymbol s)}g_{s_r}\right)
 \mathbb E k\!\left(\sum_{r\in S(\boldsymbol s)}L_{s_r}^{(r)}\right)
 \nonumber\\
 &\hspace{35mm}-
 \prod_{r\in S(\boldsymbol s)}\lambda_{s_r}^{\,2}
 \Biggr].
 \label{sm:analytic:fullpaulihessian}
\end{align}
The variables in the expectation are independent.
\end{proposition}

\begin{proof}
Use the Pauli Kraus complement
\[
 [\mathcal P_p^c(X)]_{\alpha\beta}
 =\sqrt{p_\alpha p_\beta}\operatorname{tr}(\sigma_\alpha X\sigma_\beta),
\]
whose anchor output is
$\mathcal P_p^c(\pi_A)=\operatorname{diag}(p)$.
For $X=\sigma_j/2$, its only nonzero entries have
$\beta=\alpha\oplus j$ and modulus
$\sqrt{p_\alpha p_{\alpha\oplus j}}$.
Different Pauli strings therefore occupy disjoint matrix-entry
supports in the environmental eigenbasis.
The BKM operator is diagonal on matrix entries in that basis, so
all mixed Hessian entries vanish. Receiver images are also
orthogonal Pauli strings.
An identity factor in the input direction contributes the anchor
$\mathcal P_p^c(\pi_A)$ at the environment and
$\mathcal P_p(\pi_A)=\pi_B$ at the receiver. Appending
an anchor factor leaves the BKM quadratic form unchanged:
\[
 \mathfrak B_{\omega\otimes\zeta}(Z\otimes\zeta)
 =\mathfrak B_\omega(Z),
\]
as follows by expanding in product eigenbases and summing the
eigenvalues of $\zeta$. The repeated-direction calculation applied
to the remaining sites gives
Eq.~\eqref{sm:analytic:fullpaulihessian}. The factor $2^n$ converts
the direction $\bigotimes_r\sigma_{s_r}/2^n$ to the normalized
Hilbert--Schmidt basis.
\end{proof}

For depolarizing noise, put
\[
 a=1-p,\quad b=p/3,\quad
 \lambda=1-4p/3,\quad
 g=2\sqrt{ab}+2b,\quad
 q=\frac{\sqrt{ab}}g,\quad
 \ell=\ln(a/b).
\]
All three active axes have the same distribution
$\Pr(J=\pm1)=q$, $\Pr(J=0)=1-2q$, with $L=\ell J$.
Writing
\[
 F_m(p)=\mathbb E k(\ell[J_1+\cdots+J_m]),
\]
the eigenvalue at Pauli weight $m$ is exactly
\begin{equation}
 \frac{2^n}{\ln(2)}\,[g^mF_m(p)-\lambda^{2m}],
 \qquad
 \text{multiplicity }\binom nm3^m,
 \quad 1\le m\le n.
 \label{sm:analytic:depolhessian}
\end{equation}
For $p_{\mathrm g}<p<3/4$, the first blocklength admitting any positive
Hessian direction is therefore
\begin{equation}
 n_{\mathrm{loc}}(p)=
 \min\{m\ge1:g(p)^mF_m(p)>\lambda(p)^{2m}\}.
 \label{sm:analytic:nloc}
\end{equation}
A repeated Pauli direction attains this first instability; arbitrary
linear combinations of directions cannot reveal it at a smaller
blocklength. This is a full Hessian statement, not an inference
from selected numerical directions.

\subsection{An analytic law for the diverging detection length}
\label{sm:analytic:scaling}

Fix a compact noise interval about $p_{\mathrm g}$, contained in
$(0,3/4)$. On it $q$ is bounded away from $0$ and $1/2$, and
$\ell$ is bounded away from zero. Define the positive analytic function
\begin{equation}
 C(p)=\frac{1}{\sqrt{4\pi q(p)}}
 \sum_{s\in\mathbb Z}k(s\ell(p))
 =
 \frac{1+\sum_{s\ge1}s\ell(p)/\sinh[s\ell(p)/2]}
 {\sqrt{4\pi q(p)}}.
 \label{sm:analytic:C}
\end{equation}
The series and its derivatives converge absolutely and uniformly
on the fixed interval. Then, uniformly on that interval,
\begin{equation}
 F_m(p)=\frac{C(p)}{\sqrt m}
 \left(1+\frac{c_1(p)}m+O(m^{-2})\right)
 \label{sm:analytic:laplace}
\end{equation}
for a bounded analytic function $c_1$.
The first-order consequence $F_m=C(p)m^{-1/2}[1+O(m^{-1})]$
already suffices for the threshold expansions below.

For completeness, this follows from an elementary Fourier integral.
The characteristic function of $J$ is
$\varphi_p(t)=1-2q+2q\cos t$. Put
$K_p(t)=\sum_{s\in\mathbb Z}k(s\ell)e^{-ist}$.
Fourier inversion gives
\begin{equation}
 F_m(p)=\frac1{2\pi}\int_{-\pi}^{\pi}
       \varphi_p(t)^mK_p(t)\,dt.
 \label{sm:analytic:fourier}
\end{equation}
Away from any fixed neighborhood of $0$,
$|\varphi_p(t)|\le1-c$ uniformly for some $c>0$.
Near zero,
$\ln(\varphi_p(t))=-qt^2+O(t^4)$ and
$K_p(t)=K_p(0)+O(t^2)$, uniformly in $p$.
Set $t=u/\sqrt m$. The Gaussian leading integral is
$K_p(0)/\sqrt{4\pi q m}$, proving the leading coefficient
in Eq.~\eqref{sm:analytic:C}.
Expanding the two even analytic functions through the next even
orders gives Eq.~\eqref{sm:analytic:laplace}; the discarded terms
are bounded by Gaussian moments.
One can justify the expansion uniformly by splitting the integral
at $|t|=m^{-2/5}$: the exterior is exponentially small, and the
Taylor remainder in the interior is dominated by a Gaussian times
a polynomial. The same argument permits one derivative in $p$.
No numerical root estimate or external limit theorem is required.

Let $\delta(p)=\ln\!\left(g(p)/\lambda(p)^2\right)$ and
$C_0=C(p_{\mathrm g})$.
The algebraic definition of $p_{\mathrm g}$ gives
\begin{equation}
 \alpha:=\delta'(p_{\mathrm g})
 =\frac{4(3-\lambda_0^2)}
 {3\lambda_0^2(2\lambda_0^2+\lambda_0-1)}>0,
 \qquad\lambda_0^3+\lambda_0^2=1.
 \label{sm:analytic:alpha}
\end{equation}
For every sufficiently large $m$, the equation
$g(p)^mF_m(p)=\lambda(p)^{2m}$ has a unique root $p_m$ in a
fixed sufficiently small neighborhood above $p_{\mathrm g}$.
To see this, define the logarithmic ratio
\[
 R_m(p)=\ln\!\left(\frac{g(p)^mF_m(p)}{\lambda(p)^{2m}}\right)
       =m\delta(p)+\ln F_m(p).
\]
Its derivative is
$R_m'(p)=m\delta'(p)+C'(p)/C(p)+O(m^{-1})>0$ there.
Moreover, $R_m(p_{\mathrm g})<0$, while $R_m(p)>0$ at any fixed
nearby larger $p$ for sufficiently large $m$.
Equation~\eqref{sm:analytic:laplace} yields the analytic expansion
\begin{equation}
 p_m-p_{\mathrm g}
 =
 \frac{\ln(m)-2\ln(C_0)}{2\alpha m}
 +O\!\left(\frac{(\ln(m))^2}{m^2}\right).
 \label{sm:analytic:pn}
\end{equation}

The first detecting blocklength itself obeys the more precise law
\begin{equation}
 n_{\mathrm{loc}}(p)=
 \frac{
 \ln(1/\delta)+\ln\!\bigl(\ln(1/\delta)\bigr)-\ln(2C_0^2)+o(1)}
 {2\delta},
 \qquad p\downarrow p_{\mathrm g},\quad \delta=\delta(p).
 \label{sm:analytic:nlocasymptotic}
\end{equation}
In particular,
\begin{equation}
 n_{\mathrm{loc}}(p)\sim
 \frac{\ln\!\left(1/(p-p_{\mathrm g})\right)}
 {2\alpha(p-p_{\mathrm g})}.
 \label{sm:analytic:nlocleading}
\end{equation}

We give the minimality argument, since an asymptotic along one
chosen sequence would not establish a first detection length.
At $p_{\mathrm g}$, every finite-block Hessian is strictly negative,
so each finite set of weights remains negative in a neighborhood.
For larger weights, Eq.~\eqref{sm:analytic:laplace} gives uniform
bounds by positive constants times $m^{-1/2}$.
Writing $L=\ln(1/\delta)$, these bounds imply that no weight up to
$(1-\epsilon)L/(2\delta)$ is positive, and that weight
$\lceil(1+\epsilon)L/(2\delta)\rceil$ is positive, for any fixed
$\epsilon>0$ and all sufficiently small $\delta$.
To see the first assertion uniformly over the intervening weights,
the upper bound for their logarithmic ratio is
$m\delta-\frac12\ln(m)+\ln(C_{\max})$, a convex function of $m$.
Its maximum on an interval is attained at an endpoint; choose
the lower endpoint large enough that its value is negative,
and use the stated asymptotic at the upper endpoint.
This first proves $n_{\mathrm{loc}}\sim L/(2\delta)$.

Now let $n=n_{\mathrm{loc}}(p)$. By minimality, the ratio is at most one
at $n-1$ and exceeds one at $n$.
Equation~\eqref{sm:analytic:laplace} implies that the difference of
these two logarithmic ratios is $\delta+O(1/n)=o(1)$.
Thus the logarithmic ratio at $n$ is $o(1)$, and
\[
 2n\delta=\ln(n)-2\ln(C_0)+o(1).
\]
Substitute $n\sim L/(2\delta)$ in the logarithm:
$\ln(n)=L+\ln(L)-\ln(2)+o(1)$.
This proves Eq.~\eqref{sm:analytic:nlocasymptotic}.
These statements concern the first positive Hessian. They do not
exclude a distant coherent-information improvement at a smaller
blocklength.

\subsection{Actual one-check CSS codes and a strict local--global separation}
\label{sm:analytic:csslength}

For the depolarizing channel consider the one-check CSS
code state
\[
 \rho_n=2^{-n}(\one_{A^n}+\sigma_z^{\otimes n}).
\]
Its stabilizer is generated by $\sigma_z^{\otimes n}$.
Recall that
$I_{\mathrm c}(\pi_A,\mathcal D_p)=1-h_2(p)-p\log_2(3)$.
Define the even entropy kernel
\begin{equation}
 u(s)=\cosh(s/2)\,
 h_2\!\left(\frac1{1+e^s}\right),\qquad u(0)=1.
 \label{sm:analytic:entropykernel}
\end{equation}
The exact one-check calculation gives
\begin{align}
 I_{\mathrm c}(\rho_n,\mathcal D_p^{\otimes n})-nI_{\mathrm c}(\pi_A,\mathcal D_p)
 &=g(p)^n U_n(p)-d_n(p),\nonumber\\
 U_n(p)&=\mathbb E u(\ell[J_1+\cdots+J_n]),\nonumber\\
 d_n(p)&=1-h_2\!\left(\frac{1+\lambda(p)^n}{2}\right).
 \label{sm:analytic:cssgain}
\end{align}
This formula is also obtained directly by pairing complementary
Pauli-error strings; the general one-check formula is proved in the
Pauli-channel comparison section.
In particular, all quantities here are entropies of explicitly
diagonalizable states.

\paragraph{A positive Fourier representation.}
The entropy kernel is the characteristic function of a positive
probability density:
\begin{equation}
 u(s)=\int_{\mathbb R}e^{its}
 \frac{dt}{\ln(2)\,(1+4t^2)\cosh(\pi t)}.
 \label{sm:analytic:entropyfourier}
\end{equation}
To verify the constants, write
$F(x)=\cosh x\ln(2\cosh x)-x\sinh x$.
Then $u(2x)=F(x)/\ln(2)$ and
$F''(x)-F(x)=-\operatorname{sech}x$.
The functions and their first derivatives decay at both ends.
Fourier transformation of the resulting equation
$u''-u/4=-\operatorname{sech}(s/2)/(4\ln(2))$ gives
\[
 \widehat u(t)=\frac{2\pi}
 {\ln(2)\,(1+4t^2)\cosh(\pi t)}.
\]
Here
$\int_{\mathbb R}e^{-its}\operatorname{sech}(s/2)\,ds
=2\pi/\cosh(\pi t)$, obtained by substituting $y=e^{s/2}$
and using the Euler beta integral.
Fourier inversion proves Eq.~\eqref{sm:analytic:entropyfourier};
the density integrates to one because $u(0)=1$.

Since the characteristic function of $\ell J$ is real and belongs
to $[-1,1]$, and $x^n\le x^2$ on that interval for every $n\ge2$,
Eq.~\eqref{sm:analytic:entropyfourier} implies the useful uniform bound
\begin{equation}
 U_n(p)\le U_2(p)\qquad(n\ge2).
 \label{sm:analytic:U2dominates}
\end{equation}
This conclusion does not require the random walk's distribution to
be unimodal.

\paragraph{An exact all-block exclusion at the boundary.}
At $p=p_{\mathrm g}$, every finite one-check code loses to hashing:
\begin{equation}
 I_{\mathrm c}(\rho_n,\mathcal D_{p_{\mathrm g}}^{\otimes n})
 <nI_{\mathrm c}(\pi_A,\mathcal D_{p_{\mathrm g}})\qquad(n\ge1).
 \label{sm:analytic:cssboundary}
\end{equation}
We verify the only scalar estimate needed for this statement by
rational bounds. Directly evaluating the five possible values of
$J_1+J_2$ gives
\begin{align}
 g^2U_2
 ={}&4b^2+2ab
 +4b(a+b)h_2\!\left(\frac b{a+b}\right)\nonumber\\
 &+(a^2+b^2)h_2\!\left(\frac{b^2}{a^2+b^2}\right).
 \label{sm:analytic:U2exact}
\end{align}
The previously proved rational bracket
$183/1000<p_{\mathrm g}<184/1000$ gives
\[
 a<\frac{817}{1000},\qquad b<\frac{23}{375},\qquad
 g>\frac{71}{125}.
\]
For the last inequality use $a>102/125$, $b>61/1000$, and
$(102/125)(61/1000)-(223/1000)^2=47/10^6>0$.
The elementary logarithmic estimates
\[
 \ln(2)<\frac7{10},\qquad
 \ln(1+a/b)<\frac{27}{10},\qquad
 \ln(1+(a/b)^2)<\frac{26}{5}
\]
follow from $a/b<817/61$ and the positive Taylor sums for
$e^{7/10}$, $e^{27/10}$, and $e^{26/5}$ through degrees
$3$, $6$, and $12$, respectively.
No floating-point estimate enters these bounds.
Using $h_2(t)\le t\ln(e/t)/\ln(2)$ in
Eq.~\eqref{sm:analytic:U2exact} now yields
\begin{align}
 2\ln(2)\,g^2U_2
 &<
 \frac{14}{5}ab+\frac{238}{5}b^2\nonumber\\
 &<
 \frac{898219}{2812500}
 =
 \left(\frac{71}{125}\right)^2
 -\frac{9161}{2812500}
 <g^2.
 \label{sm:analytic:U2rational}
\end{align}
Thus $U_2<1/(2\ln(2))$.
The binary-entropy expansion
\begin{equation}
 1-h_2\!\left(\frac{1+t}{2}\right)
 =\frac1{\ln(2)}\sum_{j\ge1}
 \frac{t^{2j}}{2j(2j-1)}
 \label{sm:analytic:binarydeficit}
\end{equation}
gives $d_n\ge\lambda^{2n}/(2\ln(2))$.
At the boundary $g=\lambda^2$, Eqs.~\eqref{sm:analytic:U2dominates}
and \eqref{sm:analytic:U2rational} prove
$g^nU_n<d_n$ for every $n\ge2$.
For $n=1$, $\rho_1$ is pure, so its coherent information is zero,
whereas $I_{\mathrm c}(\pi_A,\mathcal D_{p_{\mathrm g}})>0$ by the hashing bounds above.
This proves Eq.~\eqref{sm:analytic:cssboundary}.

\paragraph{An exact one-check hashing boundary.}
The boundary exclusion extends to every $0\le p\le p_{\mathrm g}$
by a standard classical data-processing argument.
For a single stabilizer check $s$, let $Z$ be the classical Pauli
error label and let $X$ be independent and uniform on $\{0,s\}$.
The error-pair conditional entropy in the one-check identity is
$K=H(X|X+Z)$, and its syndrome deficit is
$D=1-H([Z,s])$.
Adding independent Pauli noise $W$ increases $K$ by the Markov
chain $X\to X+Z\to X+Z+W$.
It also increases syndrome entropy: the distribution of
$[Z+W,s]$ is a mixture of translations of the distribution of
$[Z,s]$, and entropy is concave and translation invariant.
Thus the gain $K-D$ cannot decrease under Pauli convolution.
This is a consequence of the classical stabilizer identity
\cite{Hamada2005,LH2026}, rather than a new data-processing principle.

For $0\le p\le p_{\mathrm g}$, there is $r\in[0,3/4)$ with
$\mathcal D_{p_{\mathrm g}}=\mathcal D_r\circ\mathcal D_p$:
choose $1-4r/3=\lambda(p_{\mathrm g})/\lambda(p)$.
Hence Eq.~\eqref{sm:analytic:cssboundary} implies strict negative
one-check gain at every such $p$.
Conversely, for $p_{\mathrm g}<p<3/4$, one has $g>\lambda^2$,
and the polynomial lower bound below gives a finite one-check gain.
Therefore
\begin{align}
 &\exists n\ge1:\ 
 I_{\mathrm c}(\rho_n,\mathcal D_p^{\otimes n})>nI_{\mathrm c}(\pi_A,\mathcal D_p)
 \nonumber\\
 &\hspace{12mm}\Longleftrightarrow\quad
 p>p_{\mathrm g},
 \qquad 0\le p<3/4.
 \label{sm:analytic:exactcheckboundary}
\end{align}
Local Clifford covariance makes the same conclusion hold for
any one-generator stabilizer state: a generator of weight $m$
reduces to the displayed $m$-site check with maximally mixed
inactive sites. Thus $p_{\mathrm g}$ is an exact boundary for
this entire one-check code family. It is not identified as a
boundary for all stabilizer codes or for unrestricted capacity.

\paragraph{The first actual one-check advantage.}
For $p_{\mathrm g}<p<3/4$, define
\begin{multline*}
 n_{\mathrm{code}}(p)=
 \min\bigl\{n\ge1:\;\\
 I_{\mathrm c}(\rho_n,\mathcal D_p^{\otimes n})
 >nI_{\mathrm c}(\pi_A,\mathcal D_p)\bigr\}.
\end{multline*}
This minimum is finite throughout the stated interval by
Eq.~\eqref{sm:analytic:exactcheckboundary}. For a direct finite witness bound, use
$u(s)\ge e^{-|s|/2}$ and the same binning proof as in
Eq.~\eqref{sm:analytic:polynomialbound}. It gives
\[
 U_n(p)\ge
 \frac{C_H^{\rm low}(p)}{\sqrt n},\qquad
 C_H^{\rm low}(p)=
 \frac{9e^{-1/2}\,\mathbb E e^{-|\ell J|/2}}
 {16(1+2\sqrt{2\,\mathbb E(\ell J)^2})}>0.
\]
The bound $d_n\le\lambda^{2n}$ follows from
Eq.~\eqref{sm:analytic:binarydeficit} by summing its coefficients
at $t=1$. Thus Eq.~\eqref{sm:analytic:explicitwitness}, with
$c_X$ replaced by $C_H^{\rm low}$, supplies an explicit code length.

The exact asymptotic is sharper. Define
\begin{equation}
 C_H(p)=
 \frac{\sum_{s\in\mathbb Z}u(s\ell(p))}{\sqrt{4\pi q(p)}},
 \qquad
 \beta_H=2\ln(2)\,C_H(p_{\mathrm g}).
 \label{sm:analytic:CH}
\end{equation}
The Fourier--Laplace proof above applies unchanged to $u$, whose
values and derivatives decay exponentially up to a polynomial
factor. Uniformly near $p_{\mathrm g}$,
\[
 U_n(p)=\frac{C_H(p)}{\sqrt n}[1+O(n^{-1})],\qquad
 d_n(p)=\frac{\lambda(p)^{2n}}{2\ln(2)}
 [1+O(\lambda(p)^{2n})].
\]
The all-block strict exclusion
Eq.~\eqref{sm:analytic:cssboundary} supplies the finite-weight
continuity step in the minimality proof.
Repeating the argument for Eq.~\eqref{sm:analytic:nlocasymptotic}
therefore gives
\begin{equation}
 n_{\mathrm{code}}(p)=
 \frac{
 \ln(1/\delta)+\ln\!\bigl(\ln(1/\delta)\bigr)-\ln(2\beta_H^2)+o(1)}
 {2\delta},
 \qquad
 \delta=\ln\!\left(g(p)/\lambda(p)^2\right)\downarrow0.
 \label{sm:analytic:ncheckasymptotic}
\end{equation}
Thus the first successful one-check code has length
$n_{\mathrm{code}}(p)\sim
\ln\!\left(1/(p-p_{\mathrm g})\right)/[2\alpha(p-p_{\mathrm g})]$.

\paragraph{A quantitative separation of local and global behavior.}
The two constants satisfy $\beta_H>C_0$ strictly.
In fact there is a pointwise kernel inequality
\begin{equation}
 2\ln(2)\,u(s)>k(s)\qquad(s\in\mathbb R).
 \label{sm:analytic:strictkernel}
\end{equation}
For $s=0$ it is $2\ln(2)>1$.
For $s\ne0$, put $x=|s|/2$ and $y=e^{-2x}$.
After multiplying by the positive $\sinh x$, the desired
inequality is equivalent to
$\ln(2\cosh x)>x\coth(2x)$, or
\[
 \ln(1+y)>
 \frac{-y^2\ln(y)}{1-y^2}.
\]
The right side is at most $y/(1+y)$, since
$-\ln(y)\le(1-y)/y$; and
$\ln(1+y)>y/(1+y)$ for $y>0$.
Summing Eq.~\eqref{sm:analytic:strictkernel} in the definitions
of $C_0$ and $\beta_H$ proves their strict ordering.

Subtracting the two detection-length expansions gives
\begin{equation}
 n_{\mathrm{loc}}(p)-n_{\mathrm{code}}(p)
 =
 \frac{\ln(\beta_H/C_0)+o(1)}{\delta(p)}
 >0
 \qquad(p\downarrow p_{\mathrm g}).
 \label{sm:analytic:locglobalgap}
\end{equation}
For every sufficiently small positive $p-p_{\mathrm g}$,
the maximally mixed input is therefore a strict local maximum
at blocklength $n_{\mathrm{code}}(p)$, although the explicit CSS input
$\rho_{n_{\mathrm{code}}(p)}$ has larger coherent information.
More strongly, all Hessians through that blocklength are negative
definite. To verify strictness rather than mere absence of positive
curvature, use the uniform logarithmic ratio
$m\delta-\frac12\ln(m)+\ln(C(p))+O(m^{-1})$.
At the upper endpoint $m=n_{\mathrm{code}}$ it tends to
$\ln(C_0/\beta_H)<0$; at a sufficiently large fixed lower
endpoint it is also negative. The leading function is convex in
$m$, and the remainder is uniformly small on the intervening
weights. The finitely many lower weights remain strictly negative
by continuity from $p_{\mathrm g}$.
Equation~\eqref{sm:analytic:depolhessian} then proves negative
definiteness for every blocklength at most $n_{\mathrm{code}}$.

The input $\rho_n$ is the uniform mixture of computational-basis
strings with even parity, hence is fully separable and has every
proper marginal maximally mixed. Its trace distance from
$\pi_A^{\otimes n}$ is exactly $1/2$.
This gives an explicit global advantage that all sufficiently
small perturbations of the product anchor miss, with an analytic
separation between the two relevant lengths.
Here $n_{\mathrm{code}}$ is the first success within the stated
one-check CSS family; no assertion is made about the first success
among all CSS codes, all stabilizer codes, or all quantum inputs.

\paragraph{An analytic finite-block noise window.}
There is also an equivalent noise-parameter description.
For all sufficiently large $n$, let $p_n^{\mathrm{code}}$ and
$p_n^{\rm loc}$ be the unique near-boundary roots of the
one-check gain and the full-weight Hessian, respectively.
The logarithmic derivative of either ratio is
$n\delta'(p)+O(1)>0$, so the Fourier expansions give
\begin{align}
 p_n^{\mathrm{code}}-p_{\mathrm g}
 &=\frac{\ln(n)-2\ln(\beta_H)}{2\alpha n}
   +O((\ln(n))^2/n^2),\nonumber\\
 p_n^{\rm loc}-p_{\mathrm g}
 &=\frac{\ln(n)-2\ln(C_0)}{2\alpha n}
   +O((\ln(n))^2/n^2).
 \label{sm:analytic:windowendpoints}
\end{align}
In particular,
\begin{equation}
 p_n^{\rm loc}-p_n^{\mathrm{code}}
 =\frac{\ln(\beta_H/C_0)}{\alpha n}
 +O((\ln(n))^2/n^2)>0.
 \label{sm:analytic:windowwidth}
\end{equation}
Throughout this open interval the code has strictly higher
coherent information while the maximally mixed product has a
negative-definite Hessian.
To check all the lower Pauli weights, note that
Eq.~\eqref{sm:analytic:laplace} gives uniformly
\[
 \frac{F_{m+1}}{F_m}
 =\sqrt{\frac m{m+1}}\,[1+O(m^{-2})].
\]
For $m\ge n/2$ in the stated noise window,
$\delta(p)\sim(\ln(n))/(2n)$ makes the Hessian ratio strictly
increasing with $m$.
For weights between a large fixed constant and $n/2$, the convex
upper bound used above is strictly negative at both endpoints.
The remaining finitely many weights stay negative by continuity.
This proves the complete Hessian assertion on the whole window.
Thus its width is analytically controlled; a numerical threshold
plot is unnecessary for establishing the separation.

\subsection{The operator obstruction produces a one-check code}
\label{sm:lh:onecheck}

Let $\mathcal P_{P,A\to B}$ be the qubit Pauli channel with error
probabilities $P=(p_0,p_x,p_y,p_z)$. We use the Pauli labels as
$\mathbb F_2^2$, with multiplication phases omitted from their
addition. For a nonzero label $v$, set
\begin{equation}
 \lambda_v=\sum_e p_e(-1)^{[e,v]},\qquad
 g_v=\sum_e\sqrt{p_ep_{e+v}},\qquad
 q_v=\frac{1-\lambda_v}{2},
 \label{sm:lh:responses}
\end{equation}
where $[e,v]=0$ or $1$ according as the corresponding Paulis
commute or anticommute. Thus $\mathcal P_P(\sigma_v)=
\lambda_v\sigma_v$. For the anchor $\pi_A=\one_A/2$,
direct evaluation of the complementary Pauli Kraus representation
gives
\begin{align}
 \mathfrak G_{\mathcal P_P(\pi_A)}
       \bigl(\mathcal P_P(\sigma_v/2)\bigr)
 &=\lambda_v^2,\nonumber\\
 \mathfrak G_{\mathcal P_P^c(\pi_A)}
       \bigl(\mathcal P_P^c(\sigma_v/2)\bigr)
 &=g_v.
 \label{sm:lh:geometricidentification}
\end{align}
Different axes have disjoint complementary matrix-entry supports.
Consequently $G_B\succeq G_E$ is exactly the three scalar
inequalities $g_v\leq\lambda_v^2$. For strictly positive $P$,
\namedref{Theorem}{thm:local} therefore characterizes strict local
optimality at every blocklength by these inequalities.

The same obstruction has a direct coding consequence. Consider
the $[[n,n-1]]$ code with the single stabilizer
$\sigma_v^{\otimes n}$. Its maximally mixed code state is
\begin{equation}
 \rho_{v,n}=2^{-n}\bigl(\one_{A^n}+\sigma_v^{\otimes n}\bigr).
 \label{sm:lh:codestate}
\end{equation}
It is fully separable: in a product eigenbasis of $\sigma_v$, it
is the uniform mixture of the $2^{n-1}$ strings with positive
parity. The code is CSS for $v=x$ or $v=z$.
Single-check high-rate codes themselves are established
constructions; Kann \emph{et al.} found their hashing improvements
numerically for skewed independent noise \cite{KBKU2026}.
We now give an analytic criterion and a guaranteed blocklength.

For $g_v>0$, introduce the symmetric random variable
\begin{equation}
 \Pr\!\left(L_v=\ln\!\left(\frac{p_e}{p_{e+v}}\right)\right)
 =\frac{\sqrt{p_ep_{e+v}}}{g_v},
 \qquad V_v=\mathbb E L_v^2.
 \label{sm:lh:loglaw}
\end{equation}
Equal logarithmic values are combined. Terms with $p_ep_{e+v}=0$
are omitted; they contribute zero to all
expressions below. In particular this coding argument does not
require full Choi rank. Define
\begin{equation}
 u(s)=\cosh(s/2)\,
 h_2\!\left(\frac1{1+e^s}\right),\qquad
 d(u)=1-h_2\!\left(\frac{1-u}{2}\right).
 \label{sm:lh:entropykernel}
\end{equation}
\begin{proposition}[One-check coherent-information gain]\label{prop:sm:one-check-gain}
The coherent-information gain of Eq.~\eqref{sm:lh:codestate} over
the block hashing value has the exact expression
\begin{align}
 &I_{\mathrm c}(\rho_{v,n},\mathcal P_P^{\otimes n})-n[1-H(P)]
       \nonumber\\
 &\qquad=g_v^n\mathbb Eu(L_{v,1}+\cdots+L_{v,n})
       -d(\lambda_v^n),
 \label{sm:lh:exactgain}
\end{align}
where the variables are independent copies of $L_v$.
If $g_v=0$, the first term on the right is defined as zero.
If $g_v>\lambda_v^2$, this gain is strictly positive for all sufficiently
large $n$. For $H(P)\le1$, it improves the nonnegative hashing rate.
\end{proposition}

\begin{proof}
The receiver state is
$2^{-n}(\one_{B^n}+\lambda_v^n\sigma_v^{\otimes n})$, with entropy
$n-d(\lambda_v^n)$. Pair each physical error string $e$ with
$e+(v,\ldots,v)$. If their probabilities are $r$ and $s$, the
corresponding complementary block has diagonal entries $r,s$
and off-diagonal magnitude $\sqrt{rs}$. Its eigenvalues are
$r+s$ and zero. Relative to the diagonal error state, its entropy
decreases by $(r+s)h_2(r/(r+s))$, with zero contribution when
$r=s=0$. Pairs with $rs=0$ have zero entropy reduction. For $rs>0$,
use $r+s=2\sqrt{rs}\cosh[\frac12\ln(r/s)]$; summing the pairs gives
$g_v^n\mathbb Eu(\sum_jL_{v,j})$. This proves
Eq.~\eqref{sm:lh:exactgain}. It is the one-check specialization
of the established stabilizer coherent-information identity
\cite{Hamada2005,LH2026}.

For completeness, the elementary binary-entropy inequalities
needed here are
\begin{equation}
 4t(1-t)\leq h_2(t),\qquad d(u)\leq u^2
 \quad(0\leq t\leq1,\ -1\leq u\leq1).
 \label{sm:lh:binarybound}
\end{equation}
These are equivalent under $t=(1-u)/2$. To prove them, expand
\begin{equation}
 d(u)=\frac1{\ln(2)}\sum_{k=1}^{\infty}
       \frac{u^{2k}}{(2k)(2k-1)}.
 \label{sm:lh:binaryseries}
\end{equation}
The coefficients are positive and sum to one, as is seen by
letting $u\uparrow1$. Thus $d(u)\leq u^2$, strictly for
$0<|u|<1$. Equation~\eqref{sm:lh:binarybound} gives
\begin{equation}
 u(s)\geq\frac1{\cosh(s/2)}\geq e^{-|s|/2}.
 \label{sm:lh:kernellower}
\end{equation}
Jensen's inequality and symmetry of $L_v$ consequently imply
\begin{align}
 &I_{\mathrm c}(\rho_{v,n},\mathcal P_P^{\otimes n})-n[1-H(P)]
       \nonumber\\
 &\qquad\geq g_v^n e^{-\sqrt{nV_v}/2}-\lambda_v^{2n}.
 \label{sm:lh:explicitgain}
\end{align}
If $g_v>\lambda_v^2>0$, every integer
\begin{equation}
 n>\frac{V_v}{4\ln^2(g_v/\lambda_v^2)}
 \label{sm:lh:elementarylength}
\end{equation}
therefore gives a strict hashing improvement. If
$\lambda_v=0<g_v$, Eq.~\eqref{sm:lh:exactgain} gives the strict
improvement for every $n$ directly.

The blocklength bound can be sharpened without a local limit
theorem. Put $A_v=\mathbb E e^{-|L_v|/2}$ and
\begin{equation}
 c_v=\frac{9e^{-1/2}A_v}{16(1+2\sqrt{2V_v})}>0.
 \label{sm:lh:polynomialconstant}
\end{equation}
The same Chebyshev and equal-bin argument used for
Eq.~\eqref{sm:analytic:polynomialbound}, now using
Eq.~\eqref{sm:lh:kernellower}, yields
\begin{equation}
 \mathbb Eu(L_{v,1}+\cdots+L_{v,n})
 \geq\frac{c_v}{\sqrt n},\qquad n\geq1.
 \label{sm:lh:polynomialgain}
\end{equation}
Explicitly, for $n=2m$, write the sum as $T_m-T'_m$.
With probability at least $9/[16(1+4\sqrt{mV_v})]$, the two
sums lie in the same interval of length one, and the entropy
kernel is at least $e^{-1/2}$. For odd $n$, average the bound
$e^{-|T_m-T'_m+L_v|/2}\geq
e^{-1/2}e^{-|L_v|/2}$ on this event. The factor $A_v\leq1$
also makes the bound valid for even $n$ and for $n=1$.

For $0<\lambda_v^2<g_v$, write
$\delta_v=\ln(g_v/\lambda_v^2)>0$. Every integer satisfying
\begin{equation}
 n\delta_v>\tfrac12\ln(n)+\ln(1/c_v)
 \label{sm:lh:shortlength}
\end{equation}
gives a strict gain. For $0<\delta_v\leq1$, an explicit sufficient
choice, valid also for every larger integer, is
\begin{equation}
 n\geq\left\lceil
 \frac{L_0+\frac12\ln(2L_0+2)+1}{\delta_v}
 \right\rceil,
 \qquad L_0=\ln\!\left(\frac1{c_v\sqrt{\delta_v}}\right).
 \label{sm:lh:closedlength}
\end{equation}
The verification is identical to that of
Eq.~\eqref{sm:analytic:explicitwitness}. For $\delta_v>1$,
replace it by one in this sufficient bound. Hence, in a compact
positive-probability family, the required code length is at most
$O(\delta_v^{-1}\ln(1/\delta_v))$ near a geometric boundary.

\end{proof}

The stabilizer-code capacity characterization
\cite{Hamada2005,LH2026} now converts each gain into an achievable
rate. For example, for $v=x$ or $z$,
\begin{equation}
 C_{\rm CSS}(P)\geq1-H(P)
 +\frac1n\left[\frac{c_vg_v^n}{\sqrt n}
                         -\lambda_v^{2n}\right].
 \label{sm:lh:capacitylower}
\end{equation}
The finite one-check code serves as an inner code; outer CSS
coding achieves rates arbitrarily close to its coherent information
per use \cite[Theorem III.2]{LH2026}. A single inner code need
not itself transmit reliably at its nominal rate $1-1/n$.
For $H(P)\leq1$, hashing optimality for stabilizer codes therefore
requires $g_v\leq\lambda_v^2$ for all three axes; CSS hashing
optimality requires at least the $x$- and $z$-axis inequalities.
No sufficiency for global hashing optimality is inferred from
these necessary conditions.

\subsection{Independent bit and phase errors: an algebraic region}
\label{sm:lh:independent}

For
\[
 P_{a,b}=((1-a)(1-b),\ a(1-b),\ ab,\ (1-a)b),
 \qquad 0<a,b<1/2,
\]
write $z(t)=2\sqrt{t(1-t)}$. Direct substitution into
Eq.~\eqref{sm:lh:responses} gives
\begin{align}
 &\lambda_x=1-2b,\quad \lambda_z=1-2a,\quad
 \lambda_y=(1-2a)(1-2b),\nonumber\\
 &g_x=z(a),\quad g_z=z(b),\quad g_y=z(a)z(b).
 \label{sm:lh:independentresponses}
\end{align}
The $y$-axis inequality follows by multiplying the other two.
Thus the exact all-block local-optimality region is
\begin{equation}
 z(a)\leq(1-2b)^2,\qquad z(b)\leq(1-2a)^2.
 \label{sm:lh:independentregion}
\end{equation}
An equivalent single polynomial inequality is available after
ordering the error probabilities. If $a\geq b$, then
\begin{equation}
 (1-2a)^4+(1-2b)^2\geq1.
 \label{sm:lh:orderedregion}
\end{equation}
Indeed, set $u=(1-2a)^2\leq w=(1-2b)^2$. The two conditions
are $u^2+w\geq1$ and $w^2+u\geq1$. The first implies
$u+w\geq1$, and then
$(w^2+u)-(u^2+w)=(w-u)(w+u-1)\geq0$.
For $b\geq a$, interchange $a$ and $b$.

If Eq.~\eqref{sm:lh:independentregion} fails and
$h_2(a)+h_2(b)\leq1$, an $X$- or $Z$-type single check yields
\begin{equation}
 C_{\rm CSS}(P_{a,b})>1-h_2(a)-h_2(b).
 \label{sm:lh:independenthashgain}
\end{equation}
For the $x$ axis, $L_x$ takes the values
$\pm\ln\!\left(\frac{1-a}{a}\right)$ with equal probabilities; for the $z$ axis,
replace $a$ by $b$. These give explicit variances and finite
binomial sums in Eq.~\eqref{sm:lh:exactgain}. No optimization over
input states or numerical search over codes is needed.

On the symmetric line $a=b=t$, Eq.~\eqref{sm:lh:orderedregion}
has the exact endpoint
\begin{equation}
 t_{\rm g}=\frac12\left(1-
       \sqrt{\frac{\sqrt5-1}{2}}\right)
 =0.1069243111\ldots.
 \label{sm:lh:goldenendpoint}
\end{equation}
Every finite-block Hessian is strictly negative even at this
endpoint. If $t_{\rm h}$ is the root of $h_2(t)=1/2$ in
$(0,1/2)$, then
\begin{equation}
 C_{\rm CSS}(P_{t,t})>1-2h_2(t)
 \qquad (t_{\rm g}<t\leq t_{\rm h}).
 \label{sm:lh:symmetricinterval}
\end{equation}
The interval is nonempty: squaring gives
$t_{\rm g}<107/1000$, while the logarithm series with its positive
geometric tail gives $h_2(107/1000)<491/1000<1/2$.
For a fixed bias $a=\kappa b$, $\kappa\geq1$, the local endpoint
is likewise the unique root in $(0,1/(2\kappa))$ of
\[
 (1-2\kappa b)^4+(1-2b)^2=1.
\]
The left side decreases strictly on this interval. This equation
also gives the asymptotic onset guaranteed by the $Z$-check
criterion for biased noise, including the family studied
numerically in Ref.~\cite{KBKU2026}.

\subsection{Relation to the Lyu--He hashing criterion}
\label{sm:lh:comparison}

Lyu and He \cite{LH2026} study CSS and stabilizer capacities,
with code spaces restricted to full stabilizer eigenspaces.
Their sufficient criterion combines a convolution-norm comparison
and a Shannon-entropy comparison with one common random subspace.
It proves hashing optimality in explicit regions and gives an
exact feasibility characterization for that criterion in the
independent-error and depolarizing families. Those conclusions
concern $C_{\rm CSS}$ and $C_{\rm stab}$, rather than an unrestricted
capacity converse. Their strictness statement concerns maximally
mixed code states.

There is a precise relation to the geometric operator order.
For $0<\alpha<1$, define their affinity
\[
 z_\alpha(P,v)=\sum_ep_e^\alpha p_{e+v}^{1-\alpha}.
\]
Lemma IV.2 of Ref.~\cite{LH2026} implies that feasibility of their
criterion, with $\alpha=1/\beta$ for some $\beta>1$, requires
$z_\alpha(P,v)\leq1-h_2(q_v)$ for every nonzero $v$.
Pairing $e$ and $e+v$ and applying the arithmetic--geometric mean
inequality gives, including at zero probabilities,
\[
 p_e^\alpha p_{e+v}^{1-\alpha}
 +p_{e+v}^\alpha p_e^{1-\alpha}
 \ge2\sqrt{p_ep_{e+v}},\qquad 0<\alpha<1.
\]
Together with Eq.~\eqref{sm:lh:binarybound}, this proves
\begin{equation}
 g_v=z_{1/2}(P,v)
 \leq z_\alpha(P,v)
 \leq1-h_2(q_v)
 \leq(1-2q_v)^2=\lambda_v^2.
 \label{sm:lh:bridge}
\end{equation}
This argument works for the entire range $\beta>1$; no reduction
of the comparison order is needed. For full-support $P$,
$0<q_v<1$ and $g_v>0$, so feasibility excludes $q_v=1/2$.
The last inequality is then strict. In particular,
\begin{equation}
 \lambda_v^2-g_v\geq h_2(q_v)-4q_v(1-q_v)>0.
 \label{sm:lh:strictbridge}
\end{equation}
Hence every full-support Pauli channel certified by Lyu--He also
has a strict local maximum at $\pi_A^{\otimes n}$ with respect
to arbitrary quantum input perturbations, for every $n$.
The geometric obstruction and the coding comparison therefore
share the same shifted-error affinity, but establish different
global conclusions. Their criterion's endpoints, approximately
$0.14639457$ for depolarizing error and $0.08539416$ on the
symmetric independent-error line, are not asserted to be global
capacity thresholds. Neither are the local endpoints
$p_{\mathrm g}$ and $t_{\rm g}$ derived here.

% The measurement-certificate derivation uses the shared notation above.

\section{Measurement forms and the reduced recovery certificate}
\label{sm:matrix:section}

All vector spaces of Hermitian operators below carry the real
Hilbert--Schmidt inner product. Let $\mathsf H_0(A)$ denote the traceless
subspace.
The Hilbert--Schmidt orthogonal projection onto this subspace is
\begin{equation}
 P_0(X)=X-\frac{\tr(X)}{|A|}\one_A.
 \label{eq:sm:orthogonal-projection}
\end{equation}
It differs, for a nonmaximally mixed anchor, from the centering map
$X\mapsto X-\tr(X)\tau_A$ used below. The same formula extends $P_0$ complex linearly to all of $\Lin(A)$, with range the traceless operators.
The identity $\one_0$ in $D(\one_0+D)^{-1}$ acts on $\mathsf H_0(A)$.
For a state $\tau_A>0$ and a positive semidefinite operator $D$ on
$\mathsf H_0(A)$, write
\begin{equation}
 F_{\tau_A,D}(X)=[\operatorname{tr}(X)]^2+
 \langle X-\operatorname{tr}(X)\tau_A,
 D[X-\operatorname{tr}(X)\tau_A]\rangle .
 \label{sm:matrix:frame}
\end{equation}
\begin{definition}[Positive measurement form]\label{def:sm:measurement-form}
We call $F_{\tau_A,D}$ a positive measurement form if fixed operators
$M_j\geq0$ give
$F_{\tau_A,D}(X)=\sum_j[\operatorname{tr}(M_jX)]^2$
for every Hermitian $X$ on $A$.
\end{definition}
This is terminology for the positive decomposition used here. The following
normalization identifies it with the standard POVM Fisher form
\cite{BC1994,GM2000}. We reserve \emph{measurement Fisher matrix} for
the tangent operator $D$, and \emph{measurement form} for $F_{\tau_A,D}$.

\begin{lemma}[Measurement normalization]\label{lem:sm:measurement-normalization}
A form $F_{\tau_A,D}$ admits a positive decomposition if and only if it is
the classical Fisher form of a POVM at $\tau_A$, as in
Eq.~\eqref{sm:matrix:measurement}.
\end{lemma}
\begin{proof}
Set $p_j=\operatorname{tr}(M_j\tau_A)$, omitting zero $M_j$. Since $\tau_A>0$ and $M_j\ne0$,
we have $p_j>0$. Polarizing Eq.~\eqref{sm:matrix:frame} against $\tau_A$ gives
$\sum_jp_jM_j=\one_A$. Consequently $E_j=p_jM_j$ is a POVM and
\begin{equation}
 F_{\tau_A,D}(X)=\sum_j
 \frac{[\operatorname{tr}(E_jX)]^2}{\operatorname{tr}(E_j\tau_A)}.
 \label{sm:matrix:measurement}
\end{equation}
Conversely every POVM gives a form of this kind: expand
$X=\operatorname{tr}(X)\tau_A+X_0$, use $\sum_jE_j=\one_A$, and take
$M_j=E_j/\sqrt{\operatorname{tr}(E_j\tau_A)}$. Thus positive frames in the
certificate are precisely classical Fisher forms of measurements at
$\tau_A$. This identification uses standard quantum estimation theory
\cite{BC1994,GM2000}.
\end{proof}

For completeness, let $\{F_a\}_{a=1}^{d^2-1}$ be a traceless Hermitian
basis with $\tr(F_aF_b)=\delta_{ab}$, and parameterize nearby states by
$\rho(\theta)=\tau_A+\sum_a\theta_aF_a$.
The outcome probabilities are $p_j(\theta)=\tr[E_j\rho(\theta)]$.
The classical Fisher matrix \cite[Eq.~(20)]{GM2000} is therefore
\begin{equation}
 D_{ab}=\left.\sum_j
 \frac{\partial_a p_j(\theta)\,\partial_b p_j(\theta)}{p_j(\theta)}
 \right|_{\theta=0}
 =\sum_j\frac{\tr(E_jF_a)\tr(E_jF_b)}{\tr(E_j\tau_A)}.
 \label{eq:sm:fisher-coordinates}
\end{equation}
It records the information supplied by the specified measurement.
It need not equal the state's symmetric-logarithmic-derivative Fisher matrix.

Define
$\mathcal S_\sigma(X)=\sigma^{-1/2}X\sigma^{-1/2}$ and
$\mathfrak G_\sigma(X)=\langle X,\mathcal S_\sigma(X)\rangle$.
\begin{lemma}[A measurement is bounded by geometric response]\label{lem:sm:measurement-bound}
Let $\sigma>0$ be a state on a finite-dimensional Hilbert space. For every POVM $\{E_j\}$ and Hermitian $X$ on that space,
\begin{equation}
 \sum_j\frac{[\operatorname{tr}(E_jX)]^2}
 {\operatorname{tr}(E_j\sigma)}\leq \mathfrak G_\sigma(X).
 \label{sm:matrix:outerautomatic}
\end{equation}
\end{lemma}
\begin{proof}
Let $L=L^\dag$ be the symmetric logarithmic derivative,
$X=(\sigma L+L\sigma)/2$ \cite{BC1994,GM2000}.
The Braunstein--Caves bound follows from weighted Cauchy--Schwarz:
\[
 [\operatorname{tr}(E_jX)]^2
 =\bigl[\operatorname{Re}\operatorname{tr}(\sigma E_jL)\bigr]^2
 \leq\operatorname{tr}(\sigma E_j)
       \operatorname{tr}(\sigma LE_jL).
\]
Summing bounds the left side of Eq.~\eqref{sm:matrix:outerautomatic}
by $\operatorname{tr}(\sigma L^2)$. In an eigenbasis of $\sigma$ this last
form has coefficients $2/(\lambda_a+\lambda_b)$, which are at most
$1/\sqrt{\lambda_a\lambda_b}$. This proves the assertion, including
for nonpositive $X$.
If a recovery channel $\mathcal R_{B\to A}$ satisfies
$\mathcal R(\mathcal N(\tau_A))=\tau_A$, apply
Eq.~\eqref{sm:matrix:outerautomatic} to the POVM
$\{\mathcal R^\dag(E_j)\}$ to obtain
\begin{equation}
 F_{\tau_A,D}(\mathcal R(Y))\leq \mathfrak G_{\mathcal N(\tau_A)}(Y)
 \qquad (Y=Y^\dag).
 \label{sm:matrix:receiverautomatic}
\end{equation}
No separate receiver operator inequality is needed.
\end{proof}

\subsection{The qubit measurement region}
Use the orthonormal basis $\sigma_i/\sqrt2$ of
$\mathsf H_0(\mathbb C^2)$ and write
$\tau_A=(\one_A+r\cdot\sigma)/2$, $|r|<1$, and $P_r=\one_3-rr^\dag$.
\begin{proposition}[Qubit measurement Fisher matrices]\label{prop:sm:qubit-measurements}
The qubit case of the Gill--Massar attainable Fisher-information region
\cite[Theorems II and VI]{GM2000}, in the stated Hilbert--Schmidt coordinates, is
\begin{equation}
 F_{\tau_A,D}\text{ is a measurement form}
 \quad\Longleftrightarrow\quad
 D\succeq0,\qquad \operatorname{tr}(P_rD)\leq2.
 \label{sm:matrix:qubitregion}
\end{equation}
\end{proposition}
\begin{proof}
Write a POVM
effect as $E_j=e_j(\one_A+n_j\cdot\sigma)$, where $e_j\geq0$ and
$|n_j|\leq1$. The POVM equations give $\sum_je_j=1$ and
$\sum_je_jn_j=0$. Its Fisher matrix is
\[
 D=2\sum_j\frac{e_jn_jn_j^\dag}{1+r\cdot n_j}.
\]
Therefore
\[
 \operatorname{tr}(P_rD)
 =2\sum_j e_j\frac{|n_j|^2-(r\cdot n_j)^2}{1+r\cdot n_j}
 \leq2\sum_je_j(1-r\cdot n_j)=2.
\]
Conversely diagonalize $D=\sum_{i=1}^3d_iv_iv_i^\dag$ with
orthonormal $v_i$ and $d_i\geq0$. Choose the projective measurement
along $v_i$ with probability
$w_i=d_i[1-(r\cdot v_i)^2]/2$ and, with remaining probability
$w_0=1-\sum_iw_i\geq0$, make a trivial measurement. Keep the choice
of measurement in its classical outcome. The effects are
$w_i(\one_A\pm v_i\cdot\sigma)/2$ and $w_0\one_A$.
The measurement along $v_i$ contributes
$2w_iv_iv_i^\dag/[1-(r\cdot v_i)^2]$, so the resulting Fisher
matrix is exactly $D$. This construction uses at most seven outcomes.
In particular the qubit region is downward closed in positive-semidefinite
order. That property is not assumed in higher dimensions.
\end{proof}

\subsection{The compression inequality and its tensorization}

Let $\mathcal M_{A\to B}$ be a channel with Stinespring isometry
$W:A\to BZ$, let $\mathcal R_{B\to A}$ be a channel satisfying
$\mathcal R(\mathcal M(\tau_A))=\tau_A$, and put
$T=(\mathcal R\mathcal M)|_{\mathsf H_0(A)}$.
Its tangent-space adjoint is
$T^\dag=\left.P_0\circ\mathcal M^\dag\circ\mathcal R^\dag\right|_{\mathsf H_0(A)}$;
the output projection is necessary because channel adjoints need not
preserve tracelessness.
\begin{lemma}[Positive-input compression]\label{lem:sm:compression}
For $C,D\succeq0$, the operator inequality
\begin{equation}
 C\preceq T^\dag D(\one_0+D)^{-1}T
 \label{sm:matrix:compressioncondition}
\end{equation}
implies
\begin{equation}
 F_{\tau_A,C}(W^\dag\omega W)
 \leq F_{\tau_A,D}(\mathcal R(\omega_B))
 \qquad(\omega_{BZ}\succeq0).
 \label{sm:matrix:compression}
\end{equation}
\end{lemma}
\begin{proof}
Use homogeneity to assume $\operatorname{tr}(\omega)=1$.
Set $\nu=W^\dag\omega W$, $q=\operatorname{tr}(\nu)$,
$x=\nu-q\tau_A$, and $y=\mathcal R(\omega_B)-\tau_A$.
The case $q=0$ is immediate. Otherwise let $\rho=\nu/q$ and
$w=q[\mathcal R\mathcal M(\rho)-\mathcal R(\omega_B)]$;
then $Tx=qy+w$.
To apply normalized gentle measurement, purify $\omega$ and project
the purification onto $WW^\dag$ on $BZ$. The normalized projected
vector has overlap $\sqrt q$ with the original vector, so their
trace-norm distance is $2\sqrt{1-q}$. Partial trace and the recovery
channel contract this distance, giving
$\|w\|_1\leq2q\sqrt{1-q}$.
Since $w$ is traceless Hermitian,
\begin{equation}
 \|w\|_2^2\leq\tfrac12\|w\|_1^2
 \leq2q^2(1-q)\leq1-q^2.
 \label{sm:matrix:gentle}
\end{equation}
The exact completion of the square
\begin{align}
 &q^2\langle y,Dy\rangle+\|w\|_2^2
 -\langle qy+w,D(\one_0+D)^{-1}(qy+w)\rangle\nonumber\\
 &\hspace{12mm}=
 \langle w-qDy,(\one_0+D)^{-1}(w-qDy)\rangle\geq0
 \label{sm:matrix:square}
\end{align}
therefore implies
$q^2+\langle x,Cx\rangle\leq1+\langle y,Dy\rangle$.
This is Eq.~\eqref{sm:matrix:compression}. The matrix operation in
Eq.~\eqref{sm:matrix:square} is standard; its role here is to retain
directional information in the positive-input recovery comparison,
instead of replacing $D$ by its largest eigenvalue.
\end{proof}

The following positive-test tensorization is the form of
Ref.~\cite[Lemma 7]{BL2026} used here. Its conditioning argument has
antecedents in Piani's compatibility method \cite[Theorem 1]{Piani2009}
and the multiplicativity argument of Harrow and Montanaro
\cite[Lemma 10]{HM2013}.
\begin{lemma}[Tensorization of positive tests]\label{lem:sm:positive-tests}
If quadratic forms
$f(X)=\sum_a[\operatorname{tr}(A_aX)]^2$ and
$g(X)=\sum_b[\operatorname{tr}(B_bX)]^2$, with all $A_a,B_b\geq0$,
satisfy $f(X)\leq g(X)$ for positive $X$, then
$f^{\otimes n}(\omega)\leq g^{\otimes n}(\omega)$ for every positive
$\omega$ on $n$ copies, including entangled $\omega$.
\end{lemma}
\begin{proof}
Indeed, let $f,g$ act on $\mathcal H_1$ and let another such form $h$ have positive elements $H_j$ on $\mathcal H_2$. Then
\[
 (f\otimes h)(\omega)=\sum_j f(\omega_j),\qquad
 \omega_j=\operatorname{tr}_2[
 (\one_{\mathcal H_1}\otimes H_j^{1/2})\omega(\one_{\mathcal H_1}\otimes H_j^{1/2})]\geq0.
\]
Applying $f\leq g$ to each $\omega_j$ replaces one tensor factor;
iteration proves the claim. Equation~\eqref{sm:matrix:compression}
has positive elements $WM_jW^\dag$ and
$\mathcal R^\dag(L_j)\otimes \one_Z$ whenever its two forms are measurement
forms, so this argument applies to it.
\end{proof}

\subsection{Relative-entropy transfer for arbitrary channel pairs}

Let $\mathcal F_{A\to E}$ be a second channel; it need not be
complementary to $\mathcal M$. Restrict the output spaces to the
supports of $\mathcal M(\tau_A)$ and $\mathcal F(\tau_A)$.
Define
\begin{equation}
 C_{\mathcal F}=\left.
 P_0\mathcal F^\dag\mathcal S_{\mathcal F(\tau_A)}\mathcal F P_0
 \right|_{\mathsf H_0(A)}.
 \label{sm:matrix:environment}
\end{equation}
\begin{proposition}[Relative-entropy transfer]\label{prop:sm:transfer}
Suppose measurement Fisher matrices $C,D$ obey
$C_{\mathcal F}\preceq C\preceq T^\dag D(\one_0+D)^{-1}T$.
Then, for every $n\ge1$ and every input state $\rho$ on $A^{\otimes n}$,
\begin{equation}
 D\!\left(\mathcal F^{\otimes n}(\rho)
       \middle\Vert[\mathcal F(\tau_A)]^{\otimes n}\right)
 \leq D\!\left(\mathcal M^{\otimes n}(\rho)
       \middle\Vert[\mathcal M(\tau_A)]^{\otimes n}\right)
 \quad(n\geq1).
 \label{sm:matrix:transfer}
\end{equation}
\end{proposition}
\begin{proof}
Relative entropy is in bits. To see the quadratic
comparison first, for $X=q\tau_A+X_0$ with $\operatorname{tr}(X_0)=0$,
\[
 \mathfrak G_{\mathcal F(\tau_A)}(\mathcal F(X))
 =q^2+\langle X_0,C_{\mathcal F}X_0\rangle
 \leq F_{\tau_A,C}(X).
\]
This order of positive quadratic forms tensorizes as an ordinary
positive-semidefinite operator order. Combine it with the tensorized
compression inequality and Eq.~\eqref{sm:matrix:receiverautomatic},
whose positive-semidefinite order also tensorizes, to obtain, for
every $\omega\geq0$,
\begin{equation}
 \begin{aligned}
 &\mathfrak G_{[\mathcal F(\tau_A)]^{\otimes n}}\!\left(
 \mathcal F^{\otimes n}((W^{\otimes n})^\dag\omega W^{\otimes n})
 \right)\\
 &\qquad\leq \mathfrak G_{[\mathcal M(\tau_A)]^{\otimes n}}(\omega_{B^n}).
 \end{aligned}
 \label{sm:matrix:quadratictransfer}
\end{equation}

For clarity we include the smoothing conversion used in
Ref.~\cite[Lemma 6]{BL2026}. Fix $n$ and an input state $\rho_{A^n}$.
The smooth max-relative-entropy asymptotic equipartition property
\cite[Remark~10]{TCR2009} provides normalized states $\omega_{B^{nm}}$ with
purified distance at most $\epsilon_m\to0$ from
$[\mathcal M^{\otimes n}(\rho)]^{\otimes m}$ and
\[
 \log_2\!\left(
 \mathfrak G_{[\mathcal M(\tau_A)]^{\otimes nm}}(\omega_{B^{nm}})\right)
 \leq mD\!\left(\mathcal M^{\otimes n}(\rho)
       \middle\Vert[\mathcal M(\tau_A)]^{\otimes n}\right)+o(m).
\]
No rate for $\epsilon_m$ is needed: apply the usual fixed-smoothing
asymptotic statement successively at errors $1/k$ and choose a
diagonal sequence whose entropy-rate error also tends to zero.
The displayed bound follows from $\widetilde D_2\leq D_{\max}$;
normalizing a subnormalized smoothing state adds only $o(m)$.
Uhlmann extension gives a normalized joint $\omega_m$ at the same
distance from the isometric image of $\rho^{\otimes m}$.
Set $\nu_m=(W^{\otimes nm})^\dag\omega_mW^{\otimes nm}$ and
$q_m=\operatorname{tr}(\nu_m)$.
Then $\|\nu_m-\rho^{\otimes m}\|_1\leq2\epsilon_m$ and
$1-2\epsilon_m\leq q_m\leq1$.
The normalized state $\eta_m=\mathcal F^{\otimes nm}(\nu_m/q_m)$
satisfies
$\|\eta_m-[\mathcal F^{\otimes n}(\rho)]^{\otimes m}\|_1
\leq4\epsilon_m$.
Using $D(\xi\Vert\zeta)\leq\log_2(\mathfrak G_\zeta(\xi))$ and
Eq.~\eqref{sm:matrix:quadratictransfer} gives
\begin{align}
 D\!\left(\eta_m\middle\Vert
       [\mathcal F(\tau_A)]^{\otimes nm}\right)
 &\leq mD\!\left(\mathcal M^{\otimes n}(\rho)
       \middle\Vert[\mathcal M(\tau_A)]^{\otimes n}\right)\nonumber\\
 &\quad+o(m)-2\log_2(q_m).
 \label{sm:matrix:smoothingbound}
\end{align}
Entropy subadditivity against the product anchor gives a lower
bound by
$\sum_{j=1}^mD(\eta_{m,j}\Vert[\mathcal F(\tau_A)]^{\otimes n})$, where
$\eta_{m,j}$ is the $j$th block marginal. Each marginal is within
$4\epsilon_m$ in trace norm of $\mathcal F^{\otimes n}(\rho)$.
Continuity against the fixed full-rank state
$[\mathcal F(\tau_A)]^{\otimes n}$ makes this lower bound
\[
 mD\!\left(\mathcal F^{\otimes n}(\rho)
       \middle\Vert[\mathcal F(\tau_A)]^{\otimes n}\right)+o(m).
\]
Divide Eq.~\eqref{sm:matrix:smoothingbound} by $m$ and let
$m\to\infty$. This proves Eq.~\eqref{sm:matrix:transfer}.
The proof uses only that $\mathcal F$ is a channel; complementarity
enters only in the coherent-information identity below.
\end{proof}

\subsection{Exact elimination of the qubit certificate variables}
\label{sm:matrix:elimination}

Return to the original complementary pair $\mathcal N,\mathcal E$,
with full-rank qubit anchor $\tau_A=(\one_A+r\cdot\sigma)/2$.
Let the recovery obey
$\mathcal R(\mathcal N(\tau_A))=\tau_A$.
Assume $T=(\mathcal R\mathcal N)|_{\mathsf H_0(A)}$ is invertible,
and define the dimensionless positive semidefinite $3\times3$ matrix
\begin{equation}
 M=(T^{-1})^\dag C_ET^{-1}.
 \label{sm:matrix:M}
\end{equation}
\begin{proposition}[Exact qubit certificate feasibility]\label{prop:sm:qubit-feasibility}
For $0<\eta\leq1$, there exist measurement Fisher matrices $C,D$ satisfying
\begin{equation}
 C_E\preceq C\preceq
 \eta^2T^\dag D(\one_0+D)^{-1}T
 \label{sm:matrix:etacertificate}
\end{equation}
if and only if
\begin{equation}
 \eta^2\one_3-M\succ0,\qquad
 \operatorname{tr}\!\left[P_rM(\eta^2\one_3-M)^{-1}\right]\leq2.
 \label{sm:matrix:scalarcriterion}
\end{equation}
This is an exact equivalence for the recovery certificate, not a
claimed characterization of all single-letter channels.
\end{proposition}
\begin{proof}

Indeed the middle inequality implies
$M\preceq\eta^2D(\one_0+D)^{-1}\prec\eta^2\one_3$.
Order reversal under inversion shows that it is equivalent to
\begin{equation}
 D\succeq D_{\min}(\eta):=M(\eta^2\one_3-M)^{-1}.
 \label{sm:matrix:Dmin}
\end{equation}
This argument does not assume $D$ commutes with $M$.
Because $P_r\succ0$, Eq.~\eqref{sm:matrix:qubitregion} proves
necessity of Eq.~\eqref{sm:matrix:scalarcriterion}.
For sufficiency take $D=D_{\min}(\eta)$, which is a measurement
Fisher matrix by that equation. For $0<\eta\leq1$, the channel
\[
 \mathcal N_\eta(X)=\eta\mathcal N(X)
 +(1-\eta)\operatorname{tr}(X)\mathcal N(\tau_A)
\]
obeys $\mathcal R(\mathcal N_\eta(\tau_A))=\tau_A$ and has recovered
traceless action $\eta T$. Pulling back the measurement Fisher matrix $D$
by $\mathcal R\mathcal N_\eta$ shows that
$\eta^2T^\dag DT$ is measurement-admissible.
Since
$C_E\preceq\eta^2T^\dag D(\one_0+D)^{-1}T
\preceq\eta^2T^\dag DT$, downward closure of the qubit region makes
$C=C_E$ measurement-admissible too. This proves the
claimed equivalence for $0<\eta\leq1$, the range used here.
\end{proof}

If $M\ne0$, the function
\[
 f(\eta)=\operatorname{tr}[P_rM(\eta^2\one_3-M)^{-1}]
\]
is continuous and strictly decreasing for
$\eta>\sqrt{\lambda_{\max}(M)}$, with limits $+\infty$ and $0$
at the two ends of that interval. This follows by diagonalizing
$M$: $f(\eta)=\sum_i m_i\langle v_i,P_rv_i\rangle/(\eta^2-m_i)$.
Hence a unique $\eta_*>\sqrt{\lambda_{\max}(M)}$ solves
$f(\eta_*)=2$. Equation~\eqref{sm:matrix:scalarcriterion} holds
exactly when $\eta\geq\eta_*$, as long as $\eta\leq1$.
Set $\eta_*=0$ if $M=0$.
Thus $\eta_*\leq1$ is necessary and sufficient for feasibility at
unit replacement factor. Moreover, $\eta_*<1$ is equivalent to
$\one_3-M\succ0$ together with strict inequality in the trace test
at $\eta=1$; the positivity condition cannot be dropped.

\subsection{The uniform gap, including its endpoint}

We first prove \namedref{Theorem}{thm:global} in arbitrary input dimension,
including a nonstrict certificate with any supplied $0<\eta\leq1$.
Define
\[
 \mathcal N_\eta(X)=\eta\mathcal N(X)
 +(1-\eta)\operatorname{tr}(X)\mathcal N(\tau_A).
\]
Since $\mathcal N_\eta(\tau_A)=\mathcal N(\tau_A)$, the original
recovery preserves the anchor and has tangent action
$\eta T$, which is invertible. Apply
\namedref{Proposition}{prop:sm:transfer} to receiver $\mathcal N_\eta$ and
comparison channel $\mathcal E$, the complement of the original
$\mathcal N$. The certificate in Eq.~\eqref{eq:matrixcriterion} gives
\[
 D\!\left(\mathcal E^{\otimes n}(\rho)
       \middle\Vert[\mathcal E(\tau_A)]^{\otimes n}\right)
 \leq D\!\left(\mathcal N_\eta^{\otimes n}(\rho)
       \middle\Vert[\mathcal N(\tau_A)]^{\otimes n}\right).
\]
The replacement contraction in
Ref.~\cite[v1, Proposition 2.1, Eq. (8)]{MF2026} yields
\begin{equation}
 D\!\left(\mathcal E^{\otimes n}(\rho)
       \middle\Vert[\mathcal E(\tau_A)]^{\otimes n}\right)
 \leq\eta D\!\left(\mathcal N^{\otimes n}(\rho)
       \middle\Vert[\mathcal N(\tau_A)]^{\otimes n}\right).
 \label{sm:matrix:uniform}
\end{equation}
For qubits with $0<\eta_*\leq1$, take $\eta=\eta_*$ to obtain the
optimal factor of the fixed-anchor, fixed-recovery certificate.
If $C_E=0$, Eq.~\eqref{sm:matrix:environment} and positivity of the
geometric form imply $\mathcal E(X)=0$ for every traceless Hermitian
$X$. Thus $\mathcal E$ is a replacer channel, proving the same formula with
$\eta=0$ directly. This includes the qubit case $M=0$, for which
$\eta_*=0$.

Here is the contraction proof. Define the receiver replacement channel by
\[
 \mathcal L_\eta(Y)=\eta Y
 +(1-\eta)\operatorname{tr}(Y)\mathcal N(\tau_A).
\]
For any state $\xi_{B^n}$, applying $\mathcal L_\eta$ independently
gives the mixture of
$\xi_S\otimes[\mathcal N(\tau_A)]^{\otimes |S^c|}$ over random
subsets $S\subseteq[n]$, with the replacement copies placed on
the sites in $S^c$. Convexity of relative entropy and its
chain rule give
\begin{align*}
 D\!\left(\mathcal L_\eta^{\otimes n}(\xi)
       \middle\Vert[\mathcal N(\tau_A)]^{\otimes n}\right)
 &\leq\mathbb E_SD\!\left(\xi_S
       \middle\Vert[\mathcal N(\tau_A)]^{\otimes |S|}\right)\\
 &=\mathbb E_S\sum_{i\in S}
 D\!\left(\xi_{S_{<i}\cup\{i\}}
       \middle\Vert\xi_{S_{<i}}\otimes\mathcal N(\tau_A)\right)\\
 &\leq\mathbb E_S\sum_{i\in S}
 D\!\left(\xi_{\leq i}
       \middle\Vert\xi_{<i}\otimes\mathcal N(\tau_A)\right)\\
 &=\eta D\!\left(\xi
       \middle\Vert[\mathcal N(\tau_A)]^{\otimes n}\right).
\end{align*}
The inequality discards omitted predecessors by data processing.
No product assumption on $\xi$ is made.

If $\tau_A$ is stationary for $I_{\mathrm c}(\cdot,\mathcal N)$, then
\begin{equation}
 \begin{aligned}
 &\mathcal E^\dag\!\left(\log_2(\mathcal E(\tau_A))\right)
 -\mathcal N^\dag\!\left(\log_2(\mathcal N(\tau_A))\right)\\
 &\qquad=I_{\mathrm c}(\tau_A,\mathcal N)\one_A.
 \end{aligned}
 \label{sm:matrix:stationarity}
\end{equation}
Expanding relative entropy and using this identity on each input
factor proves
\begin{align}
 nI_{\mathrm c}(\tau_A,\mathcal N)
 -I_{\mathrm c}(\rho,\mathcal N^{\otimes n})
 &=D\!\left(\mathcal N^{\otimes n}(\rho)
       \middle\Vert[\mathcal N(\tau_A)]^{\otimes n}\right)\nonumber\\
 &\quad-D\!\left(\mathcal E^{\otimes n}(\rho)
       \middle\Vert[\mathcal E(\tau_A)]^{\otimes n}\right).
 \label{sm:matrix:anchored}
\end{align}
Together with Eq.~\eqref{sm:matrix:uniform}, this gives the claimed
gap with constant $1-\eta$ and
$Q(\mathcal N)=Q^{(1)}(\mathcal N)=I_{\mathrm c}(\tau_A,\mathcal N)$.
If $\eta<1$, equality forces
$\mathcal N^{\otimes n}(\rho)=[\mathcal N(\tau_A)]^{\otimes n}$.
Invertibility of $T$ implies injectivity of $\mathcal N$: a Hermitian
kernel element is traceless, and applying $\mathcal R$ then forces
it to vanish. Complex linearity extends this to all operators.
Tensor powers remain injective, so equality requires
$\rho=\tau_A^{\otimes n}$.

For an ensemble $\{p_x,\rho_x\}$ with average
$\sum_xp_x\rho_x=\tau_A^{\otimes n}$, multiply
Eq.~\eqref{sm:matrix:uniform} by $p_x$ and sum over $x$.
The ensemble-average receiver and environment outputs are exactly
$[\mathcal N(\tau_A)]^{\otimes n}$ and
$[\mathcal E(\tau_A)]^{\otimes n}$, so Donald's identity
\cite{Donald1987} identifies the two sums as the Holevo informations.
Thus $I(X:E^n)\le\eta I(X:B^n)$ for the classical label $X$.
This argument requires the specified average anchor and makes no
claim of the same inequality with a quantum reference system.

In particular, if fixed
measurement Fisher matrices satisfy
$C_E\preceq C\prec L=T^\dag D(\one_0+D)^{-1}T$, then
$\gamma=\|L^{-1/2}CL^{-1/2}\|_\infty<1$ gives the same argument
with $\eta=\sqrt\gamma$. The endpoint is allowed: the comparison
certificate for the replaced receiver only needs a nonstrict middle
inequality. Its deficit constant is exactly $1-\sqrt\gamma$.

\subsection{Stability under unrestricted channel perturbations}

\begin{proposition}[Openness of the qubit certificate]\label{prop:sm:qubit-openness}
Suppose $\Gamma^{\mathcal N}>0$, $\tau_A$ has full rank and is stationary
for coherent information,
and the reduced qubit criterion is strict, equivalently $\eta_*<1$.
There is an unrestricted neighborhood of $\mathcal N$ in which the
capacity and the full-rank optimizing anchor depend real analytically
on the channel. Product anchors uniquely optimize every blocklength,
with a positive deficit uniform on a sufficiently small neighborhood.
\end{proposition}
\begin{proof}

First the stationary Hessian is nonsingular. Let
$\mathcal K_\sigma$ denote the natural-log BKM operator, the
Fr\'echet derivative of $X\mapsto\ln(X)$ at $\sigma$.
Its eigenvalue formula gives
$\mathfrak B_{\tau_A}(X)\ge\lambda_{\max}(\tau_A)^{-1}\|X\|_2^2$ for Hermitian $X$, and
$\mathcal K_{\mathcal E(\tau_A)}
\preceq\mathcal S_{\mathcal E(\tau_A)}$.
BKM data processing under $\mathcal R$ and any feasible $D$ at
$\eta=1$ therefore yield, for $X\in\mathsf H_0(A)$,
\begin{align}
 D^2 I_{\mathrm c}(\tau_A,\mathcal N)[X,X]
 &\leq-\frac{\lambda_{\max}(\tau_A)^{-1}
 -\|D(\one_0+D)^{-1}\|_\infty}{\ln(2)}\|TX\|_2^2.
 \label{sm:matrix:hessian}
\end{align}
The coefficient is strictly positive and $T$ is invertible.

Next choose $0<\epsilon<1-\eta_*$ and replace the recovery by
\[
 \widehat{\mathcal R}(Y)=(1-\epsilon)\mathcal R(Y)
 +\epsilon\operatorname{tr}(Y)\tau_A.
\]
It still fixes the anchor and has
$\Gamma^{\widehat{\mathcal R}}_{B' A}\succeq
\epsilon \one_{B'}\otimes\tau_A>0$.
The recovered action becomes $(1-\epsilon)T$, so $M$ becomes
$(1-\epsilon)^{-2}M$ and its optimal coefficient becomes exactly
$\widehat\eta_* =\eta_* /(1-\epsilon)<1$.

On the positive-definite Choi cone, the positive square root of
$\Gamma^{\mathcal M}$ supplies Kraus operators depending real
analytically on a nearby channel $\mathcal M$.
For a full-rank input state, both output anchor states have full rank: for
the complement this follows because its entries are the Gram
matrix of a full Kraus basis in a positive-definite weighted inner product.
The coherent-information gradient is therefore real analytic.
Equation~\eqref{sm:matrix:hessian} and the implicit function theorem
give a unique nearby full-rank stationary state
$\tau_A(\mathcal M)$ depending real analytically on $\mathcal M$.

Correct the recovery at the moving anchor by
\begin{equation}
 \begin{aligned}
 \mathcal R_{\mathcal M}(Y)
 &=\widehat{\mathcal R}(Y)\\
 &\quad+\operatorname{tr}(Y)
 \left[\tau_A(\mathcal M)
 -\widehat{\mathcal R}(\mathcal M(\tau_A(\mathcal M)))\right].
 \end{aligned}
 \label{sm:matrix:corrected}
\end{equation}
The correction has zero trace and vanishes at the central channel.
Its Choi operator is $\one_{B'}$ tensored with the bracket. Hence
$\mathcal R_{\mathcal M}$ remains completely positive in a
neighborhood, is trace preserving, and maps
$\mathcal M(\tau_A(\mathcal M))$ to $\tau_A(\mathcal M)$ exactly.
Choose any $\bar\eta\in(\widehat\eta_*,1)$.
Invertibility of the recovered action and both strict inequalities
in Eq.~\eqref{sm:matrix:scalarcriterion} with $\eta=\bar\eta$
persist by continuity. Therefore every nearby channel has capacity
$I_{\mathrm c}(\tau_A(\mathcal M),\mathcal M)$, the unique optimizing product
input at every blocklength, and a uniform deficit constant
$1-\bar\eta>0$. The capacity is real analytic because this expression
is real analytic. The neighborhood is open in all trace-preserving
Hermiticity-preserving Choi coordinates, subject only to positivity;
no covariance or flag equations are retained.
\end{proof}

\subsection{A stronger rational gap for the flagged center}

Consider the following anisotropic qubit seed for the coherent
extensions in Sec.~\ref{sm:family:section}.\ref{sm:full-coherent-domain}:
\begin{equation}
 p^{(0)}=\frac{(997,1,1,1)}{1000},\qquad
 p^{(1)}=\frac{(598,1,1,400)}{1000},\qquad
 \mathcal N_0(X)=\frac{19}{25}\mathcal P_{p^{(0)}}(X)
                 \oplus\frac6{25}\mathcal P_{p^{(1)}}(X).
 \label{eq:channel}
\end{equation}
Here $\mathcal P_p(X)=\sum_{j=0}^3p_j\sigma_jX\sigma_j$.
Its Choi operator obeys
$\Gamma^{\mathcal N_0}_{A' B}\succeq(3/6250)\one_{A' B}$.
Pauli covariance makes $\tau_A=\one_A/2$ stationary, with
\[
 I_{\mathrm c}(\tau_A,\mathcal N_0)
 =1-\frac{19}{25}H(p^{(0)})-\frac6{25}H(p^{(1)}).
\]
Let $\mathcal R_0$ discard the flag and take
$\mathcal E=\mathcal N_0^c$ in this subsection.
We first derive its environmental matrix.
A Pauli channel with probabilities $p_j$ has complement
\[
 \mathcal E_p(X)_{ij}=\sqrt{p_ip_j}\,
 \operatorname{tr}(\sigma_iX\sigma_j),\qquad
 \mathcal E_p(\tau_A)=\operatorname{diag}(p).
\]
For $X=\sigma_k/\sqrt2$, the nonzero complementary entries occur
at the ordered pairs $(0,k),(k,0),(i,j),(j,i)$, where
$\{i,j,k\}=\{1,2,3\}$. Their squared magnitudes are respectively
$2p_0p_k$ and $2p_ip_j$. The geometric quadratic form is therefore
$4(\sqrt{p_0p_k}+\sqrt{p_ip_j})$. Different Pauli axes have
disjoint entry supports, so the response matrix is diagonal.
For the flagged channel, orthogonality of the receiver sectors
makes the complement block diagonal with blocks
$w_b\mathcal E_{p^{(b)}}$; its geometric form is the weighted sum
of the two branch forms. The recovered Pauli multipliers are
likewise the branch-weighted multipliers. Substitution gives
\begin{align}
 T_0&=\operatorname{diag}(2514/3125,2514/3125,249/250),\nonumber\\
 C_E&=2\operatorname{diag}(a_x,a_x,a_z),\nonumber\\
 a_x&=(38\sqrt{997}+12\sqrt{598}+278)/25000,\nonumber\\
 a_z&=(38\sqrt{997}+240\sqrt{598}+50)/25000.
 \label{sm:matrix:center}
\end{align}
Take $\eta=99/100$ and
$D=\operatorname{diag}(29/100,29/100,283/200)$.
Its trace is $399/200<2$. Squaring gives
$\sqrt{997}<31576/1000$ and $\sqrt{598}<24455/1000$, hence
$a_x<70854/10^6$ and $a_z<284764/10^6$.
These bounds give the strictly positive coordinate margins
\begin{align}
 [\eta^2T_0^\dag D(\one_0+D)^{-1}T_0-C_E]_{11}
 &>\frac{3731439003}{4199218750000},\nonumber\\
 [\eta^2T_0^\dag D(\one_0+D)^{-1}T_0-C_E]_{33}
 &>\frac{14951561}{100625000000}.
 \label{sm:matrix:rationalmargins}
\end{align}
The second coordinate equals the first. This certifies
\begin{equation}
 nQ(\mathcal N_0)-I_{\mathrm c}(\rho,\mathcal N_0^{\otimes n})
 \geq\frac1{100}
 D\!\left(\mathcal N_0^{\otimes n}(\rho)
       \middle\Vert[\mathcal N_0(\tau_A)]^{\otimes n}\right)
 \label{sm:matrix:rationalgap}
\end{equation}
for every blocklength and every correlated input.
The optimized coefficient for the same recovery is
$\eta_*=0.9887325169\ldots$; the rational statement above does
not depend on this decimal approximation.
The squared smallest Hilbert--Schmidt singular value of
$\mathcal N_0$ is $2247057/3906250$.
Pinsker's inequality, the traceless-Hermitian inequality
$\|X\|_1^2\geq2\|X\|_2^2$, and $\ln(2)<7/10$ also imply
\begin{equation}
 Q(\mathcal N_0)-I_{\mathrm c}(\rho,\mathcal N_0)
 \geq\frac1{125}\|\rho-\tau_A\|_2^2.
 \label{sm:matrix:inputgap}
\end{equation}

One can retain the same rational gap throughout an unrestricted open
neighborhood. Choose the full-Choi recovery
\[
 \mathcal R_*(Y)=\frac{999}{1000}\mathcal R_0(Y)
 +\frac1{1000}\operatorname{tr}(Y)\tau_A
\]
and $D_* =\operatorname{diag}(577/2000,577/2000,1421/1000)$.
Its trace is $999/500<2$, and
$\Gamma^{\mathcal R_*}_{B' A}\succeq \one_{B' A}/2000$.
At the same $\eta=99/100$, the conservative coordinate margins are
\begin{align}
 [\eta^2(999/1000)^2T_0^\dag D_*(\one_0+D_*)^{-1}T_0
        -C_E]_{11}
 &>\frac{676810044555891}{20971679687500000000},\nonumber\\
 [\eta^2(999/1000)^2T_0^\dag D_*(\one_0+D_*)^{-1}T_0
        -C_E]_{33}
 &>\frac{937162687469}{168125000000000000}.
 \label{sm:matrix:openmargins}
\end{align}
Both are positive, and the second-coordinate margin equals the first.
All constraints are now strict at a full-Choi recovery. The corrected
recovery in Eq.~\eqref{sm:matrix:corrected}, the implicit-function
argument, and continuity retain this fixed $\eta=99/100$ in a
sufficiently small open neighborhood. Thus Eq.~\eqref{sm:matrix:rationalgap}
holds there with $\mathcal N_0$ replaced by $\mathcal M$, capacity
$Q(\mathcal M)=I_{\mathrm c}(\tau_A(\mathcal M),\mathcal M)$,
and anchor $\tau_A(\mathcal M)$, so its product output is explicitly
$[\mathcal M(\tau_A(\mathcal M))]^{\otimes n}$.

\section{An analytic family in every input dimension}
\label{sm:general-family}

This section proves the dimension-dependent family theorem without
numerical optimization. It also makes explicit how arbitrary branch
noise can be included. Flagged mixtures and generalized erasure channels
are established constructions \cite{SG2021,LLS2018Dephrasure,SW2025};
the result here is a sufficient analytic parameter region for their
global coherent-information optimization, together with its uniform
deficit and stability in the unrestricted channel space.

\subsection{An isotropic measurement form in arbitrary dimension}

A tangent matrix is \emph{isotropic} when it assigns the same quadratic
response to every Hilbert--Schmidt direction. Explicitly,
\begin{equation}
 C=c\,\one_0
 \quad\Longleftrightarrow\quad
 C(X)=cX\quad(X\in\mathsf H_0(A)),
 \qquad C_{ab}=c\delta_{ab}.
 \label{eq:general:isotropic-meaning}
\end{equation}
Thus $\langle X,CX\rangle=c\|X\|_2^2$.
Here $c$ is a scalar and $\one_0$ is the identity on the
$(d^2-1)$-dimensional tangent space, with $d=|A|$.
The construction below uses weighted projective two-design measurements
\cite{Scott2006}; its trace bound is the maximally mixed case of the
Gill--Massar bound \cite{GM2000}.

\begin{lemma}[Isotropic measurements and the Fisher trace bound]
\label{lem:sm:isotropic-measurement}
Let $d=|A|\ge2$. At $\pi_A=\one_A/d$, every isotropic tangent matrix
$C=c\,\one_0$ with $0\le c\le d/(d+1)$ is a measurement Fisher matrix.
Every measurement Fisher matrix $D$ satisfies $\tr(D)\le d(d-1)$.
\end{lemma}
\begin{proof}
Let $d=|A|\ge2$ and $\pi_A=\one_A/d$. A finite weighted projective
two-design consists of unit vectors $|\psi_j\rangle$ and probabilities
$\mu_j>0$ such that
\begin{equation}
 \sum_j\mu_j|\psi_j\rangle\langle\psi_j|^{\otimes2}
 =\frac{\one_{A^{\otimes2}}+\mathbb F}{d(d+1)},
 \label{eq:general:design}
\end{equation}
where $\mathbb F$ swaps the two copies of $A$. Such a finite design
exists in every dimension: the right side is the Haar average of the
left-side integrand, and Caratheodory's theorem represents an element
of this finite-dimensional convex hull by a finite convex combination.
Weighted designs and their POVMs are standard \cite{Scott2006}.
Taking a partial trace in Eq.~\eqref{eq:general:design} gives
$\sum_j\mu_j|\psi_j\rangle\langle\psi_j|=\pi_A$.
Consequently $E_j=d\mu_j|\psi_j\rangle\langle\psi_j|$ is a POVM.
At the anchor $\pi_A$, its Fisher quadratic form is
\begin{align}
 \sum_j\frac{[\tr(E_jX)]^2}{\tr(E_j\pi_A)}
 &=\frac{d}{d+1}\bigl([\tr(X)]^2+\tr(X^2)\bigr)\nonumber\\
 &=[\tr(X)]^2+
 \frac{d}{d+1}\|X-\tr(X)\pi_A\|_2^2.
 \label{eq:general:designfisher}
\end{align}
More explicitly, put $\Pi_j=|\psi_j\rangle\langle\psi_j|$.
Since $\tr(E_j\pi_A)=\mu_j$, the coordinate formula gives
\begin{equation}
 D_{ab}=d^2\sum_j\mu_j\tr(\Pi_jF_a)\tr(\Pi_jF_b)
       =\frac{d}{d+1}\delta_{ab},
 \qquad D=\frac{d}{d+1}\one_0.
 \label{eq:general:isotropic-fisher}
\end{equation}
Thus $D(X)=dX/(d+1)$ for every traceless Hermitian $X$.
In particular, a qubit has $D=(2/3)\one_3$, with $\tr D=2$.
The dimension $d$ is that of the physical input, whereas $D$ has
$d^2-1$ rows and columns.
To realize $C=c\,\one_0$, use this POVM with probability
$q=c(d+1)/d$ and the one-outcome measurement with probability $1-q$,
recording the choice in the outcome. The latter has zero tangent Fisher
information, so the resulting matrix is $C=qD$.
No downward-closure assertion for the full higher-dimensional
measurement region is required.

There is also a sharp scalar constraint on an arbitrary measurement
Fisher matrix $D$ at $\pi_A$. In an orthonormal traceless Hermitian
basis, completeness of that basis gives
\begin{equation}
 \tr(D)=d\sum_j\frac{\tr(E_j^2)}{\tr(E_j)}-d
 \le d(d-1).
 \label{eq:general:fishertrace}
\end{equation}
The inequality uses $\tr(E_j^2)\le[\tr(E_j)]^2$ and
$\sum_j\tr(E_j)=d$. This is the maximally mixed specialization of
the standard multiparameter measurement-information bound
\cite{GM2000}. Equation~\eqref{eq:general:designfisher} attains it
isotropically. It will show that the scalar condition below is
optimal for the specified recovery of the erasure family.

\end{proof}

The positive-input compression and transfer proofs in
Sec.~\ref{sm:matrix:section} hold in every input dimension whenever
both quadratic forms are measurement-admissible. In particular,
the estimate $\|X\|_2^2\le\|X\|_1^2/2$ holds for every traceless
Hermitian $X$: if the positive and negative eigenvalues have total
mass $a$, their squared sums are at most $a^2$ each. Hence the
gentle-measurement and matrix-completion proof is unchanged.

\subsection{The depolarizing environmental response}

Fix a Weyl unitary basis $\{W_u\}_{u\in\mathbb Z_d^2}$, with
$W_0=\one_A$ and $\tr(W_u^{\dag} W_v)=d\delta_{uv}$. Define
\begin{equation}
 \mathcal D_{p,A\to A}(X)
 =(1-p)X+\frac{p}{d^2-1}\sum_{u\ne0}W_uXW_u^{\dag},
 \qquad 0\le p\le1.
 \label{eq:general:depol}
\end{equation}
Put
\begin{equation}
 a=1-p,\quad b=\frac{p}{d^2-1},\quad
 \lambda=a-b,\quad
 \gamma=2\sqrt{ab}+(d^2-2)b.
 \label{eq:general:coefficients}
\end{equation}
\begin{lemma}[Depolarizing environmental response]\label{lem:sm:depol-response}
The action of $\mathcal D_p$ on traceless Hermitian operators is
$\lambda\,\one_0$. In the Weyl Kraus representation its complementary
anchor is $\operatorname{diag}(a,b,\ldots,b)$. For traceless Hermitian
$X$, its geometric quadratic response is
\begin{equation}
 \mathfrak G_{\mathcal D_p^c(\pi_A)}(\mathcal D_p^c(X))
 =\sum_{u,v}\sqrt{p_up_v}
       |\tr(W_uXW_v^{\dag})|^2
 =d\gamma\|X\|_2^2.
 \label{eq:general:depolresponse}
\end{equation}
\end{lemma}
\begin{proof}
Here $p_0=a$ and $p_u=b$ otherwise. To verify the last equality,
orthogonality of the Weyl basis gives
$\sum_{u,v}|\tr(W_uXW_v^{\dag})|^2=d^3\|X\|_2^2$.
The terms with exactly one zero index have total
$2d\|X\|_2^2$, and the term with two zero indices vanishes.
Their coefficients are respectively $\sqrt{ab}$ and $b$,
which proves Eq.~\eqref{eq:general:depolresponse}. Zero probabilities
are interpreted on the fixed complementary support or by continuity.
\end{proof}

\subsection{Arbitrary noise in an occasional receiver branch}

Let $\Lambda_{A\to C}$ be any channel for which $\pi_A$ is stationary
for coherent information. The receiver knows which branch occurred
in the channel
\begin{equation}
 \mathcal N_{p,w,\Lambda,A\to A\oplus C}(X)
 =(1-w)\mathcal D_p(X)\oplus w\Lambda(X),
 \qquad 0\le w<1.
 \label{eq:general:flagged}
\end{equation}
The sender does not select that branch. A complementary channel is
the corresponding direct sum of the complements, so for every input
$\rho$,
\begin{equation}
 I_{\mathrm c}(\rho,\mathcal N_{p,w,\Lambda})
 =(1-w)I_{\mathrm c}(\rho,\mathcal D_p)+wI_{\mathrm c}(\rho,\Lambda).
 \label{eq:general:branchci}
\end{equation}
In particular $\pi_A$ is stationary. Its coherent information is
\begin{align}
 I_{\mathrm c}(\pi_A,\mathcal N_{p,w,\Lambda})
 &=(1-w)\bigl[\log_2(d)-h_2(p)-p\log_2(d^2-1)\bigr]
       \nonumber\\
 &\quad+wI_{\mathrm c}(\pi_A,\Lambda).
 \label{eq:general:capacity}
\end{align}

Geometric-metric data processing for $\Lambda^c$, with
$\mathcal S_{\pi_A}(X)=dX$ for $X\in\Lin(A)$, bounds its environmental matrix by
$d\,\one_0$. Direct-sum weights enter linearly in the geometric form.
Together with Eq.~\eqref{eq:general:depolresponse}, this gives
\begin{equation}
 C_E\preceq d[(1-w)\gamma+w]\,\one_0.
 \label{eq:general:environmentbound}
\end{equation}
Use the recovery which retains the first output branch and replaces
the second by $\pi_A$:
$\mathcal R(Y\oplus Z)=Y+\tr(Z)\pi_A$.
It preserves the anchor and has traceless recovered action
$T=(1-w)\lambda\,\one_0$.

For $0<\eta\le1$, assume
\begin{equation}
 \boxed{\quad
 (2d+1)[(1-w)\gamma+w]
 \le\eta^2(1-w)^2\lambda^2.
 \quad}
 \label{eq:general:criterion}
\end{equation}
This condition forces $\lambda\ne0$: if $\lambda=0$, then
$\gamma=1$ and the left side is $2d+1$, whereas the right side
vanishes. Since $w<1$, the recovered tangent action $T$ is
therefore invertible.
Choose $D=\frac{d}{d+1}\one_0$ and
$C=d[(1-w)\gamma+w]\,\one_0$. Both are measurement Fisher matrices:
the criterion gives $C\preceq d\,\one_0/(2d+1)\preceq D$,
using $|\lambda|\le1$ and $\eta\le1$. Moreover
\begin{equation}
 C_E\preceq C\preceq
 \eta^2T^{\dag}D(\one_0+D)^{-1}T,
 \label{eq:general:certificate}
\end{equation}
because $D(\one_0+D)^{-1}=\frac{d}{2d+1}\one_0$.
The transfer proof and independent receiver replacement therefore give
\begin{align}
 D\!\left(\mathcal E^{\otimes n}(\rho)
       \,\middle\Vert\,\mathcal E(\pi_A)^{\otimes n}\right)
 &\le\eta D\!\left(\mathcal N^{\otimes n}(\rho)
       \,\middle\Vert\,\mathcal N(\pi_A)^{\otimes n}\right),
       \nonumber\\
 nI_{\mathrm c}(\pi_A,\mathcal N)
 -I_{\mathrm c}(\rho,\mathcal N^{\otimes n})
 &\ge(1-\eta)
 D\!\left(\mathcal N^{\otimes n}(\rho)
       \,\middle\Vert\,\mathcal N(\pi_A)^{\otimes n}\right).
 \label{eq:general:gap}
\end{align}
Here $\mathcal N=\mathcal N_{p,w,\Lambda}$ and $\mathcal E$ is
a complementary channel.
This proves
$Q(\mathcal N)=Q^{(1)}(\mathcal N)=I_{\mathrm c}(\pi_A,\mathcal N)$.
When $\eta<1$, $\lambda\ne0$ and the good branch makes
$\mathcal N$ injective, giving the unique optimizer
$\pi_A^{\otimes n}$ at every blocklength. In particular
$I_{\mathrm c}(\pi_A,\mathcal N)>0$,
since pure inputs have zero coherent information and differ from
the unique full-rank optimizer.

There is no restriction on the amount of noise in $\Lambda$.
If it does not have a stationary maximally mixed input, replace it by
the receiver-flagged Weyl symmetrization
\begin{equation}
 \widehat\Lambda(X)=\frac1{d^2}
       \bigoplus_{u\in\mathbb Z_d^2}\Lambda(W_uXW_u^{\dag}).
 \label{eq:general:symmetrization}
\end{equation}
Input Weyl conjugation permutes the output sectors. Equivalently,
its coherent-information gradient at $\pi_A$ is the Weyl average
of the gradient of $\Lambda$, which is scalar. Thus $\pi_A$ is
stationary, and Eq.~\eqref{eq:general:branchci} gives
$I_{\mathrm c}(\pi_A,\widehat\Lambda)=I_{\mathrm c}(\pi_A,\Lambda)$.
The dimension-dependent condition therefore yields exact capacity
for a construction from \emph{every} channel $\Lambda_{A\to C}$.
If $\Lambda$ already has the required stationarity, these extra
receiver flags are unnecessary.

\subsection{A closed analytic parameter region and unrestricted openness}

The condition has a simple dimension-uniform subregion:
\begin{equation}
 0\le w\le\frac1{4d+6},\qquad
 0\le p\le\frac1{400d},\qquad
 \eta=\frac{19}{20}.
 \label{eq:general:box}
\end{equation}
No root-finding is needed. Since
$\gamma\le2\sqrt{p/(d^2-1)}+p$,
\begin{align}
 (2d+1)[(1-w)\gamma+w]
 &\le\frac12+
 \frac{2d+1}{10\sqrt{d(d^2-1)}}+
 \frac{2d+1}{400d}\nonumber\\
 &\le\frac12+\frac1{2\sqrt6}+\frac1{160}
 <\frac{57}{80}.
 \label{eq:general:boxleft}
\end{align}
The middle function decreases for $d\ge2$: logarithmic
differentiation, or direct expansion after squaring, shows that
$(2d+1)^2/[d(d^2-1)]$ is decreasing.
The strict last inequality is $1/(2\sqrt6)<33/160$,
whose squared form is $25600<26136$.
On the other side, $1-w\ge13/14$ and
$\lambda\ge599/600$, so
\begin{equation}
 \eta^2(1-w)^2\lambda^2
 \ge\left(\frac{19}{20}\right)^2
    \left(\frac{13}{14}\right)^2
    \left(\frac{599}{600}\right)^2
 >\frac34>\frac{57}{80}.
 \label{eq:general:boxright}
\end{equation}
Thus the same gap $1/20$ works throughout the box.

If $p,w>0$ and the bad channel has positive definite Choi operator,
then the direct-sum channel does too. The full-Choi negative-input
coherent-information argument in Sec.~\ref{sm:family:section}
excludes degradability and the less-noisy order. These conclusions
also apply after the Weyl symmetrization.

The strict box inequalities give unrestricted open neighborhoods in
every input dimension. To see why the qubit-only description of the
full measurement region is unnecessary, choose an isotropic $C$ strictly
between the environmental upper bound and the right side of
Eq.~\eqref{eq:general:certificate}. Realize $C$ and $D$ by fixed finite
POVMs as above. At a nearby full-rank anchor $\tau_A$, keep the same POVM
effects and normalize their Fisher forms with the probabilities
$\tr(E_j\tau_A)$. Their matrices vary continuously because all these
probabilities remain positive. Both strict inequalities in
Eq.~\eqref{eq:general:certificate} therefore persist.

The rest of the open-neighborhood proof is the same analytic argument
as for qubits: BKM data processing and
$\mathfrak B_{\tau_A}(X)\ge\lambda_{\max}(\tau_A)^{-1}\|X\|_2^2$ for Hermitian $X$ make the
one-use stationary Hessian negative definite; a small replacer admixture
makes the recovery Choi operator positive definite; and the correction
\[
 \mathcal R_{\mathcal M}(Y)=\mathcal R_*(Y)+
 \tr(Y)\bigl[\tau_A(\mathcal M)
 -\mathcal R_*(\mathcal M(\tau_A(\mathcal M)))\bigr]
\]
keeps it trace preserving and exactly anchor preserving.
The implicit function theorem and strictness give an unrestricted
neighborhood on which the full-rank optimizing anchor is unique and both
the anchor and the capacity depend analytically on the channel, with the
same $1/20$ deficit after shrinking that neighborhood.
Only the fixed POVMs are continued; no global geometry of the
higher-dimensional measurement cone is assumed.

\subsection{Depolarizing noise and flagged erasure}

A particularly simple choice is the trace channel into a one-dimensional
output, giving
\begin{equation}
 \mathcal L_{p,w,A\to A\oplus\mathbb C}(X)
 =(1-w)\mathcal D_p(X)\oplus w\tr(X).
 \label{eq:general:losschannel}
\end{equation}
This is a generalized erasure channel in the established sense
of Ref.~\cite[Eq.~(34)]{SG2021}. Its exact capacity on the region
\eqref{eq:general:criterion}, and in particular on the box
\eqref{eq:general:box}, is
\begin{equation}
 \boxed{\quad
 Q(\mathcal L_{p,w})=(1-2w)\log_2(d)
 -(1-w)[h_2(p)+p\log_2(d^2-1)].
 \quad}
 \label{eq:general:losscapacity}
\end{equation}
The construction and the entropy expression at $\pi_A$ are standard
bookkeeping for a flagged channel; the result proved above is their
equality to globally regularized capacity on an explicit region.
For $p,w>0$ in the certified region, the Choi operator is positive definite, with blocks
$(1-w)\Gamma^{\mathcal D_p}$ and $w\one_{A'}$. Thus these channels are
nondegradable. Whenever the criterion holds for some $\eta<1$, they
also have unrestricted open single-letter neighborhoods among channels
from dimension $d$ to dimension $d+1$.

\subsection{Exact optimization over recoveries and measurements}
\label{sm:general:allrecovery}

The isotropic certificate is optimal for the depolarizing--erasure
family even when the recovery and both measurements are unrestricted.
The anchor remains fixed at $\pi_A=\one_A/d$.

\begin{proposition}[Exact certificate feasibility at the maximally mixed anchor]
\label{prop:general:allrecovery}
Let $d\ge2$, $0\le p\le1$, $0\le w<1$, and $0<\eta\le1$.
For $\mathcal L_{p,w}$ in Eq.~\eqref{eq:general:losschannel},
there exist a recovery channel $\mathcal R_{A\oplus\mathbb C\to A}$
with $\mathcal R\mathcal L_{p,w}(\pi_A)=\pi_A$ and measurement
Fisher matrices $C,D$ at $\pi_A$ satisfying
Eq.~\eqref{eq:matrixcriterion} if and only if
Eq.~\eqref{eq:general:criterion} holds.
The recovery retaining the good branch and preparing $\pi_A$ on
erasure, together with the isotropic two-design measurement,
attains every feasible value of $\eta$.
\end{proposition}

\begin{proof}
Put $m=d^2-1$, $t=(1-w)\lambda$, and
\[
 c=d[(1-w)\gamma+w].
\]
The erasure complement is the identity channel, so the environmental
matrix is exactly $C_E=c\,\one_0$.
Restrict an arbitrary recovery to the good output sector:
\[
 \mathcal R_0(X)=\mathcal R(X\oplus0).
\]
This restriction is a channel from dimension $d$ to dimension $d$.
It need not be unital. Let $S$ be its real matrix on the traceless
Hermitian space. For every traceless $X$, the erasure sector of
$\mathcal L_{p,w}(X)$ vanishes and the good sector equals $tX$.
Consequently the recovered tangent matrix is
\begin{equation}
 T=tS.
 \label{eq:general:arbitraryrecoveryT}
\end{equation}
Possible action of $\mathcal R$ on off-diagonal output sectors
does not affect this identity.

We need a scalar bound on $S$ that remains valid for nonunital
$\mathcal R_0$. Choose an orthonormal traceless Hermitian basis
$\{F_a\}_{a=1}^m$ and write a Haar-distributed pure state as
$\psi=\pi_A+\sum_a x_aF_a$. The second moment
$\mathbb E(\psi^{\otimes2})=(\one_{A^{\otimes2}}+\mathbb F)/[d(d+1)]$ gives, with $\mathbb F$ the swap operator on $A\otimes A$,
\[
 \mathbb E x_a=0,\qquad
 \mathbb E(x_ax_b)=\frac{\delta_{ab}}{d(d+1)}.
\]
Expanding the output purity therefore yields
\begin{equation}
 \mathbb E\tr\bigl(\mathcal R_0(\psi)^2\bigr)
 =\tr\bigl(\mathcal R_0(\pi_A)^2\bigr)
  +\frac{\tr(S^{\dag}S)}{d(d+1)}.
 \label{eq:general:recoverypurity}
\end{equation}
Every output state has purity at most one, while
$\tr\bigl(\mathcal R_0(\pi_A)^2\bigr)\ge1/d$. Hence
\begin{equation}
 \tr(S^{\dag}S)\le d^2-1=m.
 \label{eq:general:recoverybudget}
\end{equation}
This is the standard upper bound on channel unitarity
\cite[Propositions 1 and 7]{WGHF2015}; the short derivation above
fixes the normalization and includes nonunital recoveries.

Suppose first that $c>0$ and that the certificate holds. Then
$T$ must be invertible: otherwise a nonzero $X\in\ker T$ would
give $c\|X\|_2^2\le0$. Thus $t\ne0$ and $S$ is invertible.
Set $a_\eta=\eta^2t^2>0$. Dropping the intermediate matrix $C$
from the certificate gives
\[
 c\,\one_0\preceq a_\eta S^{\dag}D(\one_0+D)^{-1}S.
\]
Congruence by $S^{-1}$ implies
\[
 \frac{c}{a_\eta}(SS^{\dag})^{-1}
 \preceq D(\one_0+D)^{-1}\prec\one_0.
\]
Inverting the complementary positive matrices reverses their
order and gives the exact lower bound
\begin{equation}
 D\succeq c(a_\eta SS^{\dag}-c\,\one_0)^{-1}.
 \label{eq:general:recoveryDlower}
\end{equation}
In particular every eigenvalue $r_i$ of $SS^{\dag}$ satisfies
$a_\eta r_i>c$. Their average obeys
$\overline r=m^{-1}\sum_i r_i\le1$ by
Eq.~\eqref{eq:general:recoverybudget}.

On $r>c/a_\eta$, the function
$f(r)=c/(a_\eta r-c)$ is decreasing and strictly convex, since
\[
 f'(r)=-\frac{a_\eta c}{(a_\eta r-c)^2}<0,
 \qquad
 f''(r)=\frac{2a_\eta^2c}{(a_\eta r-c)^3}>0.
\]
Jensen's inequality and $\overline r\le1$ therefore imply
\begin{equation}
 \tr(D)\ge\sum_{i=1}^m f(r_i)
 \ge m f(\overline r)
 \ge\frac{mc}{a_\eta-c}.
 \label{eq:general:recoveryjensen}
\end{equation}
The denominator is positive because
$1\ge\overline r>c/a_\eta$.
Combining this with the measurement bound
$\tr(D)\le d(d-1)$ from Eq.~\eqref{eq:general:fishertrace} gives
\[
 \frac{c}{a_\eta-c}\le\frac{d}{d+1},
 \qquad\text{or equivalently}\qquad
 (2d+1)[(1-w)\gamma+w]
 \le\eta^2(1-w)^2\lambda^2.
\]
This proves necessity for every anchor-preserving recovery and
arbitrary measurement POVMs.

For sufficiency choose
$\mathcal R(Y\oplus z)=Y+z\pi_A$,
$D=d\,\one_0/(d+1)$, and $C=c\,\one_0$.
The recovery preserves the anchor and gives $T=t\,\one_0$.
The stated inequality gives
$c\le\eta^2t^2d/(2d+1)\le d/(2d+1)<d/(d+1)$,
using $\eta\le1$ and $|t|\le1$.
Thus $C$ is realized by mixing the two-design POVM with the
trivial measurement, and $D$ is the two-design Fisher matrix.
They satisfy the required operator comparison exactly.

Finally, $c=0$ occurs only when $p=w=0$ because
$d\ge2$ and $\gamma=2\sqrt{ab}+(d^2-2)b$.
Then $\mathcal L_{p,w}$ is the identity into the good sector,
and $C=D=0$ with the natural recovery is feasible for every
$0<\eta\le1$. This also proves sufficiency in the zero case.
\end{proof}

For $\lambda=0$ one has $\gamma=1$ and $c=d>0$, while
$T=0$ for every recovery, so no certificate exists.
For $\lambda\ne0$, define
\begin{equation}
 \eta_{\mathrm{iso}}=
 \frac{\sqrt{(2d+1)[(1-w)\gamma+w]}}
 {(1-w)|\lambda|}.
 \label{eq:general:optimaleta}
\end{equation}
When $c>0$, feasibility for some $0<\eta\le1$ is equivalent to
$\eta_{\mathrm{iso}}\le1$, and the minimum retention factor is
exactly $\eta_{\mathrm{iso}}$, attained by the natural recovery
and the two-design. When $c=0$, its infimum is zero.
This optimizes all recoveries and measurements in the stated
certificate at the fixed anchor $\pi_A$; it does not characterize
the full single-letter-capacity region.

The parameter boundary is also explicit. Set $A_d=2d+1$.
For fixed $p,\eta$ with $\lambda\ne0$, the feasible weights are
\begin{equation}
 0\le w\le1-
 \frac{2A_d}{A_d(1-\gamma)+
 \sqrt{A_d^2(1-\gamma)^2+4A_d\eta^2\lambda^2}},
 \label{eq:general:radicalboundary}
\end{equation}
provided the right side is nonnegative. Indeed, setting $s=1-w$
reduces the condition to
$\eta^2\lambda^2s^2+A_d(1-\gamma)s-A_d\ge0$.
This quadratic has exactly one positive root; rationalizing it
gives the expression subtracted from one above.
At $p=0$ and $\eta=1$, the largest certified erasure weight is
$[2d+3-\sqrt{(2d+3)^2-4}]/2$.
The noiseless erasure channel has the larger known single-letter
regime $w\le1/2$ \cite{BDS1997}. It is degradable there: retaining
the good output with conditional probability $w/(1-w)$ and
otherwise producing an erasure flag simulates the complement.
This illustrates the certificate's scope.

At $\eta_{\mathrm{iso}}=1$, the capacity formula remains valid,
but this argument supplies no strictly positive relative-entropy
deficit or unrestricted open neighborhood. If
$\eta_{\mathrm{iso}}<1$, choosing any
$\eta\in(\eta_{\mathrm{iso}},1)$ makes the matrix inequalities
strict after inserting an intermediate isotropic $C$.
For $p,w>0$, the full-Choi argument then supplies unrestricted
open neighborhoods with the same chosen deficit $1-\eta$.

For $w=1/(4d+6)$ and $0<p\le1/(400d)$, the comparison with the
supplied general low-noise regions is entirely analytic:
\begin{equation}
 \log_2(d)-Q(\mathcal L_{p,w})
 \ge2w\log_2(d)=\frac{\log_2(d)}{2d+3}
 >\frac1{12d^2}.
 \label{eq:general:entropyseparation}
\end{equation}
The exact optimal recovery error is
\begin{equation}
 \inf_{\mathcal R}\frac12\|
 \mathcal R\mathcal L_{p,w}-\id_A\|_\diamond
 =(1-w)p+w\left(1-\frac1{d^2}\right)
 >\frac1{10d}.
 \label{eq:general:recoveryseparation}
\end{equation}
For the equality, test the recovered normalized Choi state against
the maximally entangled projector. Conditional on the good branch,
its largest eigenvalue is $1-p$, so no channel on the output can
give overlap exceeding $1-p$. Indeed the adjoint image of the
maximally entangled projector is positive and has trace one.
Conditional on erasure, every recovered output is independent of
the untouched half and has overlap exactly $1/d^2$.
This yields the displayed lower bound on half diamond distance.
Retaining the good branch and preparing $\pi_A$ on erasure attains
it, because the resulting Weyl channel has total nonidentity
probability $(1-w)p+w(1-d^{-2})$.
Finally, for $d\ge2$,
$(1-d^{-2})/(4d+6)>1/(10d)$ follows from
$6d^2-6d-10>0$.
Equation~\eqref{eq:general:entropyseparation} exceeds the sufficient
deficit $1/(12d^2)$ of Ref.~\cite[Theorem~2]{BL2026}, while
Eq.~\eqref{eq:general:recoveryseparation} exceeds the sufficient
recovery-error scale $10^{-5}/d$ of
Ref.~\cite[v1, Theorem~A.1; v2, Theorem~1.1]{MF2026}.
Strict separation persists on
sufficiently small unrestricted neighborhoods.

No claim is made that generalized erasure, flags, Haar measurements,
or the use of a noisy branch is a new construction. The additional
assertions are the proved analytic capacity region for full-Choi
nondegradable channels, the blocklength-independent deficit, and
the unrestricted open class outside the stated earlier regions.

\section{Structural separation from earlier channel classes}
\label{sm:family:section}

\subsection{Why the full-Choi family is outside the less-noisy classes}

For an ensemble $\{p_x,\rho_x\}$, the difference of its receiver and
environment Holevo informations is
\begin{equation}
 \chi_B-\chi_E
 =I_{\mathrm c}\!\left(\sum_xp_x\rho_x,\mathcal N\right)
  -\sum_xp_x I_{\mathrm c}(\rho_x,\mathcal N).
 \label{sm:family:holevoidentity}
\end{equation}
Consequently the less-noisy receiver order is equivalent to concavity
of coherent information \cite{Watanabe2012,HRF2022,SW2025}.
Every stronger information order in
Ref.~\cite[Definition III.2]{SW2025}, including informational
degradability and regularized less noisiness, implies this order.

\begin{proposition}[Full Choi rank excludes the less-noisy receiver order]
\label{prop:sm:full-choi-separation}
A channel with positive-definite Choi operator and input dimension at
least two has a mixed input with negative coherent information.
Consequently its coherent information is not concave, and it is not
less noisy than its environment. In particular it is neither degradable
nor conjugate degradable.
\end{proposition}
\begin{proof}
Choose $0<c<1$ and a full-rank state $\sigma$ such that
\begin{equation}
 \mathcal N=c\mathcal R^\sigma+(1-c)\mathcal M,
 \qquad \mathcal R^\sigma(X)=\tr(X)\sigma,
 \label{sm:family:floor}
\end{equation}
with $\mathcal M$ a channel. Choose orthogonal pure inputs
$\psi_0,\psi_1$, and let $\rho_u=(1-u)\psi_0+u\psi_1$.
Put $B_j=\mathcal N(\psi_j)$ and
$K=\log_2\!\left(\frac{1}{c\lambda_{\min}(\sigma)}\right)$.
Donald's relative-entropy identity \cite{Donald1987} implies
$\chi_B\leq uD(B_1\Vert B_0)$.
Since $B_0\succeq c\sigma$, operator monotonicity of the logarithm
gives $D(B_1\Vert B_0)\leq K$.
In a dilation of Eq.~\eqref{sm:family:floor}, the environment can
measure the branch flag; in the replacer branch it retains the input.
For the orthogonal binary ensemble this yields
$\chi_E\geq c h_2(u)$ by data processing.
Both pure components have zero coherent information, so
\begin{equation}
 I_{\mathrm c}(\rho_u,\mathcal N)
 =\chi_B-\chi_E\leq Ku-ch_2(u)<0
 \label{sm:family:negativeci}
\end{equation}
for sufficiently small $u>0$.
Thus coherent information is not concave and the receiver is not
less noisy than its complement. Degradable and conjugate-degradable
channels satisfy the excluded order, so they are excluded as well.
This supporting comparison uses the established near-pure negative
coherent-information mechanism \cite{Siddhu2021,SD2022}; it is not
one of the article's new main results.
\end{proof}

\begin{corollary}[Private information and degradable simulation]
\label{cor:sm:private-separation}
If a full-Choi channel with input dimension at least two has a full-rank
global one-use optimizer, then $P^{(1)}(\mathcal N)>Q^{(1)}(\mathcal N)$.
It cannot be obtained by pre- and post-processing a degradable channel
with the same one-use coherent information.
\end{corollary}
\begin{proof}
We use private information to compare with the degradable simulations
of Ref.~\cite[Theorem III.8]{SW2025} and the degradable
flagged-extension bounds of Ref.~\cite{KFG2022}.
Here $P^{(1)}(\mathcal N)=\sup_{\{p_x,\rho_x\}}
[I(X:B)-I(X:E)]$ is the one-use private information and
$P(\mathcal N)=\sup_{m\geq1}P^{(1)}(\mathcal N^{\otimes m})/m$
is the private capacity \cite{Devetak2005,Watanabe2012}.
If $\tau_A>0$ is an optimizer and $I_{\mathrm c}(\rho,\mathcal N)<0$, choose
$p>0$ with $\tau_A-p\rho\succeq0$ and decompose the remainder into
pure states. Equation~\eqref{sm:family:holevoidentity} gives an
ensemble with private information
$Q^{(1)}(\mathcal N)-pI_{\mathrm c}(\rho,\mathcal N)>Q^{(1)}(\mathcal N)$.
This is Watanabe's argument \cite[Proposition 2]{Watanabe2012},
so $P^{(1)}(\mathcal N)>Q^{(1)}(\mathcal N)$.
If $\mathcal N=\mathcal D\circ\mathcal L\circ\mathcal A$ for a
degradable $\mathcal L$ with matching coherent information, then
private-capacity data processing and $P(\mathcal L)=Q^{(1)}(\mathcal L)$
would imply
\[
 P^{(1)}(\mathcal N)\leq P(\mathcal N)
 \leq P(\mathcal L)=Q^{(1)}(\mathcal L)=Q^{(1)}(\mathcal N),
\]
a contradiction. This excludes degradable simulators with matching
one-use coherent information. For the certified channels,
$Q(\mathcal N)=Q^{(1)}(\mathcal N)$, so it also excludes capacity-matched
degradable simulation. The general simulation principle with an
arbitrary already-additive nondegradable simulator remains possible.
\end{proof}

\subsection{An analytic criterion for arbitrary flagged Pauli mixtures}
\label{sm:flagged-pauli-region}

Let $w_b>0$ sum to one, let $p^{(b)}$ be arbitrary qubit Pauli
probability vectors, and define
$\mathcal N_{A\to FQ}(X)=\bigoplus_b w_b\mathcal P_{p^{(b)}}(X)$.
The anchor $\pi_A=\one_A/2$ is stationary by Pauli covariance.
Choose a Pauli correction $\sigma_{\ell_b}$ in each receiver sector
and let $\chi_{\ell_b,j}\in\{\pm1\}$ be its conjugation sign on
$\sigma_j$. The recovery applies these corrections, discards the
flag, and with probability $1-\alpha$ replaces its output by $\pi_A$,
where $0<\alpha\le1$.
For $\{j,k,l\}=\{1,2,3\}$ set
\begin{align}
 \lambda_{b,j}&=p_0^{(b)}+p_j^{(b)}-p_k^{(b)}-p_l^{(b)},\nonumber\\
 t_j&=\alpha\sum_b w_b\chi_{\ell_b,j}\lambda_{b,j},\nonumber\\
 v_j&=4\sum_b w_b\left(
       \sqrt{p_0^{(b)}p_j^{(b)}}+
       \sqrt{p_k^{(b)}p_l^{(b)}}\right).
 \label{eq:general:pauliseedcoefficients}
\end{align}
In the orthonormal Pauli tangent basis, the recovered matrix is
$T=\operatorname{diag}(t_1,t_2,t_3)$ and the environmental matrix
is $C_E=\operatorname{diag}(v_1,v_2,v_3)$.
The latter follows from the complementary matrix entries
$\sqrt{p_i^{(b)}p_j^{(b)}}\tr(\sigma_iX\sigma_j)$:
the four entries for tangent $\sigma_k/\sqrt2$ have disjoint
supports for different $k$, and their geometric squared norm is
$4(\sqrt{p_0^{(b)}p_k^{(b)}}+
\sqrt{p_i^{(b)}p_j^{(b)}})$.
The output flags make the branch contributions add with weights
$w_b$. Conditional receiver corrections leave the complementary
form unchanged.

Suppose all $t_j\ne0$, and write $m_j=v_j/t_j^2$.
The exact qubit recovery-certificate feasibility test is now the
closed scalar condition
\begin{equation}
 m_j<\eta^2\quad(j=1,2,3),\qquad
 \sum_{j=1}^3\frac{m_j}{\eta^2-m_j}\le2,
 \qquad 0<\eta\le1.
 \label{eq:general:pauliseedcriterion}
\end{equation}
Indeed $P_r=\one_3$ and
$M=(T^{-1})^{\dag}C_ET^{-1}=\operatorname{diag}(m_j)$ at $\pi_A$, so this
is exactly the matrix trace criterion of the global theorem.
Every such seed therefore has
\begin{align}
 Q(\mathcal N)&=1-\sum_b w_bH(p^{(b)}),\nonumber\\
 nQ(\mathcal N)-I_{\mathrm c}(\rho,\mathcal N^{\otimes n})
 &\ge(1-\eta)D\!\left(\mathcal N^{\otimes n}(\rho)
       \,\middle\Vert\,\mathcal N(\pi_A)^{\otimes n}\right).
 \label{eq:general:pauliseedcapacity}
\end{align}
For $\eta<1$ the product optimizers are unique.
The choices of sector corrections are finite and can be compared
directly. Strict trace inequality, strictly positive probabilities $p_j^{(b)}$,
and a sufficiently small replacer admixture yield the same
unrestricted-open-neighborhood conclusion as before.
Equation~\eqref{eq:general:pauliseedcriterion} exactly characterizes
the specified recovery certificate, not all flagged Pauli channels
with single-letter capacity.

\subsection{The full covariant coherent domain of the qubit example}
\label{sm:full-coherent-domain}

We now allow four complex coherences between paired Choi blocks. Fix any two-branch
flagged Pauli seed $\mathcal N_0$ with all error probabilities positive, satisfying
Eq.~\eqref{eq:general:pauliseedcriterion} with $\eta<1$ and strict
trace inequality,
and define
$|\Phi\rangle_{A'Q}=(|0\rangle_{A'}|0\rangle_Q+|1\rangle_{A'}|1\rangle_Q)/\sqrt2$.
The normalized Bell vectors are
$|\Phi_j\rangle=(\one_{A'}\otimes\sigma_{j,Q})|\Phi\rangle_{A'Q}$,
with the Pauli indexing fixed in the main text.
Let $\jmath$ exchange $0\leftrightarrow2$ and $1\leftrightarrow3$,
and put $a_j=w_0p_j^{(0)}$, $b_j=w_1p_{\jmath(j)}^{(1)}$.
Write $c=(c_0,c_1,c_2,c_3)$ and choose these complex coefficients such that
\begin{equation}
 |c_j|^2\le a_jb_j\quad(j=0,1,2,3),\qquad
 c_0+c_2+\mathrm i(c_3-c_1)=0.
 \label{eq:general:coherentdomain}
\end{equation}
Write $J_c=\Phi^{\mathcal M_c}$ for the normalized Choi matrix.
For the block displays we permute the tensor factors from $A'FQ$ to
$FA'Q$. Define the channel $\mathcal M_c$ by the blocks
\begin{equation}
 J_c\big|_{\operatorname{span}\{|0\rangle_F|\Phi_j\rangle,
                    |1\rangle_F|\Phi_{\jmath(j)}\rangle\}}
 =\begin{pmatrix}a_j&c_j\\\overline{c_j}&b_j\end{pmatrix}.
 \label{eq:general:coherentblocks}
\end{equation}
The first constraints are exactly Choi positivity. Partial trace over
the output kills every added off-diagonal flag term, so trace
preservation is automatic. For the anchor output, use
$\tr_{A'}\bigl(|\Phi_j\rangle\langle\Phi_k|\bigr)
=\sigma_j\sigma_k^{\dag}/2$. The second constraint in
Eq.~\eqref{eq:general:coherentdomain} is precisely
$\sum_jc_j\sigma_j\sigma_{\jmath(j)}^{\dag}=0$.
It therefore fixes $\mathcal M_c(\pi_A)=\mathcal N_0(\pi_A)$.

Define the output unitaries
$V_1=\sigma_z^F\otimes\sigma_x^Q$,
$V_2=\one_F\otimes\sigma_y^Q$, and
$V_3=\sigma_z^F\otimes\sigma_z^Q$.
For $k=1,2,3$, the joint Choi action
$\overline{\sigma_k}^{A'}\otimes V_k^{FQ}$ acts by the same scalar on
the two vectors of each paired block, so it preserves $J_c$.
Consequently
\[
 \mathcal M_c(\sigma_k X\sigma_k)
 =V_k\mathcal M_c(X)V_k^\dag\qquad(k=1,2,3).
\]
Coherent information is therefore Pauli invariant, and its derivative
at $\pi_A$ vanishes in every traceless Pauli direction. Thus $\pi_A$
is stationary.
Flag dephasing gives $\Delta_F\mathcal M_c=\mathcal N_0$.
To see explicitly how the seed's relative-entropy deficit transfers,
choose a dilation of this composition. The complement $\mathcal E_c$
of $\mathcal M_c$ is obtained from a complement $\mathcal E_0$ of
$\mathcal N_0$ by discarding the dephasing environment.
Data processing for quantum relative entropy \cite{Lindblad1975} and
the seed certificate give, at every blocklength,
\begin{align}
 &D\!\left(\mathcal E_c^{\otimes n}(\rho)
       \,\middle\Vert\,\mathcal E_c(\pi_A)^{\otimes n}\right)
       \nonumber\\
 &\quad\le D\!\left(\mathcal E_0^{\otimes n}(\rho)
       \,\middle\Vert\,\mathcal E_0(\pi_A)^{\otimes n}\right)
       \nonumber\\
 &\quad\le\eta D\!\left(\mathcal N_0^{\otimes n}(\rho)
       \,\middle\Vert\,\mathcal N_0(\pi_A)^{\otimes n}\right)
       \nonumber\\
 &\quad\le\eta D\!\left(\mathcal M_c^{\otimes n}(\rho)
       \,\middle\Vert\,\mathcal M_c(\pi_A)^{\otimes n}\right).
 \label{eq:general:coherenttransfer}
\end{align}
Stationarity converts this into Eq.~\eqref{eq:capacitygap} for
$\mathcal M_c$. Injectivity of $\mathcal N_0$, which follows from
its invertible recovered matrix, implies injectivity of $\mathcal M_c$;
thus the product anchor is the unique optimizer when $\eta<1$.
The capacity is explicitly
\begin{align}
 Q(\mathcal M_c)&=1+h_2(w_1)-H(\{q_{j,\pm}\}),\nonumber\\
 q_{j,\pm}&=\frac{a_j+b_j\pm
           \sqrt{(a_j-b_j)^2+4|c_j|^2}}2,\nonumber\\
 Q(\mathcal M_c)-Q(\mathcal N_0)&=D(J_c\Vert J_0).
 \label{eq:general:coherentcapacity}
\end{align}
The last identity follows from Choi pinching and the fixed anchor
output. This six-real-dimensional domain is the intersection of
four complex disks with one complex hyperplane.
After a controlled Pauli correction on the output, the paired Bell
vectors coincide within each block, so the construction can also be
represented by Pauli errors with nonorthogonal flag states.
Such flag representations are established \cite{KFG2022}; the assertions
here concern the entire explicit coherent domain, its exact capacity,
and the uniform deficit transferred from a certified nondegradable seed.

For the explicit seed in Eq.~\eqref{eq:channel}, every nonzero $c$
has scalar receiver-range commutant. Commutation with
$\mathcal M_c(\one_A)=w_0\one_Q\oplus w_1\one_Q$ first forces an
operator to be block diagonal. The nonzero Pauli multipliers in
both diagonal branches make its two blocks scalar. A nonzero
off-diagonal Choi block is a nonzero off-diagonal channel map,
which forces these scalars to agree. Thus no orthogonal output flag
exists for $c\ne0$. To transfer the strict certificate itself, let
$\mathcal R_c=\mathcal R_0\circ\Delta_F$, where $\mathcal R_0$ is the
seed recovery. Then $\mathcal R_c\mathcal M_c=\mathcal R_0\mathcal N_0$,
so the recovered tangent matrix is unchanged. Geometric-metric data
processing for the discarded dephasing environment gives
$C_{E_c}\preceq C_{E_0}$. Thus the same strict measurement certificate
is feasible. Strict disk inequalities give full Choi rank and
nondegradability; \namedref{Proposition}{prop:sm:qubit-openness}, with the
strict margin retained at the chosen $\eta$, gives unrestricted open
neighborhoods with the same deficit. The capacity and deficit extend to the entire closed domain;
nondegradability is not asserted uniformly at all its rank-deficient
boundary points.

\section{Local optimality at every blocklength does not imply single-letter capacity}
\label{sm:allblock:section}

This section proves \namedref{Theorem}{thm:allblock-separation}. The construction
starts from an explicit activation input, balances two channels in an input
direct sum, and adds strict margins before perturbing to full Choi rank.
The final subsection proves persistence under unrestricted perturbations.
Write $\pi_k=\one_k/k$ in this section.

\subsection{An explicit activation seed}
\label{sm:allblock:seed}

Fix $p=9/50$ and let $\mathcal D_p$ be the qubit depolarizing channel
defined above Eq.~\eqref{eq:depolinterval}.
\namedref{Proposition}{prop:sm:depol-one-use} gives
\begin{equation}
 \Qone(\mathcal D_p)=\Ic(\pi_2,\mathcal D_p)
 =q:=1-H(41/50,3/50,3/50,3/50),
 \qquad 0.034<q<0.035.
 \label{eq:allblock:seed-q}
\end{equation}
Its geometric parameters are
$\lambda=19/25$ and $g=(\sqrt{123}+3)/25$.
The inequality $25\sqrt{123}<286$, verified by squaring, gives
$g<\lambda^2$, so its receiver response dominates its environment response.
No assumption about $Q(\mathcal D_p)$ is used.

Let $\mathcal A_{1/2}$ have Stinespring isometry
$|0\rangle\mapsto|00\rangle$ and
$|1\rangle\mapsto(|01\rangle+|10\rangle)/\sqrt2$.
Use the separable input of Ref.~\cite[Sec.~VIII]{BL2026},
\begin{equation}
 \omega_t=\frac12\sum_{j=0}^1|j\rangle\langle j|
               \otimes|u_j\rangle\langle u_j|,
 \qquad
 |u_j\rangle=\sqrt{1-t}|0\rangle+(-1)^j\sqrt t|1\rangle,
 \qquad t=\frac1{100}.
 \label{eq:allblock:activation-input}
\end{equation}
Its entropy is one. Direct evaluation gives receiver entropy $1+h_2(u)$,
where
\begin{equation}
 u=\frac{1-\sqrt{1-4d_R}}2,
 \qquad d_R=\frac{52897}{25000000}.
\end{equation}
The environment has four $2\times2$ blocks with the following traces and
determinants:
\begin{equation}
 \begin{array}{c|cccc}
  \text{block}&0&1&2&3\\ \hline
  T&4081/5000&3/50&3/50&319/5000\\
  D&123/10^8&9/10^8&9/10^8&123/10^8 .
 \end{array}
 \label{eq:allblock:blocks}
\end{equation}
Each block contributes eigenvalues
$(T\pm\sqrt{T^2-4D})/2$. Denote their eight-element probability vector
by $v$ and put $P=(41/50,3/50,3/50,3/50)$. Then
\begin{equation}
 \Delta:=\Ic(\omega_t,\mathcal D_p\otimes\mathcal A_{1/2})-q
 =h_2(u)+H(P)-H(v),
 \qquad 0.0074<\Delta<0.0075.
 \label{eq:allblock:activation-gain}
\end{equation}
The last strict bounds follow from the rational enclosures
\begin{equation}
 \begin{aligned}
 21887853888&<10^{12}h_2(u)<21887853889,\\
 965370295858&<10^{12}H(P)<965370295859,\\
 979857725935&<10^{12}H(v)<979857725936.
 \end{aligned}
 \label{eq:allblock:entropy-enclosures}
\end{equation}
These intervals can be obtained using rational square-root enclosures on
a grid of mesh $10^{-50}$. For each logarithm, write $x=2^ky$ with
$1\le y\le2$ and use
\begin{equation}
 \ln y=2\sum_{j=0}^{63}\frac{z^{2j+1}}{2j+1}+r,
 \qquad z=\frac{y-1}{y+1},
 \qquad
 0\le r\le\frac{2z^{129}}{129(1-z^2)}.
 \label{eq:allblock:log-certificate}
\end{equation}
The same formula bounds $\ln2$; interval division converts to bits.
Thus Eq.~\eqref{eq:allblock:activation-gain} does not depend on
floating-point entropy evaluation. The activation input and its spectral
mechanism are established \cite{Siddhu2021,BL2026}; the role here is to
retain this gain together with strict local stability.

\subsection{A balanced direct sum with strict margins}
\label{sm:allblock:switch}

Let $\mathcal S$ be the channel from dimension three to dimension two with
Stinespring isometry
\begin{equation}
 |0\rangle\mapsto|00\rangle,\qquad
 |1\rangle\mapsto\frac{|01\rangle+|10\rangle}{\sqrt2},\qquad
 |2\rangle\mapsto|11\rangle .
\end{equation}
Its image is the symmetric subspace, so $\mathcal S$ equals its complement,
is degradable, and satisfies $\mathcal S(\pi_3)=\pi_2$.
On the first two input basis vectors it agrees with $\mathcal A_{1/2}$.
For the qubit erasure channel
$\mathcal Z_e(X)=(1-e)X\oplus e\,\tr(X)$, $0<e<1/2$, set
$\mathcal M_e=\mathcal S\otimes\mathcal Z_e$, with input and output
dimensions six. It is degradable and
\begin{equation}
 \Qone(\mathcal M_e)=\Ic(\pi_6,\mathcal M_e)=1-2e.
 \label{eq:allblock:helper}
\end{equation}
Indeed, for a joint input on the qutrit and an erasure-input qubit $V$,
write $\xi_{CV}=(\mathcal S\otimes\id_V)(\rho)$. The two erasure flags
and self-complementarity give
$\Ic(\rho,\mathcal M_e)=(1-2e)S(V|C)_\xi\le1-2e$,
with equality at $\pi_6$.
Data processing of the geometric metric under a degrading channel gives
$G_B\succeq G_E$ for $\mathcal M_e$.

Decompose the input space as $\mathbb C^8=\mathbb C^2\oplus\mathbb C^6$,
with projections $P_1,P_2$, and define
\begin{equation}
 \mathcal L_e(X)
 =\mathcal D_p(P_1XP_1)\oplus\mathcal M_e(P_2XP_2).
 \label{eq:allblock:switch}
\end{equation}
This input direct sum is a standard construction \cite{FW2007}.
A complementary channel has the same direct-sum form.
If the two input blocks have weights $a,1-a$ and normalized states
$\rho_1,\rho_2$, both outputs discard the intersector coherences and
\begin{equation}
 \Ic(\rho,\mathcal L_e)
 =a\Ic(\rho_1,\mathcal D_p)+(1-a)\Ic(\rho_2,\mathcal M_e).
\end{equation}
Set $e_0=(1-q)/2$. The two branch optima are equal, so
$\Qone(\mathcal L_{e_0})=\Ic(\pi_8,\mathcal L_{e_0})=q$.
Geometric dominance also passes to this direct sum: the branch forms
are divided by their anchor weights $1/4$ and $3/4$, and off-diagonal
input blocks contribute zero.

Embed the first qubit of $\omega_t$ in the first sector of the first use,
and its second qubit in the first two coordinates of the $\mathcal S$
factor in the second sector of the second use. Append $\pi_2$ in that
sector's erasure-input factor. Call the resulting state $\Omega$.
It is separable across the two uses, $S(\Omega)=2$, and
\begin{equation}
 \Ic(\Omega,\mathcal L_{e_0}^{\otimes2})=2q+\Delta.
\end{equation}

Fix $\epsilon=10^{-4}$ and add an orthogonally flagged identity branch:
\begin{equation}
 \mathcal F_e(X)=(1-\epsilon)\mathcal L_e(X)\oplus\epsilon X.
 \label{eq:allblock:identity-flag}
\end{equation}
This channel has input dimension eight and output dimension sixteen.
Both receiver and environment distinguish its two branches, giving
$\Ic(\rho,\mathcal F_{e_0})=(1-\epsilon)\Ic(\rho,\mathcal L_{e_0})
+\epsilon S(\rho)$. With $c_0=(1-\epsilon)q+3\epsilon$,
\begin{equation}
 c_0-\Ic(\rho,\mathcal F_{e_0})
 \ge\epsilon D(\rho\|\pi_8).
 \label{eq:allblock:seed-deficit}
\end{equation}
Thus $\pi_8$ is its unique global one-use optimizer.
On the traceless space the identity branch also gives
\begin{equation}
 \langle X,(G_B-G_E)X\rangle
 \ge8\epsilon\,\tr(X^\dag X).
 \label{eq:allblock:seed-response}
\end{equation}
For the fixed input $\Omega$, every channel has coherent information at
least $-S(\Omega)=-2$. Expanding the two flags and using the
identity--identity value $S(\Omega)=2$ therefore yields
\begin{align}
 \Ic(\Omega,\mathcal F_{e_0}^{\otimes2})-2c_0
 &\ge(1-\epsilon)^2\Delta-2q\epsilon(1-\epsilon)
             -10\epsilon+6\epsilon^2 \nonumber\\
 &>0.00639>\frac1{200}.
 \label{eq:allblock:flagged-gain}
\end{align}
The first strict bound already follows from $\Delta>0.0074$ and $q<0.035$.

\subsection{Continuity through a Choi-rank change}
\label{sm:allblock:continuity}

The next observation controls the perturbation, including entropy
derivatives at a rank-deficient channel.

\begin{lemma}[Continuity of input derivatives and geometric response]
\label{lem:allblock:continuity}
In fixed input and receiver dimensions, the first two input derivatives of
the complementary-output entropy are jointly continuous in the Choi
operator and the faithful input state, even when the Choi rank changes.
At the maximally mixed input the complementary geometric response is
also norm-continuous in the Choi operator.
\end{lemma}

\begin{proof}
Let $\Gamma$ be the unnormalized Choi operator in the conventions of
Sec.~\ref{sm:conventions}. A canonical complement on a fixed environment
space can be written
\begin{equation}
 \mathcal E_\Gamma(X)=M(X\otimes\one_B)M,\qquad
 M=(\Gamma^{\mathsf T})^{1/2},
 \qquad
 \mathcal E_\Gamma(\pi_d)=\Gamma^{\mathsf T}/d.
 \label{eq:allblock:canonical}
\end{equation}
Here $\mathsf T$ denotes the full matrix transpose.
For Hermitian $X$, cancellation with support inverses gives
\begin{equation}
 \mathfrak G_{\mathcal E_\Gamma(\pi_d)}(\mathcal E_\Gamma(X))
 =d\,\tr\!\left[(X^\dag\otimes\one_B)\sqrt{\Gamma^{\mathsf T}}
                  (X\otimes\one_B)\sqrt{\Gamma^{\mathsf T}}\right].
 \label{eq:allblock:response-continuity}
\end{equation}
Continuity of the square root, polarization, and finite dimensionality prove the
geometric assertion.

For the derivative assertions use natural logarithms temporarily and put
$A_\rho=\rho\otimes\one_B$,
$K_\rho=A_\rho^{1/2}\Gamma^{\mathsf T}A_\rho^{1/2}$, and
$\widetilde X=A_\rho^{-1/2}(X\otimes\one_B)A_\rho^{-1/2}$.
For
$F_\Gamma(\rho)=\tr[\mathcal E_\Gamma(\rho)\ln\mathcal E_\Gamma(\rho)]$,
spectral calculus on the output support gives
\begin{align}
 \mathrm dF_\Gamma(\rho)[X]
 &=\tr[\widetilde X(K_\rho\ln K_\rho+K_\rho)], \nonumber\\
 \mathrm d^2F_\Gamma(\rho)[X,Y]
 &=\int_0^\infty
       \tr[\widetilde X R_s\widetilde YR_s]\,ds,
 \qquad R_s=K_\rho(K_\rho+s\one)^{-1}.
 \label{eq:allblock:derivatives}
\end{align}
The second formula follows from
\begin{equation}
 M(MA_\rho M+s\one)^{-1}M
 =A_\rho^{-1/2}K_\rho(K_\rho+s\one)^{-1}A_\rho^{-1/2}.
\end{equation}
On a compact neighborhood of faithful inputs, $\rho\succeq r\one$
for some $r>0$. Bounded $\Gamma$ then gives a common integrable
bound for the Hessian integrand, since
$\|R_s\|_\infty\le\min\{1,\|K_\rho\|_\infty/s\}$.
For each $s>0$ the integrand is continuous, so dominated convergence
proves joint Hessian continuity. The gradient is continuous because
$x\ln x$ extends continuously to zero. Dividing by $-\ln2$ gives
the corresponding entropy derivatives in bits.
\end{proof}

\subsection{Full Choi rank with the same optimizing anchor}
\label{sm:allblock:perturbation}

The receiver anchor of $\mathcal F_e$ is
\begin{equation}
 \sigma_e=\mathcal F_e(\pi_8)
 =\frac{1-\epsilon}{8}\one_2
 \oplus\frac{3(1-\epsilon)(1-e)}{16}\one_4
 \oplus\frac{3(1-\epsilon)e}{8}\one_2
 \oplus\frac{\epsilon}{8}\one_8.
 \label{eq:allblock:receiver-anchor}
\end{equation}
It is faithful and scalar on four fixed blocks. All receiver outputs
respect these blocks, so it commutes with the entire output range.
For $0\le\delta<1$ define
\begin{equation}
 \mathcal N_{\delta,e}(X)
 =(1-\delta)\mathcal F_e(X)+\delta\,\tr(X)\sigma_e.
 \label{eq:allblock:fullrank}
\end{equation}
Its receiver anchor is still $\sigma_e$, commutation is unchanged, and,
when $\delta>0$,
$\Gamma^{\mathcal N_{\delta,e}}\succeq
\delta\,\one_8\otimes\sigma_e>0$.

We tune $e$ to retain stationarity at $\pi_8$. The channels are covariant
under the input representation
\begin{equation}
 U\oplus\bigl(\operatorname{Sym}^2(V)\otimes W\bigr),
 \qquad U,V,W\in SU(2),
\end{equation}
together with a relative phase between the two input sectors.
Here $\operatorname{Sym}^2(V)$ is the restriction of $V\otimes V$ to
the symmetric subspace. Covariance follows from the depolarizing,
symmetric-subspace, erasure, and identity branches, and $\sigma_e$
is invariant under the corresponding output representation.
The two input sectors are inequivalent irreducible representations.
Consequently the coherent-information gradient at $\pi_8$ is scalar on
each sector. Define its only potentially nonzero traceless component by
\begin{equation}
 f(\delta,e)=
 \left.\frac{\mathrm d}{\mathrm ds}
 \Ic\!\left(\pi_8+s\left(\frac{P_1}{2}-\frac{P_2}{6}\right),
             \mathcal N_{\delta,e}\right)\right|_{s=0}.
 \label{eq:allblock:tuning}
\end{equation}
Thus $f(\delta,e)=0$ is equivalent to full stationarity, and
\begin{equation}
 f(0,e)=(1-\epsilon)[q-(1-2e)]
       =2(1-\epsilon)(e-e_0).
 \label{eq:allblock:tuning-seed}
\end{equation}

\namedref{Lemma}{lem:allblock:continuity} makes $f$ jointly continuous through
$\delta=0$. Receiver entropy derivatives are also jointly continuous:
for faithful inputs near $\pi_8$, the receiver outputs have a common
positive lower bound by Eq.~\eqref{eq:allblock:receiver-anchor}.
Choose a compact interval $K=[e_0-r,e_0+r]\subset(0,1/2)$.
The opposite endpoint signs in Eq.~\eqref{eq:allblock:tuning-seed}
persist for every sufficiently small $\delta>0$.
The intermediate value theorem supplies a root $e_\delta\in K$, and
\begin{equation}
 |e_\delta-e_0|
 \le\frac{\sup_{e\in K}|f(\delta,e)-f(0,e)|}{2(1-\epsilon)}
 \longrightarrow0 .
 \label{eq:allblock:root-limit}
\end{equation}
No continuous or analytic root selection is required.

It remains to preserve the global one-use optimum. Along any such root
selection set
\begin{align}
 H_\delta(\rho)
 ={}&\Ic(\pi_8,\mathcal N_{\delta,e_\delta})
       -\Ic(\rho,\mathcal N_{\delta,e_\delta})
       -\frac{\epsilon}{2}D(\rho\|\pi_8).
\end{align}
Equation~\eqref{eq:allblock:seed-deficit} implies
$H_0(\rho)\ge(\epsilon/2)D(\rho\|\pi_8)$.
At $\pi_8$ its Hessian is therefore bounded below by
$(4\epsilon/\ln2)\one_0$.
The joint continuity just proved supplies a fixed convex neighborhood
of $\pi_8$ on which the perturbed Hessians remain positive definite.
Stationarity gives $H_\delta(\pi_8)=0$ and
$\mathrm dH_\delta(\pi_8)=0$; integration along segments gives
$H_\delta\ge0$ in this neighborhood.
On its compact complement the lower bound for $H_0$ has a positive
minimum, preserved by uniform continuity of coherent information in
the channel and input. Hence, for all sufficiently small $\delta>0$,
\begin{equation}
 \Ic(\pi_8,\mathcal N_{\delta,e_\delta})
 -\Ic(\rho,\mathcal N_{\delta,e_\delta})
 \ge\frac{\epsilon}{2}D(\rho\|\pi_8)
 \quad\text{for every state }\rho.
 \label{eq:allblock:retained-deficit}
\end{equation}
In particular $\pi_8$ remains the unique global one-use optimizer.

Equation~\eqref{eq:allblock:response-continuity} and ordinary receiver
continuity preserve, after decreasing $\delta$ if necessary,
\begin{equation}
 \langle X,(G_B-G_E)X\rangle
 \ge4\epsilon\,\tr(X^\dag X)
 \quad\text{whenever }\tr X=0.
 \label{eq:allblock:retained-response}
\end{equation}
Continuity of the fixed two-use input and the anchor value preserves the
strict margin $1/200$ in Eq.~\eqref{eq:allblock:flagged-gain}.
Choose any sufficiently small positive $\delta$ and a corresponding root,
and write $\N=\mathcal N_{\delta,e_\delta}$.
This proves the one-use and two-use assertions of
\namedref{Theorem}{thm:allblock-separation} at the constructed channel.
The full-rank family is specified
by a sufficiently small parameter and the scalar equation
\eqref{eq:allblock:tuning}; no numerical lower bound on the allowed
parameter interval is asserted.

\subsection{Every blocklength and the fixed-reference divergence comparison}
\label{sm:allblock:divergences}

At $\pi_d$, $d=8$, both response maps are self-adjoint and satisfy
$G_B(\one_A)=G_E(\one_A)=d\one_A$. They preserve the identity line
and its traceless orthogonal complement. Geometric-metric data processing
gives $G_B\preceq d\,\id_A$, so
Eq.~\eqref{eq:allblock:retained-response} implies
\begin{equation}
 G_E\preceq\eta G_B
 \quad\text{on the traceless space},\qquad
 \eta=1-\frac{\epsilon}{2}=\frac{19999}{20000}.
 \label{eq:allblock:metric-one}
\end{equation}
The response $G_B$ is positive definite.
Thus $W=G_B^{-1/2}G_EG_B^{-1/2}$ has eigenvalue one on the identity
line, while all its other eigenvalues lie in $[0,\eta]$.
Choose a tensor-product eigenbasis for $W^{\otimes n}$.
Every basis vector orthogonal to the joint identity contains at least
one traceless factor. It follows that $W^{\otimes n}\preceq\eta\id_{A^n}$
on the joint traceless space. Congruence by
$(G_B^{1/2})^{\otimes n}$, which preserves that space, yields
\begin{equation}
 G_E^{\otimes n}\preceq\eta G_B^{\otimes n}
 \quad\text{on traceless joint operators, for every }n\ge1.
 \label{eq:allblock:metric-tensor}
\end{equation}
Receiver commutation identifies its BKM pullback with
$G_B^{\otimes n}$; the environment BKM pullback is bounded above by
$G_E^{\otimes n}$. The coherent-information Hessian is therefore
negative definite at $\pi_8^{\otimes n}$. Stationarity tensorizes, so each
of these faithful inputs is a strict local maximum. This also follows
from \namedref{Theorem}{thm:local} and proves the every-blocklength assertion
at the constructed channel. The unrestricted open-neighborhood assertion
is proved below. No common radius for the local neighborhoods across all
$n$ is required.

For completeness, the same channel gives a stronger divergence
separation. Put $\sigma=\N(\pi_8)$ and $\gamma=\E(\pi_8)$, and define
$\chi^2_{\mathrm{geo}}(\rho\|\omega)
=\mathfrak G_\omega(\rho-\omega)$.
The stationary-anchor identity used in Eq.~\eqref{eq:capacitygap},
combined with Eq.~\eqref{eq:allblock:retained-deficit} and relative-entropy
data processing, gives
\begin{equation}
 D(\E(\rho)\|\gamma)
 \le\eta D(\N(\rho)\|\sigma)
 \quad\text{for every one-use input }\rho.
 \label{eq:allblock:entropy-one}
\end{equation}
Indeed, the difference of receiver and environment relative entropies
is $\Ic(\pi_8,\N)-\Ic(\rho,\N)$, which is at least
$(\epsilon/2)D(\rho\|\pi_8)\ge(\epsilon/2)D(\N(\rho)\|\sigma)$.
Equation~\eqref{eq:allblock:metric-tensor} gives, for every joint input,
\begin{equation}
 \chi^2_{\mathrm{geo}}\!\left(\E^{\otimes n}(\rho)\middle\|
                                  \gamma^{\otimes n}\right)
 \le\eta\,
 \chi^2_{\mathrm{geo}}\!\left(\N^{\otimes n}(\rho)\middle\|
                                  \sigma^{\otimes n}\right).
 \label{eq:allblock:chisquare}
\end{equation}
Nevertheless, the same anchored identity at two uses and
Eq.~\eqref{eq:allblock-gain} show
\begin{equation}
 D\!\left(\E^{\otimes2}(\Omega)\middle\|\gamma^{\otimes2}\right)
 >
 D\!\left(\N^{\otimes2}(\Omega)\middle\|\sigma^{\otimes2}\right)
 +\frac1{200}.
 \label{eq:allblock:entropy-two}
\end{equation}
These statements compare outputs at a fixed reference. They impose
neither comparison at every reference state nor an extension to an
arbitrary quantum reference system. The conclusion concerns the
simultaneous complementary-channel and optimizer properties established
above; geometric tensorization and failures of relative-entropy
tensorization in more general settings have antecedents
\cite{CL2019,HRF2022,Cao2026}.

\subsection{A noncommuting local criterion and unrestricted openness}
\label{sm:allblock:openness}

The commutation condition is not stable under unrestricted perturbations.
The following lower bound supplies a sufficient local criterion that
does not require commutation. For a positive definite operator
$\omega=\sum_a s_a|a\rangle\langle a|$, define
\begin{equation}
 \bigl(\mathcal J_\omega(Y)\bigr)_{ab}
 =\frac{Y_{ab}}{\max(s_a,s_b)}.
 \label{eq:allblock:lower-kernel}
\end{equation}
We retain $\mathcal K_\omega$ for the natural-log BKM operator and
$\mathcal S_\omega(Y)=\omega^{-1/2}Y\omega^{-1/2}$ for the geometric
kernel. These are positive self-adjoint operators on Hilbert--Schmidt
operator space. The kernel $\mathcal J_\omega$ is an auxiliary spectral
form; no data-processing property is assumed for it.

\begin{lemma}[Sharp factorized bounds for entropy curvature]
\label{lem:allblock:spectral-sandwich}
For arbitrary positive definite $\omega_1,\ldots,\omega_n$,
\begin{equation}
 \bigotimes_{i=1}^n\mathcal J_{\omega_i}
 \preceq\mathcal K_{\omega_1\otimes\cdots\otimes\omega_n}
 \preceq\bigotimes_{i=1}^n\mathcal S_{\omega_i}.
 \label{eq:allblock:spectral-sandwich}
\end{equation}
The endpoints are optimal among universal bounds obtained by taking
tensor products of one symmetric nonnegative scalar spectral kernel:
$1/\max(a,b)$ is the largest admissible lower kernel, and
$1/\sqrt{ab}$ is the smallest admissible upper kernel.
\end{lemma}

\begin{proof}
All three operators are diagonal on product matrix units. For spectral
pairs $(a_i,b_i)$, put $a=\prod_i a_i$ and $b=\prod_i b_i$.
The logarithmic mean obeys
\begin{equation}
 \sqrt{ab}\le\frac{a-b}{\ln a-\ln b}
 \le\max(a,b)\le\prod_i\max(a_i,b_i),
\end{equation}
with its continuous value at $a=b$. Taking reciprocals proves
Eq.~\eqref{eq:allblock:spectral-sandwich}, including arbitrary joint
operator directions. If $\ell(a,b)$ is an admissible lower kernel,
repeating the pair $(a,b)$ gives
\begin{equation}
 \ell(a,b)^n\le\frac{n\ln(a/b)}{a^n-b^n}.
\end{equation}
Taking $n$th roots and then $n\to\infty$ gives
$\ell(a,b)\le1/\max(a,b)$. If $u(a,b)$ is an admissible symmetric upper
kernel, the two pairs $(a,b),(b,a)$ give
$u(a,b)^2\ge1/(ab)$. Equal eigenvalues follow by direct substitution.
Both bounds are attained by the kernels already displayed.
\end{proof}

This optimality is restricted to the stated spectral-kernel class.
In particular, it does not make the next channel criterion necessary.

\begin{proposition}[Local stability without receiver commutation]
\label{prop:allblock:noncommuting}
Let $\tau_A>0$ be stationary, put
$\sigma=\N(\tau_A)$ and $\gamma=\E(\tau_A)$, and restrict outputs to
their fixed supports. Define
\begin{equation}
 \underline{G}_B=\N^\dag\circ\mathcal J_\sigma\circ\N .
 \label{eq:allblock:lower-response}
\end{equation}
If
\begin{equation}
 \langle X,(\underline{G}_B-G_E)X\rangle>0
 \quad\text{for every nonzero traceless Hermitian }X,
 \label{eq:allblock:noncommuting-criterion}
\end{equation}
then $\underline{G}_B>0$, and there is $0\le\eta<1$ such that, for every
$n\ge1$ and nonzero traceless Hermitian $X$ on $A^n$,
\begin{equation}
 \mathrm d^2\Ic(\tau_A^{\otimes n},\N^{\otimes n})[X,X]
 \le-\frac{1-\eta}{\ln2}
       \langle X,\underline{G}_B^{\otimes n}X\rangle<0.
 \label{eq:allblock:noncommuting-hessian}
\end{equation}
Thus every $\tau_A^{\otimes n}$ is a strict local maximizer. The same
$\eta$ gives the geometric chi-square comparison
\eqref{eq:allblock:chisquare} with the reference outputs $\sigma,\gamma$.
\end{proposition}

\begin{proof}
Work on the real Hilbert space of Hermitian input operators.
Normalization gives
$\underline{G}_B(\tau_A)=G_E(\tau_A)=\one_A$.
For Hermitian $X=(\tr X)\tau_A+X_0$, with $\tr X_0=0$, the cross terms
vanish and
\begin{equation}
 \langle X,\underline{G}_B X\rangle
 =(\tr X)^2+\langle X_0,\underline{G}_B X_0\rangle.
\end{equation}
Since $G_E\succeq0$, the strict comparison proves
$\underline{G}_B>0$. Set
\begin{equation}
 \mathcal W=\underline{G}_B^{-1/2}G_E\underline{G}_B^{-1/2},
 \qquad Z_\tau=\underline{G}_B^{1/2}(\tau_A).
\end{equation}
Then $\|Z_\tau\|_2=1$ and $\mathcal W(Z_\tau)=Z_\tau$.
The operator $\underline{G}_B-G_E$ has kernel exactly
$\operatorname{span}\{\tau_A\}$, so all other eigenvalues of
$\mathcal W$ lie in $[0,\eta]$ for some $\eta<1$.
For traceless joint $X$,
\begin{equation}
 \left\langle Z_\tau^{\otimes n},
       (\underline{G}_B^{1/2})^{\otimes n}(X)\right\rangle
 =\tr X=0.
\end{equation}
The product-eigenvector argument therefore yields
\begin{equation}
 G_E^{\otimes n}\preceq\eta\,\underline{G}_B^{\otimes n}
 \preceq\eta\,G_B^{\otimes n}
 \quad\text{as quadratic forms on traceless joint operators}.
 \label{eq:allblock:lower-tensor-gap}
\end{equation}
The second inequality uses $\mathcal J_\sigma\preceq\mathcal S_\sigma$.
The first inequality and
\namedref{Lemma}{lem:allblock:spectral-sandwich} bound the environment
BKM pullback above and the receiver BKM pullback below, giving
Eq.~\eqref{eq:allblock:noncommuting-hessian}. Stationarity tensorizes.
Finally apply Eq.~\eqref{eq:allblock:lower-tensor-gap} to
$X=\rho-\tau_A^{\otimes n}$ to obtain the chi-square assertion.
The normalized spectral-gap argument is the same mechanism underlying
geometric chi-square tensorization \cite{CL2019}; the lower receiver
kernel supplies the comparison with entropy curvature without commutation.
\end{proof}

We now prove the open-neighborhood assertion of
\namedref{Theorem}{thm:allblock-separation}. Fix one full-Choi-rank channel
$\N_0=\mathcal N_{\delta,e_\delta}$ already constructed above.
At its anchor $\pi_8$, commutation implies
$\underline{G}_B=G_B$. Thus
Eq.~\eqref{eq:allblock:retained-response} supplies a strict margin for
Eq.~\eqref{eq:allblock:noncommuting-criterion}.
At a positive definite Choi operator, the canonical complement
\eqref{eq:allblock:canonical} and both output entropies are real analytic
in the channel and a nearby faithful input. The one-use Hessian is
nonsingular. The implicit function theorem, applied on the traceless
input space, gives a faithful stationary state $\tau_{\N}$ depending
real analytically on $\N$ in an unrestricted neighborhood of $\N_0$.

Global optimality requires a separate argument. With the same
$\epsilon=10^{-4}$, define
\begin{equation}
 H_{\N}(\rho)=
 \Ic(\tau_{\N},\N)-\Ic(\rho,\N)
 -\frac{\epsilon}{4}D(\rho\|\tau_{\N}).
\end{equation}
Equation~\eqref{eq:allblock:retained-deficit} gives
$H_{\N_0}(\rho)\ge(\epsilon/4)D(\rho\|\pi_8)$.
Its Hessian at $\pi_8$ is therefore positive definite. Joint continuity
preserves positive definiteness on a fixed small convex neighborhood
of $\pi_8$ for all sufficiently nearby channels. Since
$H_{\N}(\tau_{\N})=0$ and
$\mathrm dH_{\N}(\tau_{\N})=0$, integration along segments gives
$H_{\N}\ge0$ there. Outside this neighborhood, $H_{\N_0}$ has a strictly
positive minimum on a compact set of input states. Uniform continuity,
including at nonfaithful inputs, preserves that minimum.
Consequently, after shrinking the channel neighborhood,
\begin{equation}
 \Ic(\tau_{\N},\N)-\Ic(\rho,\N)
 \ge\frac{\epsilon}{4}D(\rho\|\tau_{\N})
 \quad\text{for every input state }\rho.
 \label{eq:allblock:open-deficit}
\end{equation}
This proves that $\tau_{\N}$ is the unique global one-use optimizer.

The lower spectral kernel is continuous even at eigenvalue crossings.
Indeed, for the commuting left and right multiplication operators
$L_\sigma(Y)=\sigma Y$ and $R_\sigma(Y)=Y\sigma$,
\begin{equation}
 \mathcal J_\sigma
 =2\bigl(L_\sigma+R_\sigma+|L_\sigma-R_\sigma|\bigr)^{-1}.
\end{equation}
Continuity therefore preserves
Eq.~\eqref{eq:allblock:noncommuting-criterion} at the moving optimizer.
At $\N_0$ the non-normalization eigenvalues of $\mathcal W$ are at most
$1-\epsilon/2$ by Eq.~\eqref{eq:allblock:metric-one}.
They remain below
\begin{equation}
 \eta_{\mathrm o}=1-\frac{\epsilon}{4}=\frac{39999}{40000}<1
 \label{eq:allblock:open-factor}
\end{equation}
on a sufficiently small neighborhood. Thus
\namedref{Proposition}{prop:allblock:noncommuting} proves strict local
optimality at every blocklength throughout this one neighborhood.
Continuity also preserves
$\Ic(\Omega,\N^{\otimes2})-2\Ic(\tau_{\N},\N)>1/200$
for the fixed separable $\Omega$. Since the Choi operator remains
positive definite, these statements prove the full theorem.

The three divergence comparisons persist as well. Use
$\sigma_{\N}=\N(\tau_{\N})$ and the corresponding complementary output
$\gamma_{\N}$. Equation~\eqref{eq:allblock:open-deficit}, the stationary-anchor
identity, and relative-entropy data processing give
Eq.~\eqref{eq:allblock:entropy-one} with $\eta_{\mathrm o}$.
Equation~\eqref{eq:allblock:lower-tensor-gap} gives
Eq.~\eqref{eq:allblock:chisquare} with the same factor for every $n$.
The fixed two-use gain gives Eq.~\eqref{eq:allblock:entropy-two}.
Here the references are the moving optimizing outputs, rather than the
outputs at $\pi_8$. The optimizer and $\Qone(\N)$ are real analytic on
this neighborhood. No numerical neighborhood radius or block-independent
radius of local optimality is asserted.

\end{document}